\documentclass[aps,prd,preprint,superscriptaddress,preprintnumbers,nofootinbib,floatfix,longbibliography]{revtex4-1}

\usepackage[T1]{fontenc}
\usepackage[utf8]{inputenc}
\usepackage[english]{babel}
\usepackage{amsmath,amssymb,mathrsfs,mathtools,bm,booktabs,longtable,array}
\usepackage{tensor}
\usepackage{slashed}
\usepackage{bbm}

\usepackage{esint}
\usepackage[a4paper, margin=1.4cm]{geometry}
\usepackage{cancel}
\usepackage{graphicx}
\usepackage{multirow}
\usepackage{array}
\usepackage{booktabs}
\usepackage{makecell}
\usepackage{xcolor}
\colorlet{BLUE}{blue}
\usepackage{tikz}
\usetikzlibrary{quotes,angles,arrows,decorations.markings,decorations.pathmorphing}
\usepackage{hyperref}
\hypersetup{colorlinks=true,breaklinks=true,citecolor=blue,linkcolor=[rgb]{0,0.5,0.9},urlcolor=blue}
\graphicspath{{figures/}}

\newcommand{\ii}{\mathrm i}
\newcommand{\Id}{\mathbb I}
\newcommand{\kap}{\varkappa}
\newcommand{\PP}{\mathcal P}
\newcommand{\GG}{\mathcal G}
\newcommand{\VV}{\mathcal V}
\newcommand{\FF}{\mathcal F}
\newcommand{\NN}{\mathcal N}
\newcommand{\Sig}{\Sigma}
\newcommand{\Lam}{\Lambda}
\newcommand{\stiff}{\mathfrak m}
\newcommand{\tr}{\operatorname{tr}}
\newcommand{\diag}{\operatorname{diag}}

\newcommand{\op}[1]{\widetilde\Pi^{(#1)}}
\newcommand{\be}{\begin{equation}} \newcommand{\ee}{\end{equation}}
\newcommand{\Be}{\begin{eqnarray}} \newcommand{\Ee}{\end{eqnarray}}

\newcommand{\mincir}{\raise-3.truept\hbox{\rlap{\hbox{$\sim$}}\raise4.truept\hbox{$<$}\ }}
\newcommand{\magcir}{\raise-3.truept\hbox{\rlap{\hbox{$\sim$}}\raise4.truept\hbox{$>$}\ }}

\providecommand{\U}[1]{}
\newcommand{\ie}{\begin{equation}} \newcommand{\fe}{\end{equation}}
\newcommand{\se}{\begin{eqnarray}} \newcommand{\ff}{\end{eqnarray}}

\begin{document}
\emergencystretch=4em


\title{Graviton propagator and gravitational radiation in Palatini bumblebee gravity}

\author{A. A. Ara\'{u}jo Filho}
\email{dilto@fisica.ufc.br}
\affiliation{Departamento de F\'isica, Universidade Federal da Para\'iba, Caixa Postal 5008, 58051--970, Jo\~ao Pessoa, Para\'iba, Brazil.}
\affiliation{Departamento de F\'isica, Universidade Federal de Campina Grande, Caixa Postal 10071, 58429--900 Campina Grande, Para\'iba, Brazil.}
\affiliation{Center for Theoretical Physics, Khazar University, 41 Mehseti Street, Baku, AZ-1096, Azerbaijan.}

\author{N. Heidari}
\email{heidari.n@gmail.com}
\affiliation{Departamento de F\'isica, Universidade Federal de Campina Grande, Caixa Postal 10071, 58429--900 Campina Grande, Para\'iba, Brazil.}
\affiliation{Center for Theoretical Physics, Khazar University, 41 Mehseti Street, Baku, AZ-1096, Azerbaijan.}
\affiliation{School of Physics, Damghan University, Damghan, 3671641167, Iran.}

\begin{abstract}

We derive the complete physical propagator of Palatini bumblebee gravity around flat spacetime with a constant vector vacuum $b^\mu$, keeping the full dependence on the curvature coupling $\xi$ at quadratic order. For wave covectors $p_\mu$ with $b\cdot p\ne0$, two tensor modes satisfy $p^2+\xi(b\cdot p)^2=0$, and two vector modes contribute a pole on the physical light cone for nonzero mixing. The tensor pole and its residue for conserved sources agree with those of the metric formulation. The Palatini propagator is regular at generic points of $(b\cdot p)^2=b^2p^2$. For a spacelike vacuum, data homogeneous along the preferred direction admit a massive norm oscillation. Its transverse tide has zero trace, and its longitudinal amplitude is fixed by its mass. At a particular negative coupling, this oscillator carries positive energy with no linear metric tide. We derive the quadrupole field of a localized source and evaluate it for a prescribed circular binary. A spacelike vacuum changes both the tensor arrival time and the ratio of the transverse strains. Under the emission assumptions for GW170817, the arrival delay gives $-1.4\times10^{-15}\lesssim \xi B^2\lesssim 6.0\times10^{-15}$ for a timelike vacuum of norm $B$ in its rest frame. For a spacelike vacuum the timing constraint depends on the source direction.
\end{abstract}
\maketitle

\newpage

\tableofcontents


\section{Introduction}

The arrival of GRB~170817A $1.74\,\mathrm{s}$ after GW170817 placed a stringent limit on the relative speeds of light and gravitational waves along a single line of sight~\cite{Abbott2017GWGRB}. A detector network can also infer a propagation speed from the delay between sites~\cite{Cornish2017Speed,Liu2020Speed,Ray2024Speed}. Polarization measurements use the relative motion of freely falling bodies to probe the tidal field of the wave. With three detectors observing GW170814, the LIGO and Virgo collaborations could compare pure tensor, vector, and scalar hypotheses~\cite{Eardley1973Polarizations,Abbott2017GW170814}. When a source excites several polarizations, their relative amplitudes and angular emission patterns both enter the observed strain~\cite{Takeda2021Pure,Wong2021Polarizations}. In the presence of a preferred spacetime direction, even two tensor degrees of freedom can produce a tide with a longitudinal component or a transverse trace~\cite{Hou2024Tides}. In this manner, by counting the tidal patterns alone can lead to the wrong number of radiative fields.

A vector field with a nonzero vacuum value gives rise to a dynamical origin for such a preferred direction~\cite{KosteleckySamuel1989,BluhmKostelecky2005}. In bumblebee gravity, a potential fixes the vacuum norm while allowing fluctuations about its minimum. The kinetic term and the constraints determine which of these fluctuations propagate and which initial data have positive energy~\cite{BluhmFungKostelecky2008,BluhmEtAl2008Stability,Seifert2009}. In Einstein--aether theory, for instance, modes with different speeds can carry energy away from a binary, and their excitation depends on how the bodies couple to the vector field~\cite{JacobsonMattingly2004Waves,Foster2007StrongField}. For a bumblebee vacuum, on the other hand, the corresponding question is which vector fluctuations enter the metric measured by matter.

The gravitational Standard Model Extension relates violations of local Lorentz symmetry to measurable coefficients~\cite{Kostelecky2004Gravity,BaileyKostelecky2006}. For gravitational waves, these coefficients can produce direction dependent propagation, dispersion, or birefringence~\cite{Mirshekari2012Dispersion,KosteleckyMewes2016GW,Mewes2019Signals}. Searches across successive transient catalogs have constrained anisotropic birefringence~\cite{Shao2020Anisotropic,WangShaoLiu2021Limits,Haegel2023GWTC3} and dispersion in both birefringent and nonbirefringent sectors~\cite{NiuZhuZhao2022GWTC3,Gong2023Nonbirefringent,WangYanZhuZhao2025}. The retarded field connects these propagation laws to a specified source~\cite{Bailey2024Radiation}. In the minimal tensor theory a prescribed coefficient shifts the retarded time and preserves the leading quadrupole amplitude~\cite{AraujoFilho:2026zyt}. Operators of higher mass dimension can also mix the two tensor polarizations during propagation~\cite{AraujoFilho:2026vcf}. Furthermore, a dynamical vector can also be excited by the source through its mixing with the metric.

In the metric formulation of bumblebee gravity, the graviton propagator and the amplitude exchanged between conserved sources were obtained by Maluf \textit{et. al} ~\cite{Maluf2013Scattering,Maluf2014Propagator}. Liang \textit{et. al} determined how the vacuum orientation affects the polarization content~\cite{Liang2022Polarizations}, while Amarilo \textit{et. al} derived the quadrupole radiation of a binary~\cite{Amarilo2024GW}. Perturbations of black hole and cosmological backgrounds show how the stability conditions depend on the vacuum and the curvature couplings~\cite{Mai2024Odd,Lai2026Stability}.

For a broad class of Palatini theories, an auxiliary metric governs tensor propagation~\cite{BeltranJimenez2015Tensor,Afonso2018Mapping}, and exact wave solutions are known in more general metric--affine theories~\cite{JimenezCano2021Waves}. In Palatini bumblebee gravity the connection equation relates this auxiliary metric to both the physical metric and the vector field~\cite{DelhomEtAl2021Classical,DelhomEtAl2022Radiative}. In related bumblebee models this relation has been used to obtain static and rotating vacuum geometries~\cite{AraujoFilhoEtAl2023Vacuum,AraujoFilhoEtAl2024Rotating} and to study scalar oscillations, scattering, and absorption on a prescribed geometry~\cite{AraujoFilho2024Traces,Heidari2024Scattering}. For gravitational radiation the geometry and the vector fluctuate together.

To our knowledge, the first study to treat gravitational wave propagation and quadrupole emission together in this Palatini bumblebee model was that of Ara\'{u}jo Filho~\cite{AraujoFilho2026GW}. That work used the eikonal limit to obtain the tensor characteristic, examined representative tensor polarizations, and constructed the retarded field of a circular binary. In particular, it identified a term proportional to the third time derivative of the quadrupole for a spacelike vacuum.

In this paper, we carry out that inversion about a constant vector vacuum in flat spacetime, with the full dependence on the curvature coupling $\xi$ at quadratic order. The connection equation fixes the inverse auxiliary metric and gives $v_{\rm T}/c=(1+\xi B^2)^{-1/2}$ in the rest frame of a timelike vacuum of norm $B$. This reverses the leading speed correction reported in Ref.~\cite{AraujoFilho2026GW}. At fixed source quadrupole and gravitational coupling, the timelike waveform has the Einstein amplitude at the shifted arrival time. For a spacelike vacuum, the third derivative found in the earlier treatment is the first correction from expanding the quadrupole about the unperturbed arrival time. The exact waveform also changes the relative transverse strains.

For a generic wave covector, the two tensor modes travel on the auxiliary cone. Two independent vector modes travel at the speed of light and enter the physical metric when the mixing is nonzero. Exactly perpendicular to a spacelike vacuum, the constraints admit a massive norm oscillation for data homogeneous along the preferred direction. At a particular coupling this oscillation carries positive energy even though its linear metric tide vanishes. For a localized source, the tensor arrival time and the transverse strain ratio probe different projections of the same vacuum. We derive their joint dependence on the vacuum orientation and identify which combinations can already be constrained by multimessenger timing or tested with published polarization and residual measurements~\cite{Abbott2017GWGRB,Abbott2025GWTC3Tests,LVK2026GWTC5Tests}.

\section{Action, vacuum, and auxiliary metric}

We consider the metric--affine bumblebee action with a smooth potential~\cite{DelhomEtAl2021Classical,DelhomEtAl2022Radiative},
\begin{equation}
\begin{gathered}
S=\int\mathrm{d}^4x\sqrt{-g}\left[ \frac{2}{\kap^2}(g^{\mu\nu}+\xi B^\mu B^\nu)R_{(\mu\nu)}(\Gamma) -\frac14 B_{\mu\nu}B^{\mu\nu} -\frac\lambda4(X-x)^2\right],
\end{gathered}
\label{action}
\end{equation}
where $X=g^{\mu\nu}B_\mu B_\nu$, $B_{\mu\nu}=2\partial_{[\mu}B_{\nu]}$, $\lambda>0$, and $\kap^2=32\pi G=4\kappa_{\rm P}^{2}$. We use $c=\hbar=1$. In four dimensions $B_\mu$ has mass dimension one, $\xi$ has dimension $-2$, and $\lambda$ is dimensionless. With the potential normalization of Ref.~\cite{Maluf2014Propagator}, $\lambda=2\lambda_{\rm M}$. Matter couples minimally to $g_{\mu\nu}$ and enters below as an external conserved source.

We use $\eta_{\mu\nu}=\diag(+,-,-,-)$. For the positive Einstein coefficient in Eq.~\eqref{action}, we choose the curvature convention that gives positive kinetic energy to both the free tensor and Maxwell modes,
\begin{equation*}
R_{\mu\nu}=-\partial_\rho\Gamma^\rho_{\mu\nu} +\partial_\nu\Gamma^\rho_{\mu\rho} -\Gamma^\rho_{\rho\lambda}\Gamma^\lambda_{\mu\nu} +\Gamma^\rho_{\nu\lambda}\Gamma^\lambda_{\mu\rho}.
\end{equation*}
With $\partial_\mu\mapsto\ii p_\mu$, the fluctuations about the constant vacuum are
\begin{equation}
g_{\mu\nu}=\eta_{\mu\nu}+\kap h_{\mu\nu},\qquad B_\mu=b_\mu+a_\mu,\qquad x=b_\mu b^\mu. \label{vacuum}
\end{equation}
The background satisfies $V=V^{\prime}=0$, $B_{\mu\nu}=0$, and $R_{\mu\nu}=0$. Its signed norm $x$ distinguishes timelike and spacelike vacua. Unqualified contractions of $b_\mu$ and $p_\mu$ use $\eta^{\mu\nu}$.

We use the abbreviations
\begin{equation*}
\begin{gathered}
u=p^2,\qquad s=b\cdot p,\qquad C=\sqrt{1+\xi x},\qquad d=1+\frac32\xi x,\\ \chi=\frac{C^2}{d},\qquad \stiff=2\lambda\chi^2, \qquad \PP=u+\xi s^2,\\ \alpha=\frac{\xi}{C^2},\qquad w=\frac{\xi}{d}, \qquad z=\frac{\xi^2}{C^2d}=\alpha w.
\end{gathered}
\end{equation*}
The auxiliary variables are regular for $C^2>0$ and $d\ne0$. We first construct the inverse at $u\PP s\ne0$. Section~\ref{exceptional} treats $s=0$ directly, and Eq.~\eqref{dregular} gives the finite generic continuation to $d=0$.

For $S^{(2)}=\tfrac12\Phi K\Phi$, our Gaussian convention is $D^{hh}=\ii\FF$, $\FF=K_{h,\mathrm{eff}}^{-1}$, and $K_{h,\mathrm{eff}}\FF=\Id$. We suppress the factor $(2\pi)^4\delta^4(p+p^{\prime})$ in two point functions. Our Ricci convention is opposite to that of Ref.~\cite{Maluf2014Propagator}. Appendix~\ref{signappendix} gives the dependence on the relative sign of the Einstein and Maxwell terms.


\subsection{Connection equation and auxiliary metric}

Only the symmetric Ricci tensor enters Eq.~\eqref{action}, and the vector field strength is independent of $\Gamma$. The connection equation fixes the torsion up to a projective transformation~\cite{DelhomEtAl2021Classical,DelhomEtAl2022Radiative}. In the torsion free representative, variation with respect to $\Gamma$ gives $\nabla^\Gamma_\lambda\mathcal H^{\mu\nu} -\delta_\lambda^{(\mu}\nabla^\Gamma_\rho\mathcal H^{\nu)\rho}=0$, where $\mathcal H^{\mu\nu}=\sqrt{-g}(g^{\mu\nu}+\xi B^\mu B^\nu)$. Contracting $\lambda$ with $\mu$ first gives $\nabla^\Gamma_\rho\mathcal H^{\nu\rho}=0$ and subsequently $\nabla^\Gamma_\lambda\mathcal H^{\mu\nu}=0$. The solution is the Levi--Civita connection of $q_{\mu\nu}$, defined by
\begin{align}
\sqrt{-q}\,q^{\mu\nu} &=\sqrt{-g}\,(g^{\mu\nu}+\xi B^\mu B^\nu),\label{density}\\ q^{\mu\nu}&=\frac{g^{\mu\nu}+\xi B^\mu B^\nu}{\sqrt{1+\xi X}},\qquad q_{\mu\nu}=\sqrt{1+\xi X}\left(g_{\mu\nu} -\frac{\xi}{1+\xi X}B_\mu B_\nu\right). \label{disformal}
\end{align}
The first relation in Eq.~\eqref{disformal} is Eq.~(7) of Ref.~\cite{DelhomEtAl2022Radiative}. Inverting the rank one deformation gives the covariant metric and $\sqrt{-q}=\sqrt{-g}\sqrt{1+\xi X}$. The curvature term becomes
\begin{equation}
S_{\rm grav}=\frac{2}{\kap^2}\int\mathrm{d}^4x\sqrt{-q}\,R(q). \label{EHq}
\end{equation}
The connection thus carries no independent radiative degree of freedom. The disformal relation still enters the matter response because clocks and test masses couple to $g_{\mu\nu}$.

In the coordinates of \eqref{vacuum}, the two flat background metrics take the form
\begin{equation}
q_{\mu\nu}=Q_{\mu\nu}+\kap H_{\mu\nu},\qquad Q_{\mu\nu}=C\eta_{\mu\nu}-\frac{\xi}{C}b_\mu b_\nu, \qquad Q^{\mu\nu}=\frac{\eta^{\mu\nu}+\xi b^\mu b^\nu}{C}. \label{Q}
\end{equation}
The auxiliary metric satisfies $\sqrt{-Q}=C$, $Q^{\mu\nu}b_\nu=Cb^\mu$, and $p_Q^2\equiv Q^{\mu\nu}p_\mu p_\nu=\frac{\PP}{C}$. A constant change of coordinates can put either background metric in Minkowski form. We choose $\bar g=\eta$ so that velocities refer to rods and clocks built from minimally coupled matter. In these coordinates $Q^{\mu\nu}$ is the matrix inverse of $Q_{\mu\nu}$, whereas raising both indices on $Q_{\mu\nu}$ with $\eta$ gives a different tensor.


\subsubsection{Linearized disformal relations}

Let $Y=q^{\mu\nu}B_\mu B_\nu$. Equation~\eqref{disformal} implies $Y=X\sqrt{1+\xi X}$ and $\left.\frac{\mathrm{d} Y}{\mathrm{d} X}\right|_x=\frac dC$. Writing $H_{bb}=b^\mu b^\nu H_{\mu\nu}$, its variation gives
\begin{equation}
\delta Y=2C\,b\cdot a-\kap C^2H_{bb},\qquad \delta X=\chi(2b\cdot a-\kap C H_{bb}). \label{deltaX}
\end{equation}
In the physical variables the same fluctuation is $\delta X=2b\cdot a-\kap h_{bb}$. Define $U_{\mu\nu}=\frac{\xi}{2C}\eta_{\mu\nu} +\frac{\xi^2}{2C^3}b_\mu b_\nu$ and $D_{\mu\nu}{}^\rho=b_\mu\delta_\nu^\rho+b_\nu\delta_\mu^\rho$. The linear map from the physical to the auxiliary perturbation is $H=Rh+Sa$, $R=C\Id-U\otimes bb$, and $S_{\mu\nu}{}^\rho=\frac1\kap \left(-\frac\xi C D_{\mu\nu}{}^\rho+2U_{\mu\nu}b^\rho\right)$. Here, $(U\otimes bb)h=U_{\mu\nu}b^\alpha b^\beta h_{\alpha\beta}$ and $\Id_{\mu\nu}{}^{\alpha\beta}=\delta_{(\mu}^\alpha\delta_{\nu)}^\beta$.


\section{Quadratic action and kinetic operator}

Since the background field strength vanishes, the Maxwell term at quadratic order depends only on $a_\mu$. The potential contributes $\lambda(\delta X)^2/4$. Equation~\eqref{deltaX} gives
\begin{equation}
S^{(2)}=S_{\rm EH}^{(2)}[H;Q] +\int\mathrm{d}^4x\left[-\frac14 f_{\mu\nu}f^{\mu\nu} -\frac{\lambda\chi^2}{4}(2b\cdot a-\kap C H_{bb})^2\right], \qquad f_{\mu\nu}=2\partial_{[\mu}a_{\nu]}, \label{quadratic}
\end{equation}
where indices on $f_{\mu\nu}$ are raised with $\eta$. The square of the norm fluctuation contains the only mixing in the variables $(H,a)$.


\subsection{Gauge fixing}

The linearized diffeomorphisms act as
\begin{equation}
\delta h_{\mu\nu}=\kap^{-1}(p_\mu\epsilon_\nu+p_\nu\epsilon_\mu),\qquad \delta a_\mu=p_\mu b_\rho\epsilon^\rho, \label{gaugedirections}
\end{equation}
up to a common factor of $\ii$. We fix the four gauge directions with the auxiliary harmonic condition,
\begin{equation}
F_\nu=\partial_Q^\mu H_{\mu\nu}-\frac12\partial_\nu H_Q, \qquad H_Q=Q^{\mu\nu}H_{\mu\nu},\qquad \mathcal L_{\rm gf}=C\,Q^{\mu\nu}F_\mu F_\nu, \label{gauge}
\end{equation}
with $\partial_Q^\mu=Q^{\mu\nu}\partial_\nu$. The Maxwell field has no separate gauge symmetry at generic momentum in the presence of the smooth potential.

For a symmetric matrix $A$, define $\NN(A)_{\mu\nu,\alpha\beta} =\frac12\big(A_{\mu\alpha}A_{\nu\beta} +A_{\mu\beta}A_{\nu\alpha}-A_{\mu\nu}A_{\alpha\beta}\big)$. In four dimensions, contraction of adjacent index pairs gives $\NN(Q^{-1})\NN(Q)=\Id$. The gauge fixed Einstein and Maxwell Hessians read $K_H^{\mu\nu,\alpha\beta}=\PP\,\NN(Q^{-1})^{\mu\nu,\alpha\beta}$ and $K_0^{\mu\nu}=-u\eta^{\mu\nu}+p^\mu p^\nu$. Expanding Eq.~\eqref{EHq} to second order and integrating by parts gives
\begin{equation*}
\mathcal L_{\rm EH}^{(2)}=C\left[ -p_\mu p_\alpha H^{\mu\nu}H^\alpha{}_{\nu} +p_\mu p_\nu H^{\mu\nu}H_Q -\frac12p_Q^2H_Q^2+\frac12p_Q^2H^{\mu\nu}H_{\mu\nu}\right],
\end{equation*}
where indices are raised with $Q$ and the quadratic products pair momenta $-p$ and $p$. Adding the harmonic gauge term yields $\mathcal L_{\rm EH}^{(2)}+\mathcal L_{\rm gf} =\frac\PP2\left(H^{\mu\nu}H_{\mu\nu}-\frac12H_Q^2\right)$, in agreement with $\sqrt{-Q}\,p_Q^2=\PP$.


\subsection{Hessian in the physical variables}
The quadratic form in the original metric and bumblebee fluctuations reads
\begin{equation}
\begin{split}
S_{\rm gf}^{(2)}=\frac12\int\frac{\mathrm{d}^4p}{(2\pi)^4}\Big[ &h_{\mu\nu}(-p)K_{hh}^{\mu\nu,\alpha\beta}h_{\alpha\beta}(p) +2h_{\mu\nu}(-p)K_{ha}^{\mu\nu,\rho}a_\rho(p) +a_\rho(-p)K_{aa}^{\rho\sigma}a_\sigma(p)\Big].
\end{split}
\label{Kfull}
\end{equation}

To express the blocks compactly, let us introduce the following quantities
\begin{align*}
\mathfrak a&=-u+\frac{2\xi^2x\PP}{\kap^2C^2},& \mathfrak c&=-2\lambda-\frac{2\xi^3x\PP}{\kap^2C^4},\\ \mathfrak r&=-\frac{\xi\PP}{\kap},& \mathfrak q&=\lambda\kap+\frac{\xi^2(1+2\xi x)\PP}{\kap C^4},\\ \mathfrak t&=-\frac{\lambda\kap^2}{2} -\frac{\xi^2(3+4\xi x)\PP}{2C^4}.&&
\end{align*}
The tensor appearing in the metric block is
\begin{equation*}
\mathscr X^{\mu\nu,\alpha\beta} =\eta^{\mu\alpha}b^\nu b^\beta+\eta^{\mu\beta}b^\nu b^\alpha +\eta^{\nu\alpha}b^\mu b^\beta+\eta^{\nu\beta}b^\mu b^\alpha.
\end{equation*}
Direct substitution of the linearized disformal relation gives
\begin{align}
K_{hh}^{\mu\nu,\alpha\beta} &=\frac\PP2\left(\eta^{\mu\alpha}\eta^{\nu\beta} +\eta^{\mu\beta}\eta^{\nu\alpha}-\eta^{\mu\nu}\eta^{\alpha\beta}\right) +\frac{\xi\PP}{2}\mathscr X^{\mu\nu,\alpha\beta} +\mathfrak t\,b^\mu b^\nu b^\alpha b^\beta,\label{Khh}\\ K_{ha}^{\mu\nu,\rho} &=\mathfrak r\left(b^\mu\eta^{\nu\rho}+b^\nu\eta^{\mu\rho}\right) +\mathfrak q\,b^\mu b^\nu b^\rho, \qquad K_{ah}^{\rho,\mu\nu}=K_{ha}^{\mu\nu,\rho},\label{Kha}\\ K_{aa}^{\rho\sigma} &=\mathfrak a\,\eta^{\rho\sigma}+p^\rho p^\sigma +\mathfrak c\,b^\rho b^\sigma. \label{Kaa}
\end{align}
A shorter construction of the same blocks uses $\ell^{\mu\nu}=b^\mu b^\nu$ and the disformal maps $R,S$. Before adding the potential, the three Einstein contributions are $R^{\mathsf T}K_H R$, $R^{\mathsf T}K_H S$, and $S^{\mathsf T}K_H S$. The Maxwell term adds $K_0$ to the last block. The potential adds $-\lambda\kap^2\ell\otimes\ell/2$, $\lambda\kap\ell\otimes b$, and $-2\lambda b\otimes b$, respectively.


\subsection{Effective metric operator}
The bumblebee equation at quadratic order is $a_\rho=-(K_{aa}^{-1})_{\rho\sigma} K_{ah}^{\sigma,\alpha\beta}h_{\alpha\beta}$. Introduce the scalar denominator $\mathfrak D=(\mathfrak a+u)(\mathfrak a+\mathfrak c x)-\mathfrak c s^2$. For $\mathfrak a\mathfrak D\ne0$, the vector block has the inverse
\begin{equation}
(K_{aa}^{-1})_{\rho\sigma} =\frac{\eta_{\rho\sigma}}{\mathfrak a} -\frac{(\mathfrak a+\mathfrak c x)p_\rho p_\sigma +\mathfrak c(\mathfrak a+u)b_\rho b_\sigma -\mathfrak c s(b_\rho p_\sigma+p_\rho b_\sigma)}{\mathfrak a\mathfrak D}. \label{indexedvectorblockinverse}
\end{equation}
Substitution into \eqref{Kfull} gives
\begin{align*}
S_{\rm eff}^{(2)} &=\frac12\int\frac{\mathrm{d}^4p}{(2\pi)^4} h_{\mu\nu}(-p)\widehat{\mathcal O}^{\mu\nu,\alpha\beta}(p)h_{\alpha\beta}(p),\\ \widehat{\mathcal O}^{\mu\nu,\alpha\beta} &\equiv K_{h,\mathrm{eff}}^{\mu\nu,\alpha\beta} =K_{hh}^{\mu\nu,\alpha\beta} -K_{ha}^{\mu\nu,\rho}(K_{aa}^{-1})_{\rho\sigma}K_{ah}^{\sigma,\alpha\beta}.
\end{align*}
Writing $\Lambda^{\mu\nu}=b^\mu b^\nu$ and $\Sigma^{\mu\nu}=b^\mu p^\nu+b^\nu p^\mu$, the contractions give the complete four index operator
\begin{equation}
\begin{aligned}
\widehat{\mathcal O}^{\mu\nu,\alpha\beta}(p) ={}&\frac\PP2\left(\eta^{\mu\alpha}\eta^{\nu\beta} +\eta^{\mu\beta}\eta^{\nu\alpha}-\eta^{\mu\nu}\eta^{\alpha\beta}\right) +\mathcal A_X\mathscr X^{\mu\nu,\alpha\beta}\\ &+\mathcal A_\Sigma\Sigma^{\mu\nu}\Sigma^{\alpha\beta} +\mathcal A_{\Lambda\Sigma} (\Lambda^{\mu\nu}\Sigma^{\alpha\beta}+\Sigma^{\mu\nu}\Lambda^{\alpha\beta}) +\mathcal A_\Lambda\Lambda^{\mu\nu}\Lambda^{\alpha\beta},
\end{aligned}
\label{fourindexoperator}
\end{equation}
with coefficients
\begin{align*}
\mathcal A_X&=\frac{\xi\PP}{2}-\frac{\mathfrak r^2}{\mathfrak a},\\ \mathcal A_\Sigma&=\frac{(\mathfrak a+\mathfrak c x)\mathfrak r^2}{\mathfrak a\mathfrak D},\\ \mathcal A_{\Lambda\Sigma} &=\frac{\mathfrak r s(\mathfrak a\mathfrak q-2\mathfrak c\mathfrak r)}{\mathfrak a\mathfrak D},\\ \mathcal A_\Lambda &=\mathfrak t+ \frac{(\mathfrak a+u)[4\mathfrak c\mathfrak r^2 -\mathfrak a\mathfrak q(4\mathfrak r+\mathfrak q x)] +\mathfrak a\mathfrak q^2s^2}{\mathfrak a\mathfrak D}.
\end{align*}
The contractions $K_{ha}^{\mu\nu,\rho}p_\rho =\mathfrak r\Sigma^{\mu\nu}+\mathfrak q s\Lambda^{\mu\nu}$ and $K_{ha}^{\mu\nu,\rho}b_\rho=(2\mathfrak r+\mathfrak q x)\Lambda^{\mu\nu}$ give the coefficients above. This elimination requires $\mathfrak a\mathfrak D\ne0$. A zero of the vector block alone need not be a pole of the coupled system (see Eq.~\eqref{detfull}).

It is important to mention that the Green function in this domain is defined on the ten symmetric metric components by $\widehat{\mathcal O}^{\mu\nu,\rho\sigma}(p) D_{\rho\sigma,\alpha\beta}(p) =\ii\Id^{\mu\nu}{}_{\alpha\beta}$.

\subsection{Algebraic inversion}
The auxiliary variables separate the Einstein and vector inversions. We first work with $Q$, and express the result in the physical $\eta,p,b$ basis of Ref.~\cite{Maluf2014Propagator} in Sec.~\ref{malufbasis}.


\subsubsection{Einstein operator in the auxiliary metric}
Define the auxiliary transverse and longitudinal tensors $\Omega_{\mu\nu}=\frac{p_\mu p_\nu}{p_Q^2}$ and $\Theta_{\mu\nu}=Q_{\mu\nu}-\Omega_{\mu\nu}$. With contractions taken using $Q^{\mu\nu}$, the Barnes--Rivers operators are
\begin{align*}
P_Q^{(2)}&=\tfrac12(\Theta_{\mu\alpha}\Theta_{\nu\beta} +\Theta_{\mu\beta}\Theta_{\nu\alpha})-\tfrac13\Theta_{\mu\nu}\Theta_{\alpha\beta},\\ P_Q^{(1)}&=\tfrac12(\Theta_{\mu\alpha}\Omega_{\nu\beta} +\Theta_{\mu\beta}\Omega_{\nu\alpha} +\Theta_{\nu\alpha}\Omega_{\mu\beta} +\Theta_{\nu\beta}\Omega_{\mu\alpha}),\\ P_Q^s&=\tfrac13\Theta\otimes\Theta,\qquad P_Q^w=\Omega\otimes\Omega, \qquad P_Q^{sw}=\tfrac1{\sqrt3}\Theta\otimes\Omega, \qquad P_Q^{ws}=\tfrac1{\sqrt3}\Omega\otimes\Theta.
\end{align*}
The scalar operators obey $P_Q^{ij}P_Q^{kl}=\delta_{jk}P_Q^{il}$ for $i,j,k,l\in\{s,w\}$, with $P_Q^{ss}=P_Q^s$ and $P_Q^{ww}=P_Q^w$. They act on the scalar subspace complementary to $P_Q^{(1)}$ and $P_Q^{(2)}$.

The mixed index Einstein operator is $\PP(P_Q^{(2)}-2P_Q^s)$ before gauge fixing. The choice \eqref{gauge} gives the dimensionless tensor factor $\mathscr N_Q=P_Q^{(2)}+P_Q^{(1)}-\frac12P_Q^s+\frac12P_Q^w -\frac{\sqrt3}{2}(P_Q^{sw}+P_Q^{ws})$. The scalar block is its own inverse,
\begin{equation*}
\begin{pmatrix}
-\tfrac12&-\tfrac{\sqrt3}{2}\\ -\tfrac{\sqrt3}{2}&\tfrac12
\end{pmatrix}
^{\!2}=
\begin{pmatrix}
1&0\\0&1
\end{pmatrix}
.
\end{equation*}
Thus $\mathscr N_Q^2=\Id$, and lowering the external indices yields
\begin{equation}
(K_H^{-1})_{\mu\nu,\alpha\beta} =\frac1\PP\NN(Q)_{\mu\nu,\alpha\beta}. \label{Hinv}
\end{equation}


\subsubsection{Removing the quadratic mixing}

At $s\ne0$, introduce the longitudinal shift
\begin{equation}
a_\mu=v_\mu+\frac{\kap C}{2s}p_\mu H_{bb}. \label{shift}
\end{equation}
The shift has zero field strength and gives $\delta X=2\chi\,b\cdot v$. The quadratic form separates into
\begin{equation}
S^{(2)}+S_{\rm gf} =\frac12H K_H H+\frac12v K_v v,\qquad K_v^{\mu\nu}=-u\eta^{\mu\nu}+p^\mu p^\nu-\stiff b^\mu b^\nu. \label{diagaction}
\end{equation}
The shift is invertible for $s\ne0$ and has unit determinant. To invert the vector block, we use the tensors $\eta$, $pp$, $bb$, and $bp+pb$. The $bb$ coefficient vanishes, and direct multiplication gives
\begin{equation}
K_v^{-1}=-\frac1u J,\qquad J_{\mu\nu}=\eta_{\mu\nu}-\frac{b_\mu p_\nu+p_\mu b_\nu}{s} +\left(x+\frac u\stiff\right)\frac{p_\mu p_\nu}{s^2}. \label{J}
\end{equation}
The relations $J_{\mu\nu}b^\nu=u p_\mu/(\stiff s)$ and $b^\mu J_{\mu\nu}b^\nu=u/\stiff$ fix the contractions of the potential term. In the source free equation, $p_\mu K_v^{\mu\nu}v_\nu=-\stiff s\,b\cdot v=0$, so a norm fluctuation can survive only on $s=0$.


\section{Physical metric propagator}

The inverse relation is $g=q/\sqrt{1+\xi X}+\xi BB/(1+\xi X)$. Its variation reads
\begin{equation*}
\kap h_{\mu\nu}=\frac{\kap}{C}H_{\mu\nu}+\alpha D_{\mu\nu}{}^\rho a_\rho -\left(\frac{\xi}{2C^2}\eta_{\mu\nu}+\frac{\xi^2}{2C^4}\Lam_{\mu\nu}\right)\delta X,
\end{equation*}
and Eqs.~\eqref{deltaX} and \eqref{shift} give
\begin{equation}
h_{\mu\nu}=L_{\mu\nu}{}^{\alpha\beta}H_{\alpha\beta} +\frac1\kap M_{\mu\nu}{}^\rho v_\rho, \label{htransform}
\end{equation}
where
\begin{align*}
A_{\mu\nu}{}^{\alpha\beta} &=\Id_{\mu\nu}{}^{\alpha\beta}+\frac\xi{2s}\Sig_{\mu\nu}b^\alpha b^\beta, \qquad L=\frac AC,\\ W_{\mu\nu}&=w\eta_{\mu\nu}+z\Lam_{\mu\nu},\qquad M_{\mu\nu}{}^\rho=\alpha D_{\mu\nu}{}^\rho-W_{\mu\nu}b^\rho.
\end{align*}
Since $H$ and $v$ are independent in Eq.~\eqref{diagaction}, the physical metric propagator is
\begin{equation*}
\begin{aligned}
D_{\mu\nu,\alpha\beta} ={}&\ii L_{\mu\nu}{}^{\rho\sigma}(K_H^{-1})_{\rho\sigma,\lambda\tau} L_{\alpha\beta}{}^{\lambda\tau} +\frac{\ii}{\kap^2}M_{\mu\nu}{}^\rho(K_v^{-1})_{\rho\sigma} M_{\alpha\beta}{}^\sigma.
\end{aligned}
\end{equation*}

With $E_{\mu\nu}=Q_{\mu\nu}/C=\eta_{\mu\nu}-\alpha b_\mu b_\nu$, define
\begin{equation}
\GG_{\mu\nu,\alpha\beta} =A_{\mu\nu}{}^{\rho\sigma}\NN(E)_{\rho\sigma,\lambda\tau} A_{\alpha\beta}{}^{\lambda\tau},\qquad \VV_{\mu\nu,\alpha\beta} =M_{\mu\nu}{}^\rho J_{\rho\sigma}M_{\alpha\beta}{}^\sigma. \label{GV}
\end{equation}
The result for $s\ne0$ is
\begin{equation}
\displaystyle \FF_{\mu\nu,\alpha\beta}(p) =\frac{\GG_{\mu\nu,\alpha\beta}}{\PP} -\frac{\VV_{\mu\nu,\alpha\beta}}{\kap^2u}. \label{main}
\end{equation}
The observable metric perturbation is $\delta g=\kap h$ and its covariance is $\ii\kap^2\FF$. The sign of the second term in Eq.~\eqref{main} follows from the Maxwell inverse in Eq.~\eqref{J}.


\subsection{Explicit tensor form}

To display the tensor contractions, let us introduce the quantities shown below
\begin{align*}
R^{b}_{\mu\nu}&=\frac{1+\xi x/2}{C^4}\Lam_{\mu\nu} -\frac{x}{2C^2}\eta_{\mu\nu},\qquad Z_{\mu\nu}=\frac\alpha s\Sig_{\mu\nu}-W_{\mu\nu},\\ \mathcal C_{\mu\nu,\alpha\beta} &=\eta_{\mu\alpha}b_\nu b_\beta+\eta_{\mu\beta}b_\nu b_\alpha +\eta_{\nu\alpha}b_\mu b_\beta+\eta_{\nu\beta}b_\mu b_\alpha.
\end{align*}
The contractions in \eqref{GV} yield
\begin{align}
\GG={}&\NN(E)+\frac\xi{2s}\big(\Sig\otimes R^b+R^b\otimes\Sig\big) +\frac{\xi^2x^2}{8C^4s^2}\Sig\otimes\Sig,\label{Gexpanded}\\ \VV={}&\alpha^2\left[\mathcal C-\frac2s(\Lam\otimes\Sig+\Sig\otimes\Lam) +\frac{x}{s^2}\Sig\otimes\Sig\right]+\frac u\stiff Z\otimes Z. \label{Vexpanded}
\end{align}
We have considered the following definition $(A\otimes B)_{\mu\nu,\alpha\beta}=A_{\mu\nu}B_{\alpha\beta}$. The smooth potential contributes $\FF_{\rm pot}=-\frac1{\kap^2\stiff}Z\otimes Z$. Combining these expressions separates both wave poles from the term proportional to $1/\lambda$,
\begin{equation*}
\begin{aligned}
\FF={}&\frac{1}{\PP}\left[\NN(E)+\frac{\xi}{2s}(\Sig\otimes R^b+R^b\otimes\Sig)
+\frac{\xi^2x^2}{8C^4s^2}\Sig\otimes\Sig\right] \\
&-\frac{\alpha^2}{\kap^2u}\left[\mathcal C-\frac{2}{s}(\Lam\otimes\Sig+\Sig\otimes\Lam)
+\frac{x}{s^2}\Sig\otimes\Sig\right]-\frac{Z\otimes Z}{\kap^2\stiff}.
\end{aligned}
\end{equation*}
Each term is symmetric within and between the two index pairs. Conservation removes the explicit $1/s$ factors from source exchange, as shown in Eq.~\eqref{saturated}.


\subsection{Inverse identity}

The field transformation for the complete system is
\begin{equation*}
\begin{pmatrix}
h\\a
\end{pmatrix}
=\mathbb T
\begin{pmatrix}
H\\v
\end{pmatrix}
,\qquad \mathbb T=
\begin{pmatrix}
L&M/\kap\\T&\Id_4
\end{pmatrix}
,\qquad T_\mu{}^{\alpha\beta}=\frac{\kap C}{2s}p_\mu b^\alpha b^\beta.
\end{equation*}
Applying the field redefinition~\eqref{htransform} to the quadratic action~\eqref{quadratic} gives
\begin{equation}
\mathbb T^{\mathsf T}K\mathbb T=\diag(K_H,K_v),\qquad K^{-1}=\mathbb T\diag(K_H^{-1},K_v^{-1})\mathbb T^{\mathsf T}. \label{fullinverseproof}
\end{equation}
By \eqref{Hinv} and \eqref{J}, its $hh$ block is $\FF$. The Schur complement, in this manner, gives
\begin{equation}
\widehat{\mathcal O}^{\mu\nu,\rho\sigma}D_{\rho\sigma,\alpha\beta}=\ii\Id^{\mu\nu}{}_{\alpha\beta},\qquad K_{h,\mathrm{eff}}\FF=\FF K_{h,\mathrm{eff}}=\Id. \label{inverseidentity}
\end{equation}
The other blocks follow from the same transformation,
\begin{align*}
(K^{-1})_{ha}&=L K_H^{-1}T^{\mathsf T}+\kap^{-1}M K_v^{-1},\\ (K^{-1})_{aa}&=T K_H^{-1}T^{\mathsf T}+K_v^{-1}.
\end{align*}

\subsection{Extended Barnes--Rivers representation}
\label{malufbasis}
We use the fourteen pair symmetric structures of Eq.~(18) in Ref.~\cite{Maluf2014Propagator}. Five are built from the ordinary Barnes--Rivers operators~\cite{Barnes1965,Rivers1964} and nine depend on $b_\mu$. The two scalar transitions occur as a symmetric sum. Products can contain oriented transitions, whose closed algebra is given in Appendix~\ref{closedalgebra}. We use $\eta$ for contractions and define $\omega_{\mu\nu}=\frac{p_\mu p_\nu}{u}$ and $\theta_{\mu\nu}=\eta_{\mu\nu}-\omega_{\mu\nu}$. The ordinary Barnes--Rivers operators~\cite{Barnes1965,Rivers1964}, with all four external indices shown, are
\begin{align*}
P^{(2)}_{\mu\nu,\alpha\beta} &=\frac12(\theta_{\mu\alpha}\theta_{\nu\beta}+\theta_{\mu\beta}\theta_{\nu\alpha}) -\frac13\theta_{\mu\nu}\theta_{\alpha\beta},\\ P^{(1)}_{\mu\nu,\alpha\beta} &=\frac12(\theta_{\mu\alpha}\omega_{\nu\beta}+\theta_{\mu\beta}\omega_{\nu\alpha} +\theta_{\nu\alpha}\omega_{\mu\beta}+\theta_{\nu\beta}\omega_{\mu\alpha}),\\ P^s_{\mu\nu,\alpha\beta}&=\frac13\theta_{\mu\nu}\theta_{\alpha\beta},\qquad P^w_{\mu\nu,\alpha\beta}=\omega_{\mu\nu}\omega_{\alpha\beta},\\ (P^{sw}_{+})_{\mu\nu,\alpha\beta} &=\frac{\theta_{\mu\nu}\omega_{\alpha\beta} +\omega_{\mu\nu}\theta_{\alpha\beta}}{\sqrt3}.
\end{align*}
In Maluf's notation, $P^s=P^{(0-\theta)}$, $P^w=P^{(0-\omega)}$, and $P^{sw}_{+}=P^{(0-\theta\omega)}$.
To display the extended operators compactly, write
\begin{equation*}
\mathcal X(A,B)_{\mu\nu,\alpha\beta} =A_{\mu\alpha}B_{\nu\beta}+A_{\mu\beta}B_{\nu\alpha} +A_{\nu\alpha}B_{\mu\beta}+A_{\nu\beta}B_{\mu\alpha}.
\end{equation*}
With this notation the nine additional tensors of Ref.~\cite{Maluf2014Propagator} are
\begin{align*}
\widetilde\Pi^{(1)}_{\mu\nu,\alpha\beta} &=\tfrac12\mathcal X(\theta,\Sigma)_{\mu\nu,\alpha\beta},\qquad \widetilde\Pi^{(2)}_{\mu\nu,\alpha\beta} =\tfrac12\mathcal X(\theta,\Lambda)_{\mu\nu,\alpha\beta},\\ \widetilde\Pi^{(\theta\Sigma)}_{\mu\nu,\alpha\beta} &=\frac{\theta_{\mu\nu}\Sigma_{\alpha\beta} +\Sigma_{\mu\nu}\theta_{\alpha\beta}}{\sqrt3},\\ \widetilde\Pi^{(\theta\Lambda)}_{\mu\nu,\alpha\beta} &=\frac{\theta_{\mu\nu}\Lambda_{\alpha\beta} +\Lambda_{\mu\nu}\theta_{\alpha\beta}}{\sqrt3},\\ \widetilde\Pi^{(\Lambda\Lambda)}_{\mu\nu,\alpha\beta} &=\Lambda_{\mu\nu}\Lambda_{\alpha\beta},\\ \widetilde\Pi^{(\omega\Lambda-a)}_{\mu\nu,\alpha\beta} &=\mathcal X(\omega,\Lambda)_{\mu\nu,\alpha\beta},\\ \widetilde\Pi^{(\omega\Lambda-b)}_{\mu\nu,\alpha\beta} &=\omega_{\mu\nu}\Lambda_{\alpha\beta}+\Lambda_{\mu\nu}\omega_{\alpha\beta},\\ \widetilde\Pi^{(\omega\Sigma)}_{\mu\nu,\alpha\beta} &=\omega_{\mu\nu}\Sigma_{\alpha\beta}+\Sigma_{\mu\nu}\omega_{\alpha\beta},\\ \widetilde\Pi^{(\Lambda\Sigma)}_{\mu\nu,\alpha\beta} &=\Lambda_{\mu\nu}\Sigma_{\alpha\beta}+\Sigma_{\mu\nu}\Lambda_{\alpha\beta}.
\end{align*}


\subsubsection{Kinetic operator}

Raising all four indices with $\eta$, we express \eqref{fourindexoperator} as
\begin{equation*}
\begin{aligned}
\widehat{\mathcal O}^{\mu\nu,\alpha\beta} ={}&\PP\left[P^{(1)\mu\nu,\alpha\beta} +P^{(2)\mu\nu,\alpha\beta}-\frac12P^{s\,\mu\nu,\alpha\beta} +\frac12P^{w\,\mu\nu,\alpha\beta} -\frac{\sqrt3}{2}P^{sw\,\mu\nu,\alpha\beta}_{+}\right]\\ &+2\mathcal A_X\widetilde\Pi^{(2)\mu\nu,\alpha\beta} +(\mathcal A_X+u\mathcal A_\Sigma) \widetilde\Pi^{(\omega\Lambda-a)\mu\nu,\alpha\beta} +\mathcal A_\Lambda\widetilde\Pi^{(\Lambda\Lambda)\mu\nu,\alpha\beta} +\mathcal A_{\Lambda\Sigma}\widetilde\Pi^{(\Lambda\Sigma)\mu\nu,\alpha\beta}.
\end{aligned}
\end{equation*}
The background tensors enter this basis through
\begin{equation*}
\mathscr X^{\mu\nu,\alpha\beta} =2\widetilde\Pi^{(2)\mu\nu,\alpha\beta} +\widetilde\Pi^{(\omega\Lambda-a)\mu\nu,\alpha\beta},\qquad \Sigma^{\mu\nu}\Sigma^{\alpha\beta} =u\widetilde\Pi^{(\omega\Lambda-a)\mu\nu,\alpha\beta}.
\end{equation*}


\subsubsection{Propagator coefficients}

Choose the ordered basis
\begin{equation*}
\begin{split}
\mathcal B_A=\{&P^{(1)},P^{(2)},P^s,P^w,P^{sw}_{+}, \op{1},\op{2},\op{\theta\Sigma},\op{\theta\Lambda},\op{\Lambda\Lambda},\op{\omega\Lambda-a},\op{\omega\Lambda-b}, \op{\omega\Sigma},\op{\Lambda\Sigma}\}.
\end{split}
\end{equation*}
The expansion has the form
\begin{equation}
\displaystyle D_{\mu\nu,\alpha\beta}=\ii\sum_{A=1}^{14}c_A(\mathcal B_A)_{\mu\nu,\alpha\beta},\qquad c_A=\frac{g_A}{\PP}-\frac{v_A}{\kap^2u}. \label{projectoranswer}
\end{equation}
Table~\ref{coefficients} gives the fourteen pairs $(g_A,v_A)$. For example, the coefficients of $P^{(2)}$ and $\widetilde\Pi^{(2)}$ are $c_2=\frac{1}{\PP}$ and $c_7=-\frac{\alpha}{\PP}-\frac{2\alpha^2}{\kap^2u}$. The second coefficient shows how a single background dependent structure can receive contributions from both poles. With $\widehat{\mathcal O}=\sum_A a_A\mathcal B_A$ and indices raised on the first factor, the inverse identity becomes $\sum_{A,B}a_Ac_B\,\mathcal B_A^{\mu\nu,\rho\sigma}(\mathcal B_B)_{\rho\sigma,\alpha\beta}=\Id^{\mu\nu}{}_{\alpha\beta}$.

The entries in the table follow from Eqs.~\eqref{Gexpanded} and \eqref{Vexpanded} using
\begin{align*}
\NN(\eta)&=P^{(2)}+P^{(1)}-\tfrac12P^s+\tfrac12P^w -\tfrac{\sqrt3}{2}P^{sw}_{+},\\ \mathcal X(\eta,\Lam)&=2\op{2}+\op{\omega\Lambda-a},\\ \eta\otimes\Lam+\Lam\otimes\eta&=\sqrt3\op{\theta\Lambda}+\op{\omega\Lambda-b},\\ \eta\otimes\Sig+\Sig\otimes\eta&=\sqrt3\op{\theta\Sigma}+\op{\omega\Sigma},\\ \Sig\otimes\Sig&=u\op{\omega\Lambda-a},\\ \eta\otimes\eta&=3P^s+P^w+\sqrt3P^{sw}_{+}.
\end{align*}
The coefficient of $\widetilde\Pi^{(1)}$ vanishes in auxiliary harmonic gauge. The saturated residues discussed below are independent of terms that vanish against a conserved source.


\section{Characteristic surfaces and dispersion relations}

\label{poles}

\subsection{Determinant of the coupled operator}
In a symmetric component basis with off diagonal entries normalized by $\sqrt{2}$, the factors in Eq.~\eqref{fullinverseproof} have determinants $\det R=C^6d$, $\det K_H=\frac{\PP^{10}}{C^{10}}$, and $\det K_v=-\stiff u^2s^2$. The unit determinant of the shift \eqref{shift} gives $\det\mathbb T=(C^6d)^{-1}$ and
\begin{equation}
\det K=(C^6d)^2\det K_H\det K_v =-2\lambda C^6\,u^2s^2\PP^{10}. \label{detfull}
\end{equation}
In the original variables $(h,a)$, this determinant extends by continuity to $s=0$ and $d=0$ for $C^2>0$. It includes all harmonic gauge components. The physical multiplicities follow from the constraints and saturated residues.

At generic $s\ne0$, the two characteristic polynomials are $\PP=p^2+\xi(b\cdot p)^2$ and $u=p^2$. The tensor modes propagate on the auxiliary null cone, $\PP=CQ^{\mu\nu}p_\mu p_\nu$. The vector modes propagate on the physical null cone and enter the metric response through $M$. Both poles are simple at $s\ne0$ and $\xi\ne0$. At $\xi=0$ the vector modes decouple from the generic metric response. For $\xi\ne0$ the two cones meet on $s=0$ (Sec.~\ref{exceptional}).

The sign of the tensor correction must be taken into account in a careful manner. Equation~(17) of Ref.~\cite{AraujoFilho2026GW} assigns the rank one deformation $(\eta_{\mu\nu}+\xi b_\mu b_\nu)/C$ to the covariant auxiliary metric. The density equation~\eqref{density} places this deformation in the \emph{contravariant} metric, as in Eq.~(7) of Ref.~\cite{DelhomEtAl2022Radiative}. Inverting it gives the minus sign in $Q_{\mu\nu}$ in Eq.~\eqref{Q}. With the coupling defined by Eq.~\eqref{action} and a timelike vacuum $b^\mu=(B,\mathbf 0)$, the squared tensor speed is $1/(1+\xi B^2)=1-\xi B^2+O(\xi^2 B^4)$. This reverses the leading speed correction in Eq.~(25) of Ref.~\cite{AraujoFilho2026GW}. The difference follows already from the principal part of the field equations.

The Gram invariant used in the metric calculation of Ref.~\cite{Maluf2014Propagator} is $\Delta=(b\cdot p)^2-b^2p^2=s^2-xu$. For $u\PP s\ne0$, Eqs.~\eqref{Gexpanded}, \eqref{Vexpanded}, and \eqref{detfull} are regular on $\Delta=0$. The metric theory of Ref.~\cite{Maluf2014Propagator} has the same tensor pole and, for the conserved source considered below, the same residue on that pole. Its additional Gram singularity is absent here. The Palatini metric instead couples to the Maxwell pole at $u=0$.

\subsection{Tensor dispersion and hyperbolicity}

For $b^\mu=(b_0,\bm b)$ and $p_\mu=(\omega,-\bm k)$, the tensor characteristic is $\PP=A_0\omega^2-2\xi b_0(\bm b\cdot\bm k)\omega -|\bm k|^2+\xi(\bm b\cdot\bm k)^2$, where $A_0=1+\xi b_0^2$. Its roots are
\begin{equation}
\omega_\pm(\bm k)= \frac{\xi b_0(\bm b\cdot\bm k) \pm\sqrt{A_0|\bm k|^2-\xi(\bm b\cdot\bm k)^2}}{A_0}. \label{generaldispersion}
\end{equation}
The quadratic form under the square root has eigenvalues $A_0,A_0,C^2$. In this sense, $A_0>0$ and $C^2>0$ give real, distinct roots at every $\bm k\ne0$. The coordinate time translation is also timelike for $Q$ if $1-\xi|\bm b|^2>0$, since $Q_{00}=(1-\xi|\bm b|^2)/C$. In that frame $\omega_+>0$.

For a timelike vacuum, $b^\mu=(B,0,0,0)$, $C^2=1+\xi B^2$, $\omega^2=\frac{|\bm k|^2}{C^2}$, and $|\bm v_g|=\frac1C$. This speed is isotropic and lies below the speed of light for $\xi>0$ and equals it at $\xi=0$.

For a spacelike vacuum, $b^\mu=(0,0,0,B)$, $C^2=1-\xi B^2$, $\omega^2=k_x^2+k_y^2+C^2k_z^2$, and $\bm v_g=\frac{(k_x,k_y,C^2k_z)}{\omega}$. In particular, $|\bm v_g|^2= \frac{k_x^2+k_y^2+C^4k_z^2}{k_x^2+k_y^2+C^2k_z^2}$. The ray and wave normal are generally oblique to one another. For $0<C^2\le1$ the ray speed is at most unity, with equality for perpendicular propagation or $C=1$.

For a null background, choose $b^\mu=B(1,0,0,1)$ and put $\zeta=\xi B^2$. Since $C=1$, $\omega_\pm= \frac{\zeta k_z\pm\sqrt{(1+\zeta)(k_x^2+k_y^2)+k_z^2}} {1+\zeta}$, with $1+\zeta>0$ makes constant time hypersurfaces spacelike for $Q$, and $1-\zeta>0$ makes $\partial_t$ timelike. For any orientation of the vacuum, the condition $Q_{\mu\nu}v^\mu v^\nu=0$ on a tensor ray implies $\eta_{\mu\nu}v^\mu v^\nu =\frac{\xi}{C^2}(b_\mu v^\mu)^2$. For $\xi\ge0$ a tensor ray lies on or inside the physical light cone. The vector rays lie on that cone for either sign of $\xi$.

\begin{figure}[tbp]
  \centering
  \begin{minipage}[t]{0.5\linewidth}
    \vspace{0pt}
    \centering
    \includegraphics[width=\linewidth]{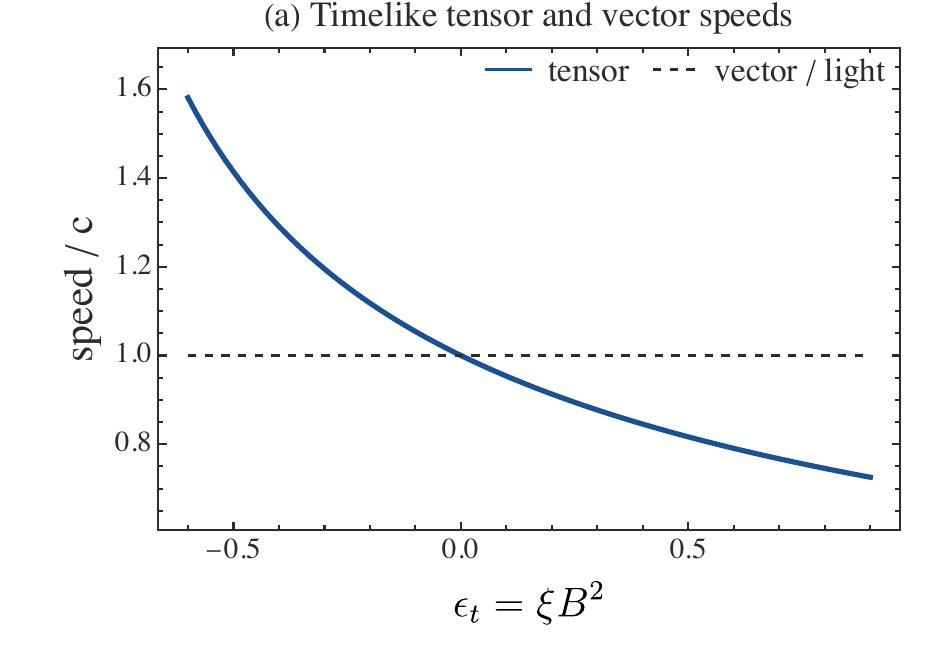}
  \end{minipage}\hfill
  \begin{minipage}[t]{0.47\linewidth}
    \vspace{0pt}
    \centering
    \includegraphics[width=\linewidth]{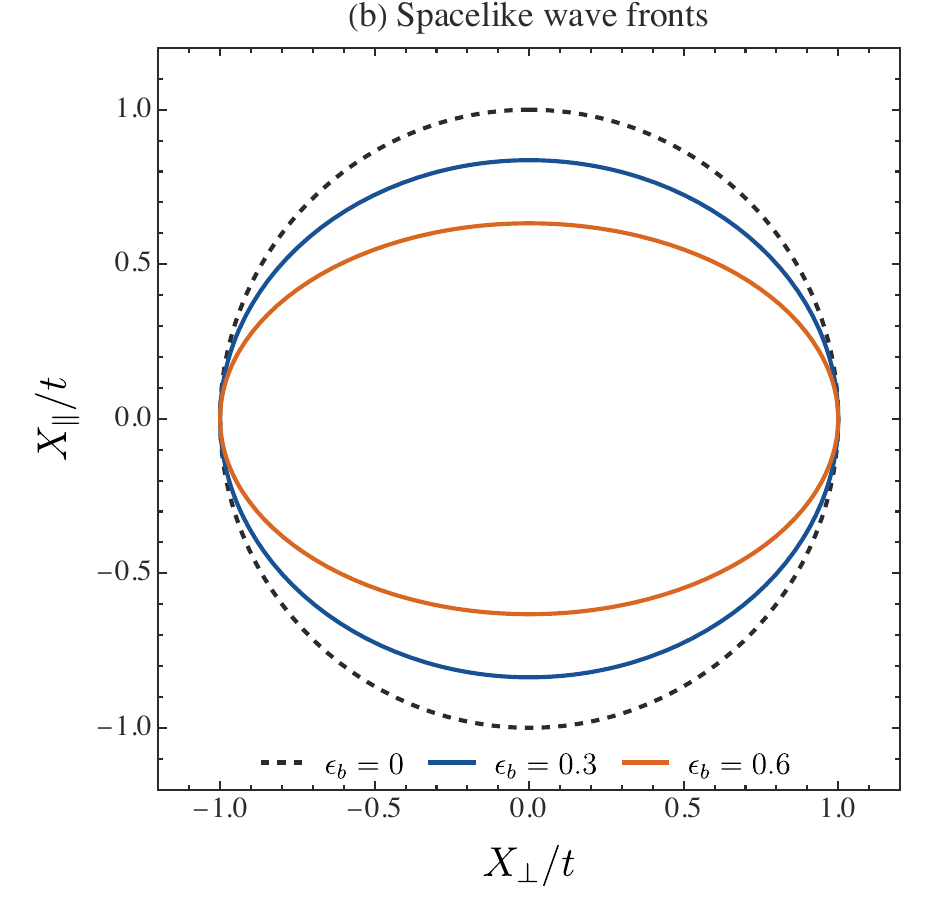}
  \end{minipage}
  \par\medskip
  \includegraphics[width=0.5\linewidth]{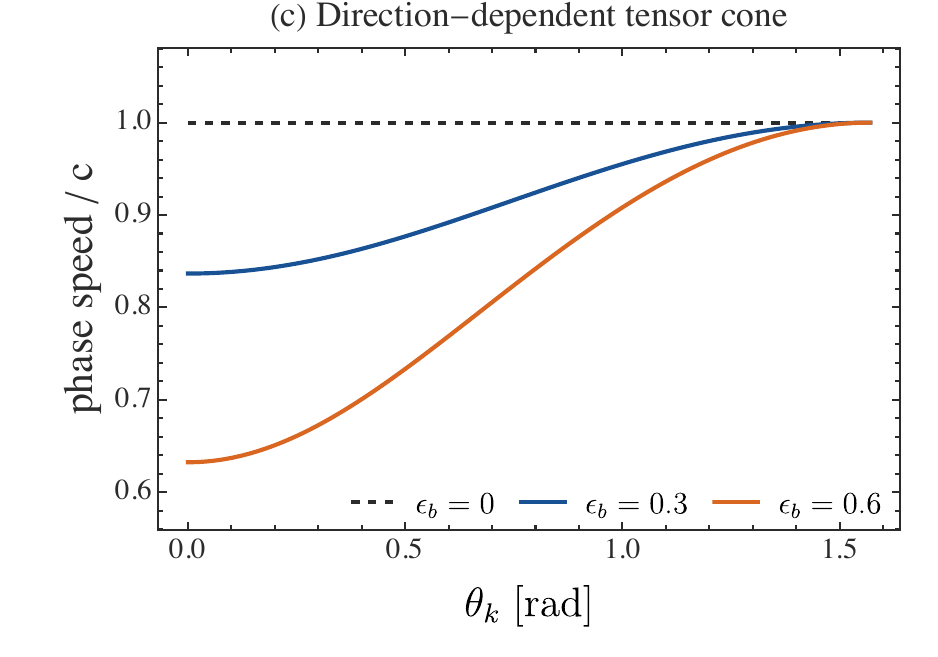}
\caption{Tensor and vector propagation in the physical frame ($c=1$). (i) In the timelike vacuum the tensor speed is $(1+\epsilon_t)^{-1/2}$ and the vector speed is unity. (ii) Meridional sections of the spacelike tensor wave front, $X_\perp^2+X_\parallel^2/(1-\epsilon_b)=t^2$, at fixed $t$. (iii) Tensor phase speed $v_{\rm ph}=\sqrt{1-\epsilon_b\cos^2\theta_k}$, where $\theta_k$ is the angle between the wave normal and the vacuum. The spacelike panels use $\epsilon_b=0,0.3,0.6$.}
  \label{fig:propagation}
\end{figure}

Figure~\ref{fig:propagation} compares the isotropic shift in the timelike vacuum, $\epsilon_t=\xi B^2$, with the directional dependence in the spacelike vacuum, $\epsilon_b=\xi|\bm b|^2$. At fixed time a positive $\epsilon_b$ shortens the wave front along the vacuum direction and preserves its transverse radius.

\section{Conserved source residues}
\label{residues}

\subsection{Saturated propagator}

Let us regard that $T^{\mu\nu}$ is a complex symmetric source satisfying $p_\mu T^{\mu\nu}=0$, and define $\tau=\eta_{\mu\nu}T^{\mu\nu}$, $\beta=b_\mu b_\nu T^{\mu\nu}$, and $j^\mu=T^{\mu\nu}b_\nu$. Conservation implies $T:\Sig=0$ and $p\cdot j=0$. After contracting \eqref{Gexpanded}--\eqref{Vexpanded}, we obtain 
\begin{align}
\mathcal S\equiv T^*\FF T &=\frac{\mathcal R_2}{\PP} -\frac{4\alpha^2}{\kap^2u}j^{*\mu}j_\mu -\frac{|w\tau+z\beta|^2}{\kap^2\stiff},\label{saturated}\\ \mathcal R_2 &=T^{*\mu\nu}T_{\mu\nu}-\frac12|\tau|^2 -2\alpha j^{*\mu}j_\mu +\alpha\operatorname{Re}(\tau^*\beta) +\frac{\alpha^2}{2}|\beta|^2. \label{tensorresidue}
\end{align}
All explicit inverse powers of $b\cdot p$ cancel. The last term, $\mathcal S_{\rm pot} =-\frac{\xi^2}{2\lambda\kap^2C^4} |\tau+\alpha\beta|^2$, is independent of momentum and gives a local interaction between conserved sources. The tensor numerator~\eqref{tensorresidue} coincides with the metric result of Maluf et al.~\cite{Maluf2014Propagator}, Eq.~(42), on the tensor pole. The additional $1/u$ exchange is the distinction in this channel.


\subsection{Tensor pole}
For $\PP=0$ and $\xi s^2\ne0$, the residue with respect to $\PP$ is $\mathcal R_2=T^*\NN(E)T$, with $E=Q/C$. Let us choose an orthonormal frame for $E$ in which $p_a\propto(1,0,0,-1)$, and denote the source components by $\widetilde T^{ab}$. Conservation gives $\widetilde T^{0b}=\widetilde T^{3b}$, leaving $\mathcal R_2\big|_{\PP=0} =\frac12|\widetilde T^{11}-\widetilde T^{22}|^2 +2|\widetilde T^{12}|^2\ge0$ in terms of the two independent transverse amplitudes.

In the timelike rest frame, with $\bm k$ along $z$, the transverse components already have this normalization and give $\mathcal R_2=\frac12|T^{11}-T^{22}|^2+2|T^{12}|^2$. For a spacelike background, orient $\bm k$ along the third axis and write $b^\mu=(0,0,B_2,B_3)$; by defining $c=1-\xi(B_2^2+B_3^2)=C^2$ and $a=1-\xi B_3^2$, so that we have $\omega^2=a|\bm k|^2$. In these coordinates the two squares read~\cite{Maluf2014Propagator}
\begin{align*}
S_1&=aT^{12}+\xi B_2B_3T^{13},\\ S_2&=\frac{(\xi B_2B_3)^2}{a}T^{33} +aT^{22}-cT^{11}+2\xi B_2B_3T^{23},\\ \mathcal R_2&=\frac1c\left(\frac{2|S_1|^2}{a} +\frac{|S_2|^2}{2c}\right)\ge0.
\end{align*}
Both $a$ and $c$ are positive for $C^2>0$.

For a nonzero wave vector, changing from $\PP$ to $\omega$ gives
\begin{equation*}
\operatorname*{Res}_{\omega=\omega_+}\mathcal S =\frac{\mathcal R_2}{\partial_\omega\PP|_{\omega_+}},\qquad \partial_\omega\PP|_{\omega_+} =2\sqrt{A_0|\bm k|^2-\xi(\bm b\cdot\bm k)^2}>0
\end{equation*}
in the frame specified below Eq.~\eqref{generaldispersion}.


\subsection{Vector pole and radiative degrees of freedom}

For $u=0$ and $\xi s^2\ne0$, the residue with respect to $u$ is $\mathcal R_1=-\frac{4\alpha^2}{\kap^2}j^{*\mu}j_\mu$. With $p_\mu=(\omega,0,0,-\omega)$, conservation gives $j^0=j^3$ and $\mathcal R_1=\frac{4\alpha^2}{\kap^2} \left(|j^1|^2+|j^2|^2\right)\ge0$. The residue at $\omega=|\bm k|$ is $\mathcal R_1/(2|\bm k|)$. In the free vector equation, contraction with $p_\mu$ gives $s(b\cdot v)=0$. A nonzero solution for $s\ne0$ satisfies $b\cdot v=0$, $p\cdot v=0$, and $u=0$. The two independent vector amplitudes couple to the transverse components of $T^{\mu\nu}b_\nu$. Their metric residue is of order $\xi^2$ at fixed $b^\mu$.


\section{Constraint hyperplane and norm fluctuations}
\label{exceptional}


\subsection{Quadratic operator at \texorpdfstring{$b\cdot p=0$}{b dot p = 0}}

The shift~\eqref{shift} divides by $s$. To study $s=0$ we instead use the quadratic action~\eqref{quadratic}, with
\begin{equation*}
r=2b\cdot a-\kap C H_{bb},\qquad f=
\begin{pmatrix}
-\kap C\ell\\2b
\end{pmatrix}
,\qquad K_{\rm free}=\diag(K_H,K_0).
\end{equation*}
The potential adds one outer product to the free Hessian, giving $K_{(H,a)}=K_{\rm free}-\frac{\stiff}{4}ff^{\mathsf T}$. On this hyperplane $\PP=u$, and $H=0$, $a_\mu=p_\mu\varphi$ is a null direction. It changes $h_{\mu\nu}$ by $\alpha\Sig_{\mu\nu}\varphi/\kap$, which vanishes upon contraction with a conserved source. For $u\ne0$ each equivalence class has one representative with $p\cdot a=0$. On this subspace, $K_{{\rm free},\perp}^{-1} =\diag\left(\frac{\NN(Q)}u,-\frac\theta u\right)$. From $\ell^{\mu\nu}\NN(Q)_{\mu\nu,\alpha\beta}\ell^{\alpha\beta}=x^2/(2C^2)$ we obtain $f^{\mathsf T}K_{{\rm free},\perp}^{-1}f =-\frac{4x\gamma}{u}$ and $\gamma=1-\frac{\kap^2x}{8}$. The inverse on the quotient is
\begin{equation}
K_\perp^{-1}=K_{{\rm free},\perp}^{-1} +\frac{\stiff u}{4\mathcal R} (K_{{\rm free},\perp}^{-1}f) (K_{{\rm free},\perp}^{-1}f)^{\mathsf T},\qquad \mathcal R=u+\stiff x\gamma. \label{exceptionalinverse}
\end{equation}
The two free field equations give the same denominator,
\begin{equation}
H_{bb}=-\frac{\stiff\kap x^2}{8Cu}r,\qquad b\cdot a=-\frac{\stiff x}{2u}r \quad\Longrightarrow\quad \mathcal R\,r=0. \label{normequation}
\end{equation}
Notice that a nonzero norm fluctuation with $u\ne0$ must consider $\mathcal R=0$.


\subsection{Metric inverse and restricted residue}
Before the longitudinal shift, the physical metric is $h=L_0H+\kap^{-1}Ma$ and $L_0=\frac{\Id}{C}+\frac C2W\otimes\ell$. Define $\mathcal B_r=-\kap^2C^2R^b-4\alpha\Lam+2x\gamma W =\frac{\kap^2 C^2+4\xi}{2d}\big(x\eta-2\Lam\big)$. Applying the map $h=L_0H+Ma/\kap$ to Eq.~\eqref{exceptionalinverse} gives
\begin{equation}
\FF_{s=0,\perp} =\frac1uL_0\NN(Q)L_0^{\mathsf T} -\frac1{\kap^2u}M\theta M^{\mathsf T} +\frac{\stiff}{4\kap^2u\mathcal R}\mathcal B_r\otimes\mathcal B_r. \label{exceptionalmetric}
\end{equation}
A conserved source is insensitive to the null representative. If $x\gamma\ne0$, the pole $u_r=-\stiff x\gamma$ has residue $\operatorname*{Res}_{u=u_r}(T^*\FF_{s=0,\perp}T) =-\frac{|\mathcal B_r:T|^2}{4\kap^2x\gamma}$. For a spacelike vacuum, $x=-B^2$ and $s=0$ fixes $k_\parallel=0$. The pole has positive mass squared,
\begin{equation}
\omega^2=|\bm k_\perp|^2+M_r^2,\qquad M_r^2=\stiff B^2\left(1+\frac{\kap^2B^2}{8}\right)>0. \label{radialmass}
\end{equation}
and nonnegative metric residue. At $\kap^2 C^2+4\xi=0$ one has $\mathcal B_r=0$, so the norm pole drops out of every conserved metric exchange. The norm still oscillates at the frequency in Eq.~\eqref{radialmass}, as follows independently from its canonical action in Sec.~\ref{pe:perpendicular}. Its mass approaches $2\lambda B^2$ as $\kap B\to0$ and $\xi B^2\to0$. The restriction $k_\parallel=0$ is essential. Every superposition of these modes is homogeneous along the vacuum direction, as in the smooth potential model of Ref.~\cite{BluhmFungKostelecky2008}.

For a timelike vacuum, $x=B^2$ and $s=0$ fixes $\omega=0$ in its rest frame. A static Fourier component can satisfy $\mathcal R=0$ at $|\bm k|^2=\stiff B^2\left(1-\frac{\kap^2B^2}{8}\right)$, provided the right side is positive. For a null vacuum $x=0$, the two factors $\mathcal R$ and $u$ coincide.

\subsection{Boundary data and coincident characteristics}
The free vector equation implies $(b\cdot\partial)r=0$. In the timelike rest frame, its initial value fixes the norm for all times. For a purely spatial $b$, decay along the vacuum direction sets $r=0$, while homogeneous boundary data admit the excitation~\eqref{radialmass}. It is worth highlitihng that these choices enter the Green function whenever the longitudinal shift is singular.

For $\xi\ne0$ the two massless characteristics meet at $u=s=0$. A timelike $b$ allows only $p=0$ there. A spacelike $b$ also allows nonzero perpendicular null momenta. On this hyperplane the restricted field equations determine the massless pole, as shown in Sec.~\ref{pe:perpendicular}. For a null $b$, a nonzero null $p$ orthogonal to $b$ must be proportional to it. Conservation then gives $j^\mu=0$ and $\beta=0$ at the intersection. These identities concern the source coupling only. The inverse~\eqref{exceptionalmetric} was constructed for $u\ne0$. Section~\ref{pe:null-mode} examines an exactly collinear plane wave directly in the ungauged equations.

In the generic sector, the Feynman prescription gives $\PP+\ii0$ and $u+\ii0$ in a common time orientation. Extending $1/s$ and $1/s^2$ as distributions also needs prescribing the homogeneous solutions. These factors cancel from the conserved exchange~\eqref{saturated}.


\subsection{Regular limits of the generic inverse}
At $\xi=0$, $C=d=\chi=1$, $\stiff=2\lambda$, and $M=0$. The generic metric kernel becomes
\begin{equation*}
\FF\big|_{\xi=0}=\frac{\NN(\eta)}{p^2} =\frac1{p^2}\left(P^{(2)}+P^{(1)}-\frac12P^s+\frac12P^w -\frac{\sqrt3}{2}P^{sw}_{+}\right).
\end{equation*}
In this view, a conserved source measures the Einstein propagator for $s\ne0$. The separate norm contribution on $s=0$ can survive even at $\xi=0$ because the physical metric enters the norm $X$.

At fixed $u s\ne0$ and $\lambda>0$, expansion in $\xi$ gives
\begin{align}
\GG&=\NN(\eta)+\xi\GG_1+O(\xi^2), \notag
\\ \GG_1&=-\frac12\mathcal C+\frac12(\eta\otimes\Lam+\Lam\otimes\eta) +\frac1{2s}(\Sig\otimes\Lam+\Lam\otimes\Sig) -\frac{x}{4s}(\Sig\otimes\eta+\eta\otimes\Sig), \notag
\\ \FF&=\frac{\NN(\eta)}u+\xi\left[ \frac{\GG_1}u-\frac{s^2}{u^2}\NN(\eta)\right]+O(\xi^2). \label{smallxi}
\end{align}
The vector exchange starts at $O(\xi^2/\kap^2)$. The factor $u^{-2}$ in Eq.~\eqref{smallxi} comes from expanding the displaced simple pole.

To examine $d=0$ without the singular inverse field transformation, write $\overline Z=d\,\frac\alpha s\Sig-\xi(\eta+\alpha\Lam)$. The potential term takes the form
\begin{equation}
\frac1\stiff Z\otimes Z =\frac1{2\lambda C^4}\overline Z\otimes\overline Z. \label{dregular}
\end{equation}
All other terms in Eqs.~\eqref{Gexpanded} and~\eqref{Vexpanded} are independent of $d$. The physical inverse has a finite continuation at $d=0$ for $u\PP s\ne0$, where the full Hessian determinant~\eqref{detfull} is nonzero. At $C=0$ the auxiliary metric is degenerate. The cases $b^\mu=0$ and $\lambda=0$ restore vector gauge freedom (and need a new gauge choice).


\section{Physical degrees of freedom and quadratic energy}
\label{pe:section}

We now evaluate the energy on the constrained phase space. Throughout this reduction
\begin{equation}
C^2>0,\qquad d\ne0, \qquad \lambda>0. \label{pe:domain}
\end{equation}
The analysis of nonzero norm data applies to timelike and spacelike vacua.

\subsection{Constraints and the radiative sector}
\label{pe:radiative}

Since the background norm is constant, its perturbation is the gauge invariant scalar $\delta X=\chi r$. In terms of $r$, Eq.~\eqref{quadratic} reads
\begin{equation}
S^{(2)}=S_{\mathrm{EH}}^{(2)}[H;Q] +\int \mathrm{d}^4x\left(-\frac14f_{\mu\nu}f^{\mu\nu} -\frac{\mathfrak m}{8}r^2\right). \label{pe:action}
\end{equation}
Indices on $f_{\mu\nu}$ are raised with $\eta$. If $\mathcal K_{\mathrm E}$ is the ungauged Einstein operator on $Q$, the free field equations are
\begin{align}
(\mathcal K_{\mathrm E}H)^{\mu\nu} +\frac{\mathfrak m\varkappa C}{4}b^\mu b^\nu r&=0, \label{pe:einstein-eq}\\ \partial_\mu f^{\mu\nu}-\frac{\mathfrak m}{2}b^\nu r&=0. \label{pe:vector-eq}
\end{align}
Antisymmetry of $f^{\mu\nu}$ gives
\begin{equation}
(b\cdot\partial)r=0. \label{pe:transport}
\end{equation}
For $s\ne0$ it follows that $r=0$. The remaining equations are the free Einstein equation on $Q$ and Maxwell equation on $\eta$.

The Einstein constraints and diffeomorphisms admit two transverse, traceless polarizations, with
\begin{equation}
p_Q^\mu H_{\mu\nu}=0,\qquad Q^{\mu\nu}H_{\mu\nu}=0, \qquad p_Q^\mu=Q^{\mu\nu}p_\nu, \qquad \mathcal P=0. \label{pe:tensor-constraints}
\end{equation}
The two vector polarizations obey
\begin{equation}
p^2=0,\qquad p^\mu v_\mu=0,\qquad b^\mu v_\mu=0. \label{pe:vector-constraints}
\end{equation}

For each spatial Fourier wave vector, choose tensor polarizations spatial with respect to the auxiliary unit normal, transverse to the spatial wave covector, and normalized by $e^{(A)}_{\mu\nu}e^{(B)\mu\nu}=\delta^{AB}$ using $Q$. Denote their amplitudes by $\mathsf T_+$ and $\mathsf T_\times$. For the vector write $a_i=A_i^{\mathrm T}+\partial_i\sigma$ and $\partial_i A_i^{\mathrm T}=0$. At nonzero spatial momentum Gauss's equation gives $a_0=\dot\sigma$. The constraint $r=0$ fixes the longitudinal field through $2(b\cdot\partial)\sigma =\varkappa C H_{bb}-2b^iA_i^{\mathrm T}$. Its gradient has zero field strength. Substitution in Eq.~\eqref{pe:action} leaves
\begin{equation*}
S_{\mathrm{rad}}^{(2)}=\frac12\int \mathrm{d}^4x \left[ \sum_{A=+,\times}\mathcal G^{\mu\nu} \partial_\mu\mathsf T_A\partial_\nu\mathsf T_A +\dot A_i^{\mathrm T}\dot A_i^{\mathrm T} -\partial_jA_i^{\mathrm T}\partial_jA_i^{\mathrm T} \right], \qquad \mathcal G^{\mu\nu}=\eta^{\mu\nu}+\xi b^\mu b^\nu.
\end{equation*}

The tensor momenta are $\Pi_A=A_0\dot{\mathsf T}_A+\xi b^0b^i\partial_i\mathsf T_A$, and the Hamiltonian density is
\begin{align}
\mathcal H_{\mathrm{rad}}^{(2)} ={}&\sum_{A=+,\times}\left[ \frac{(\Pi_A-\xi b^0b^i\partial_i\mathsf T_A)^2}{2A_0} +\frac12(\delta^{ij}-\xi b^ib^j) \partial_i\mathsf T_A\partial_j\mathsf T_A\right] +\frac12\Pi_i^{\mathrm T}\Pi_i^{\mathrm T} +\frac12\partial_jA_i^{\mathrm T}\partial_jA_i^{\mathrm T}, \label{pe:energy-radiative}
\end{align}
where $\Pi_i^{\mathrm T}=\dot A_i^{\mathrm T}$. The eigenvalues of the spatial gradient matrix are $1,1,1-\xi|\bm b|^2$. A sufficient condition for positive radiative energy with respect to $\partial_t$ is thus $A_0>0$ and $1-\xi|\boldsymbol b|^2>0$, within the regular domain~\eqref{pe:domain}. In the rest frame of a timelike vacuum or a purely spatial frame of a spacelike vacuum, these inequalities reduce to $C^2>0$.

\subsection{Timelike vacuum and the constrained scalar energy}
\label{pe:timelike}

For $b^\mu=(B,0,0,0)$, $B>0$, Eq.~\eqref{pe:transport} gives $\dot r=0$. A conserved norm can nevertheless carry energy. For a scalar Fourier component with $k\ne0$, choose vanishing spatial shear and longitudinal shift and write $H_{00}=\frac{n}{C}$, $H_{0i}=0$, $H_{ij}=C\psi\delta_{ij}$, and $a_i=\partial_i\sigma$. With $\tau_B=\frac{\varkappa B}{2}$, $m_0^2=\mathfrak m B^2$, and $\gamma_t=1-\frac{\varkappa^2B^2}{8}$, the Lagrangian per real component is
\begin{equation*}
L_{\mathrm{sc}}^{(2)}= -3C^2\dot\psi^2+k^2\psi^2-2k^2n\psi +\frac{k^2}{2}(\dot\sigma-a_0)^2 -\frac{m_0^2}{2}(a_0-\tau_B n)^2.
\end{equation*}
Varying $n$ and $a_0$ gives $m_0^2\tau_B(a_0-\tau_B n)=2k^2\psi$ and $k^2(a_0-\dot\sigma)=m_0^2(a_0-\tau_B n)$. Eliminating both gives
\begin{equation*}
L_{\mathrm{sc}}^{(2)}= -3C^2\dot\psi^2-\frac{2k^2}{\tau_B}\psi\dot\sigma +\left(k^2-\frac{2k^2}{\tau_B^2} +\frac{2k^4}{m_0^2\tau_B^2}\right)\psi^2.
\end{equation*}
The primary constraint $\pi_\sigma=-2k^2\psi/\tau_B$ and its time derivative set $\dot\psi=\pi_\psi=0$. Removing the second class pair gives
\begin{equation*}
S_{\mathrm{sc,red}}^{(2)} =\int \mathrm{d}t\,\frac{\mathrm{d}^3k}{(2\pi)^3} \left[\pi_\sigma\dot\sigma -\frac12\left(\frac{\gamma_t}{k^2}-\frac{1}{m_0^2}\right) \pi_\sigma^2\right], \qquad \pi_\sigma=-\frac{\mathfrak m B}{2}r.
\end{equation*}
Products of Fourier amplitudes pair opposite momenta. The reduced equations are $\dot\pi_\sigma=0$ and $\dot\sigma=\left(\frac{\gamma_t}{k^2}-\frac{1}{m_0^2}\right)\pi_\sigma$, so that a time independent norm can drive linear growth of the longitudinal potential $\sigma$. For $\gamma_t>0$ that drift vanishes at $k^2=m_0^2\gamma_t$, the static condition in Eq.~\eqref{normequation}.

\begin{figure}[tbp]
  \centering
  \includegraphics[width=0.55\linewidth]{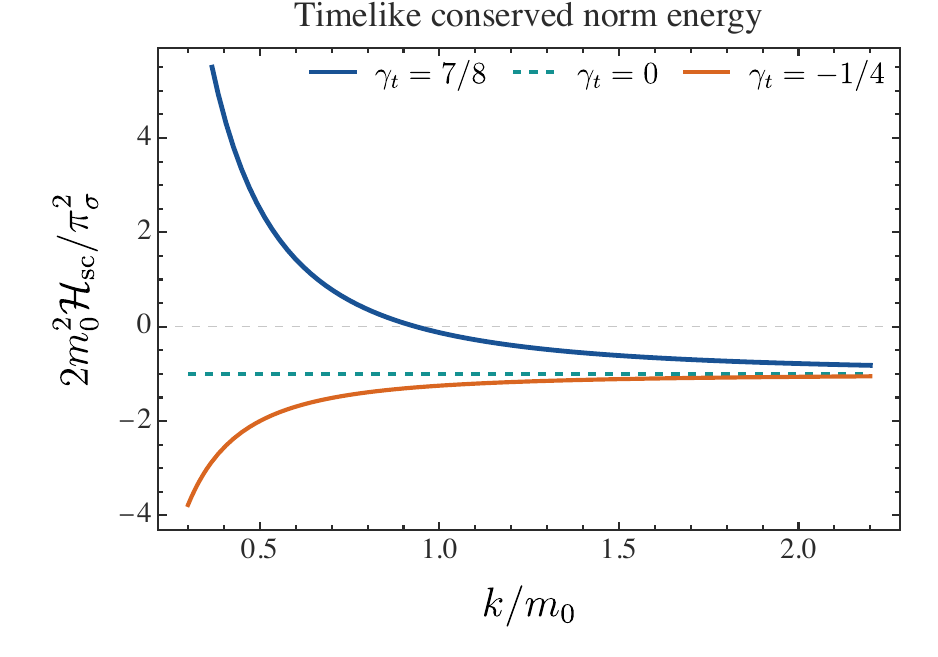}
\caption{Energy of the conserved timelike norm perturbation. The coefficient $2m_0^2\mathcal H_{\rm sc}/\pi_\sigma^2=\gamma_t/(k/m_0)^2-1$ is shown for $\gamma_t=7/8,0,-1/4$. For $\gamma_t>0$ the point at $k/m_0=\sqrt{\gamma_t}$ marks the zero of the coefficient and the static solution.}
  \label{fig:c4}
\end{figure}

Above this wave number the scalar energy is negative. When $\gamma_t\le0$ it is negative at every $k\ne0$ for nonzero $\pi_\sigma$ (Fig.~\ref{fig:c4}). The unrestricted theory therefore contains negative energy initial data even though the two propagating poles have positive residues.

In addition, choosing $r=0$ initially sets $\pi_\sigma=0$ at all times and leaves the positive energy~\eqref{pe:energy-radiative}. A related initial data restriction selects a positive Hamiltonian in flat spacetime bumblebee models with a Maxwell kinetic term~\cite{BluhmEtAl2008Stability}. It is important to point our that $\gamma_t$ includes the effect of mixing with the gravitational constraints.


\subsection{Spacelike vacuum and propagation perpendicular to the background}
\label{pe:perpendicular}

For $b^\mu=(0,0,B,0)$, Eq.~\eqref{pe:transport} becomes $\partial_y r=0$. We consider fields independent of $y$ and work per unit length in that direction. For the sake of simplicity, let us define $T=-\sqrt2\,C H_{yy}$, $A=a_y$, $\beta_B=\frac{\varkappa B}{2\sqrt2}$, and $\gamma_s=1+\beta_B^2$. After solving the remaining Einstein constraints, we may take
\begin{equation}
H_{\mu\nu}=\frac{T}{\sqrt2} \operatorname{diag}(-C,C,-C^{-1},C),\qquad a_\mu=(0,0,A,0). \label{pe:radion-representative}
\end{equation}
The Einstein kinetic term for $T$ is $\tfrac12\partial_a T\partial^a T$ in $(t,x,z)$ with signature $(+,-,-)$. The Maxwell term supplies the same normalization for $A$. Since $r=2B(A+\beta_BT)$, the two fields have Lagrangian
\begin{equation*}
\mathcal L_{TA}^{(2)}= \frac12\partial_aT\partial^aT +\frac12\partial_aA\partial^aA -\frac{\mathfrak m B^2}{2}(A+\beta_BT)^2.
\end{equation*}

\begin{figure}[tbp]
  \centering
  \includegraphics[width=0.55\linewidth]{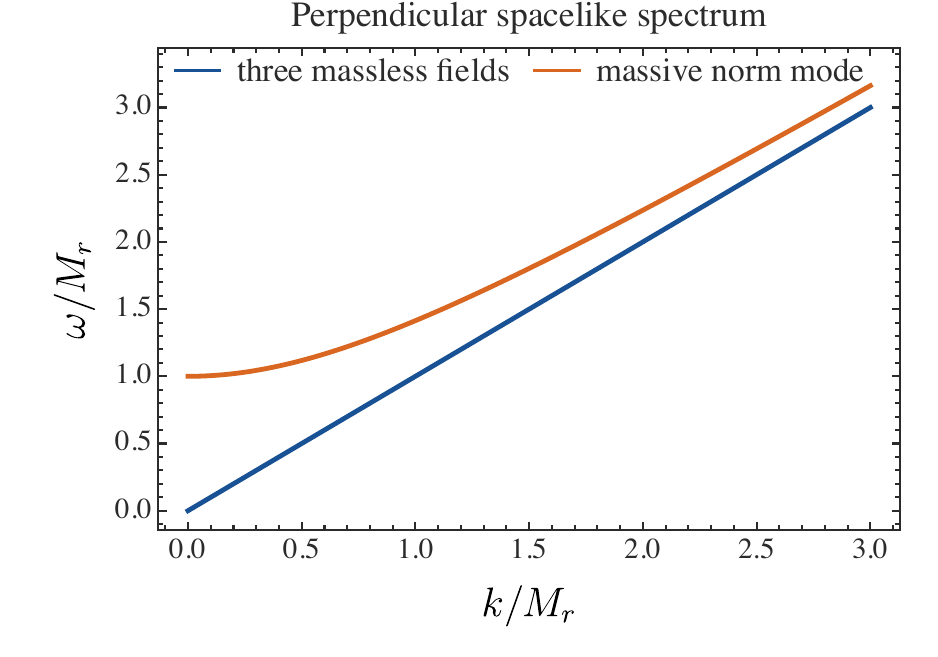}
\caption{Frequencies of the four fields for propagation perpendicular to a spacelike vacuum. The three massless fields $(\Psi,U,V)$ share $\omega=k$ and the norm excitation $\Phi$ obeys $\omega^2=k^2+M_r^2$. Both axes are in units of $M_r$.}
  \label{fig:c5}
\end{figure}

The combinations $\Psi=\frac{T-\beta_BA}{\sqrt{\gamma_s}}$, $\Phi=\frac{A+\beta_BT}{\sqrt{\gamma_s}}$, and $r=2B\sqrt{\gamma_s}\,\Phi$ diagonalize the kinetic and mass terms, giving
\begin{equation*}
\mathcal L_{TA}^{(2)}= \frac12\partial_a\Psi\partial^a\Psi +\frac12\partial_a\Phi\partial^a\Phi -\frac12M_r^2\Phi^2, \qquad M_r^2=\mathfrak m B^2\gamma_s>0.
\end{equation*}
For a wave along $z$ the auxiliary cross amplitude $U=\sqrt2 H_{xy}$ and the transverse Maxwell amplitude $V=a_x$ have canonical massless kinetic terms. Rotational symmetry in the $xz$ plane permits this choice for each perpendicular wave vector. The physical Hamiltonian per unit length is
\begin{equation*}
\mathcal H_{\perp}^{(2)} =\frac12\sum_{q=\Psi,\Phi,U,V} \left(\pi_q^2+|\boldsymbol\nabla_{\perp}q|^2\right) +\frac12M_r^2\Phi^2, \qquad \boldsymbol\nabla_{\perp}=(\partial_x,\partial_z).
\end{equation*}
All four kinetic terms have the same positive sign. The modes $(\Psi,U,V)$ are massless, while $\Phi$ has the mass obtained independently from the pole of the quotient inverse (Fig.~\ref{fig:c5}).

The restricted inverse gives a further check on the massless polarization content. With $b$ along $y$, $p_\mu=(\omega,0,0,-\omega)$, and $T^{\mu\nu}$ a conserved source, the coefficient of $1/u$ in Eq.~\eqref{exceptionalmetric} is
\begin{equation*}
\operatorname*{Res}_{u=0}\mathcal S_{\perp}
=\frac{|T^{11}-T^{22}|^2}{2\gamma_s}
+\left(\frac{2}{C^2}+\frac{4\alpha^2B^2}{\kap^2}\right)|T^{12}|^2 .
\end{equation*}
The first square comes from $\Psi$. Both $U$ and $V$ couple to the same shear component, giving the two terms multiplying $|T^{12}|^2$. Thereby, the three massless fields produce two independent metric patterns. Also, evaluating the inverse directly on $s=0$ is essential for this count.

On an unbounded spatial domain, decay along $y$ excludes a nonzero homogeneous $\Phi$~\cite{BluhmFungKostelecky2008}. It can be excited with compact $y$, or for translation invariant data when energy is quoted per unit length.


\subsection{Collinear propagation in a null vacuum}
\label{pe:null-mode}

A strictly monochromatic solution illustrates why the coincident null characteristic also requires the ungauged equations. Take $b^\mu=B(1,0,0,1)$ and $p_\mu=(\omega,0,0,-\omega)$, with $B\omega\ne0$ with $C=\chi=1$ and $p_Q^\mu=p^\mu=(\omega/B)b^\mu$. The $Q$ trace of Eq.~\eqref{pe:einstein-eq} gives $p^\mu p^\nu H_{\mu\nu}=0$, so $r=2b\cdot a$. The vector equation~\eqref{pe:vector-eq} now gives $(\omega^2-\stiff B^2)r=0$. For $p_\mu=\pm\sqrt{\stiff}\,b_\mu$, a solution with nonzero $r$ has amplitudes $H_{11}=H_{22}=\frac{\kap r}{8}$ and $a_0=\frac{r}{2B}$, with all other components zero. Direct substitution gives $(\mathcal K_{\mathrm E}H)^{\mu\nu}=-\kap r p^\mu p^\nu/4$, which cancels the norm term in Eq.~\eqref{pe:einstein-eq}. The physical transverse perturbation is $\delta g_{11}=\delta g_{22}=(\kap^2+4\xi)r/8$. The mode thus gives an isotropic transverse tide unless this coefficient vanishes. Its harmonic gauge functional is $F_\nu=\kap r p_\nu/8$ with the common Fourier factor $\ii$ suppressed. At $p_Q^2=0$ a gauge transformation of the same plane wave cannot set $F_\nu$ to zero.

The allowed covectors are fixed by $b_\mu$. These plane waves are uniform in the transverse directions and cannot be superposed into a localized packet. Equation~\eqref{pe:energy-radiative} applies to the generic null sector $s\ne0$. The energy of the coincident null sector remains open.

\section{Polarization states of the physical metric}\label{pol:section}

 A freely falling detector follows geodesics of $g_{\mu\nu}$. The perturbation relevant to its motion is $\tilde h_{\mu\nu}\equiv\delta g_{\mu\nu}=\varkappa h_{\mu\nu}$. The inverse disformal relation gives
\begin{equation}
\tilde h_{\mu\nu}=\frac{\varkappa}{C}H_{\mu\nu}+\alpha(b_\mu a_\nu+b_\nu a_\mu)-\frac r2\left(w\eta_{\mu\nu}+z b_\mu b_\nu\right).
\label{pol:physical-metric}
\end{equation}
The auxiliary graviton, the vector fluctuation, and the norm perturbation can  contribute to the same curvature component.

\subsection{Tidal response to a plane wave}\label{pol:tidal}

 Consider a plane wave proportional to $e^{\mathrm i(\omega t-kz)}$, with $k>0$ and $\omega\ne0$. In a freely falling frame initially at rest in the physical background, the relative acceleration is $\ddot X^i=-\mathcal E_{ij}X^j$. For $p_\mu=(\omega,0,0,-k)$, the curvature amplitude is
\begin{equation}
\mathcal E_{ij}=-\frac{\omega^2}{2}\mathsf P_{ij},\qquad
\mathsf P_{ij}=\tilde h_{ij}+\frac{k_i}{\omega}\tilde h_{0j}
 +\frac{k_j}{\omega}\tilde h_{0i}+\frac{k_i k_j}{\omega^2}\tilde h_{00},
 \qquad k_i=k\delta_{i3}.
\label{pol:tidal-definition}
\end{equation}
A metric gauge term $p_\mu\zeta_\nu+p_\nu\zeta_\mu$ cancels from this expression. We resolve the resulting spatial tensor into the usual six tidal patterns~\cite{Eardley1973Polarizations,Will2014Tests},
\begin{equation}
\mathsf P=
\begin{pmatrix}
P_b+P_+&P_\times&P_x\\ P_\times&P_b-P_+&P_y\\ P_x&P_y&P_L
\end{pmatrix}.
\label{pol:six-patterns}
\end{equation}
This decomposition uses the physical wave normal as the $z$ axis and applies for any phase speed. The field equations determine how many of its six coefficients are independent.

 For $s=b\cdot p\ne0$, a tensor mode has $r=0$. Its vector perturbation from Eq.~\eqref{shift} is proportional to $p_\mu$, so the associated term in Eq.~\eqref{pol:physical-metric} drops out of the curvature. We may write $\tilde h_{\mu\nu}^{\mathrm T}\simeq\frac{\varkappa}{C}H_{\mu\nu}$, where $\simeq$ denotes equality up to a metric gauge term. The two constraints in Eq.~\eqref{pe:tensor-constraints} refer to the auxiliary metric $Q$.

 For a vector mode, convenient representatives of Eq.~\eqref{pe:vector-constraints} are
\begin{equation}
A_\mu=(0,A_1,A_2,0),\qquad v_\mu=A_\mu-\frac{b\cdot A}{s}p_\mu,\qquad \omega=k.
\label{pol:vector-representative}
\end{equation}
The two transverse covariant components $A_1,A_2$ fix the metric perturbation $\tilde h_{\mu\nu}^{\mathrm V}\simeq\alpha(b_\mu A_\nu+b_\nu A_\mu)$. For $I,J\in\{1,2\}$, its observable entries are $\mathsf P^{\mathrm V}_{IJ}=-\alpha(b^I A_J+b^J A_I)$, $\mathsf P^{\mathrm V}_{I3}=\alpha(b^0-b^3)A_I$, and $\mathsf P^{\mathrm V}_{33}=0$. The vector contribution to the curvature vanishes at $\xi=0$, although the two Maxwell amplitudes still carry kinetic energy.

\subsection{Timelike background}\label{pol:timelike}

\begin{figure}[tbp]
\centering
\includegraphics[width=110mm]{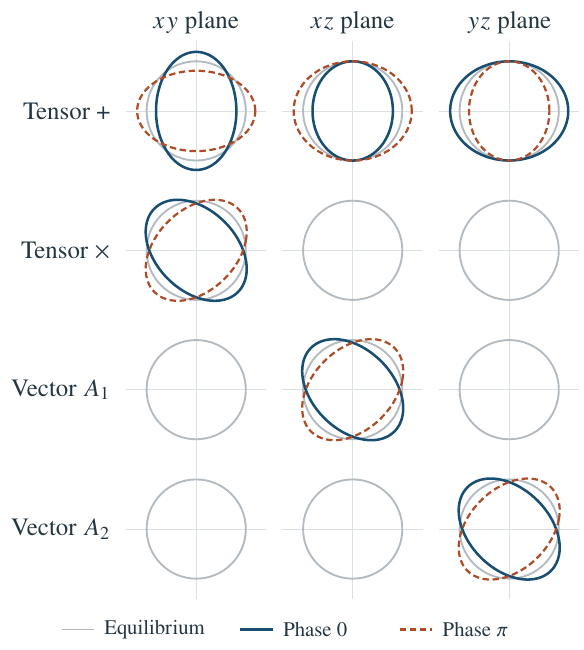}
\caption{Tidal deformations for a timelike vacuum and a wave normal along $z$. Rows show (i) the plus mode, (ii) the cross mode, (iii) the $A_1$ vector mode, and (iv) the $A_2$ vector mode. Columns give the displacement of initially circular rings in the $xy$, $xz$, and $yz$ planes, projected onto their initial planes. Gray circles mark equilibrium. A ring unchanged in projection can still move perpendicular to its plane. Solid blue and dashed vermilion show phases $0$ and $\pi$ of $\delta\mathbf X=-\mathsf P\mathbf X/2$. Each mode is displayed at dimensionless amplitude $0.38$ after its overall field and mixing coefficient is factored out.}
\label{fig:timelike-polarizations}
\end{figure}

 For $b^\mu=(B,0,0,0)$, the auxiliary constraints permit $H_{0\mu}=H_{3\mu}=0$ and $H_{11}+H_{22}=0$. Writing $h_+,h_\times$ for the tensor amplitudes in the physical metric, we obtain
\begin{equation*}
\mathsf P^{\mathrm T}=
\begin{pmatrix}
h_+&h_\times&0\\ h_\times&-h_+&0\\ 0&0&0
\end{pmatrix},
\qquad \omega_{\mathrm T}^2=\frac{k^2}{1+\xi B^2}.
\end{equation*}
The two vector modes produce shears in planes containing the wave normal,
\begin{equation*}
\mathsf P^{\mathrm V}=\alpha B
\begin{pmatrix}
0&0&A_1\\ 0&0&A_2\\ A_1&A_2&0
\end{pmatrix},
\qquad \omega_{\mathrm V}^2=k^2.
\end{equation*}
In Fig.~\ref{fig:timelike-polarizations}, the $A_1$ mode shears the ring in the $xz$ projection and $A_2$ shears it in $yz$. A ring viewed in the transverse $xy$ plane stays circular for either vector mode because the displacement of its particles is along $z$. Liang et al.~\cite{Liang2022Polarizations} found a fifth propagating degree of freedom for a timelike vacuum in the metric theory. Notice that $B\dot r=0$ confines the timelike norm perturbation to zero frequency.

\subsection{Spacelike background at a general angle}\label{pol:oblique}

Choose $b^\mu=(0,0,B_\perp,B_\parallel)$ with $B_\parallel\ne0$. The tensor dispersion relation is $\omega_{\mathrm T}^2=a_{\mathrm T} k^2$, with $a_{\mathrm T}=1-\xi B_\parallel^2$. Let us define $\rho=\frac{a_{\mathrm T}}{C^2}$ and $\vartheta=\frac{\xi B_\perp B_\parallel}{a_{\mathrm T}}$. In the synchronous representative $H_{0\mu}=0$, auxiliary transversality and tracelessness give $H_{3j}=\vartheta H_{2j}$ and $H_{22}=-\rho H_{11}$. Also, let consider that $h_+=(\varkappa/C)H_{11}$ and $h_\times=(\varkappa/C)H_{12}$. The tensor contribution is
\begin{equation}
\mathsf P^{\mathrm T}=
\begin{pmatrix}
h_+&h_\times&\vartheta h_\times\\ h_\times&-\rho h_+&-\rho\vartheta h_+\\ \vartheta h_\times&-\rho\vartheta h_+&-\rho\vartheta^2h_+
\end{pmatrix}.
\label{pol:oblique-tensor}
\end{equation}
In the decomposition~\eqref{pol:six-patterns}, the measured plus coefficient is $P_+=(1+\rho)h_+/2$ and $P_\times=h_\times$. The four remaining coefficients obey
\begin{equation}
P_b=\frac{1-\rho}{2}h_+,\qquad P_x=\vartheta h_\times,\qquad
P_y=-\rho\vartheta h_+,\qquad P_L=-\rho\vartheta^2h_+.
\label{pol:correlations}
\end{equation}
The ray direction is proportional to $(0,-\vartheta,1)$, as follows by differentiating the tensor dispersion with respect to $\boldsymbol k$. Equation~\eqref{pol:oblique-tensor} annihilates this vector. The tidal displacement is transverse to the ray even when it has a component along the wave normal. A transverse trace can remain in either frame because the trace constraint uses $Q$.

\begin{figure}[tbp]
\centering
\includegraphics[width=110mm]{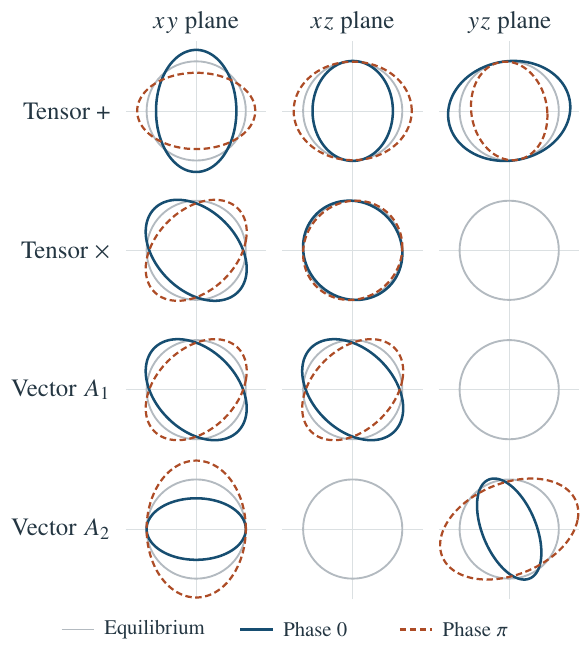}
\caption{Tidal deformations for $\epsilon_b=\xi |\boldsymbol b|^2=0.3$ and $B_\perp=B_\parallel$, using the wave normal, ring planes, phases, and row order of Fig.~\ref{fig:timelike-polarizations}. The tensor rows use $\rho=17/14$ and $\vartheta=3/17$. In the vector rows we factor out $-\alpha B_\parallel A_1$ and $-\alpha B_\parallel A_2$, respectively. All rows use the same display amplitude $0.38$. }
\label{fig:spacelike-eigenmodes}
\end{figure}

 The two vector amplitudes travel at unit speed and give
\begin{equation}
\mathsf P^{\mathrm V}=-\alpha
\begin{pmatrix}
0&B_\perp A_1&B_\parallel A_1\\ B_\perp A_1&2B_\perp A_2&B_\parallel A_2\\ B_\parallel A_1&B_\parallel A_2&0
\end{pmatrix},
\qquad \omega_{\mathrm V}^2=k^2.
\label{pol:oblique-vector}
\end{equation}
For $B_\perp=0$, the tensor reduces to the usual transverse plus and cross patterns and $\omega_{\mathrm T}^2=C^2k^2$. At an oblique angle, Eq.~\eqref{pol:correlations} gives a mixture of tidal patterns from two tensor fields, a feature also found in metric bumblebee gravity~\cite{Liang2022Polarizations}. The Palatini theory supplies the additional independent vector pair in Eq.~\eqref{pol:oblique-vector}. In Fig.~\ref{fig:spacelike-eigenmodes}, $A_1$ now shears both the $xy$ and $xz$ rings. A single vector amplitude produces both ellipses because the vacuum has components along $y$ and $z$.

\begin{figure}[tbp]
  \centering
  \includegraphics[width=0.6\linewidth]{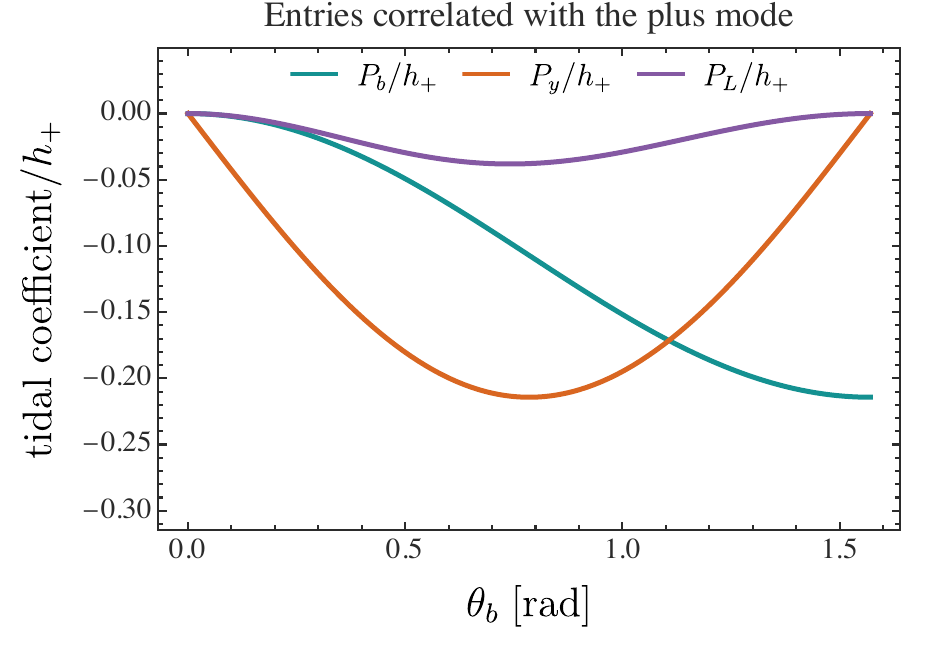}
\caption{Breathing, mixed $yz$, and longitudinal tidal coefficients of the spacelike plus tensor mode for $\epsilon_b=0.3$, relative to $h_+=\mathsf P^{\mathrm T}_{11}$. The angle $\theta_b$ is measured from the vacuum to the wave normal, with $0\leq\theta_b<\pi/2$. The open circles mark the limiting values at $\pi/2$. The mixed and longitudinal coefficients both tend to zero. }
  \label{fig:c7}
\end{figure}

\begin{figure}[tbp]
  \centering
  \includegraphics[width=0.6\linewidth]{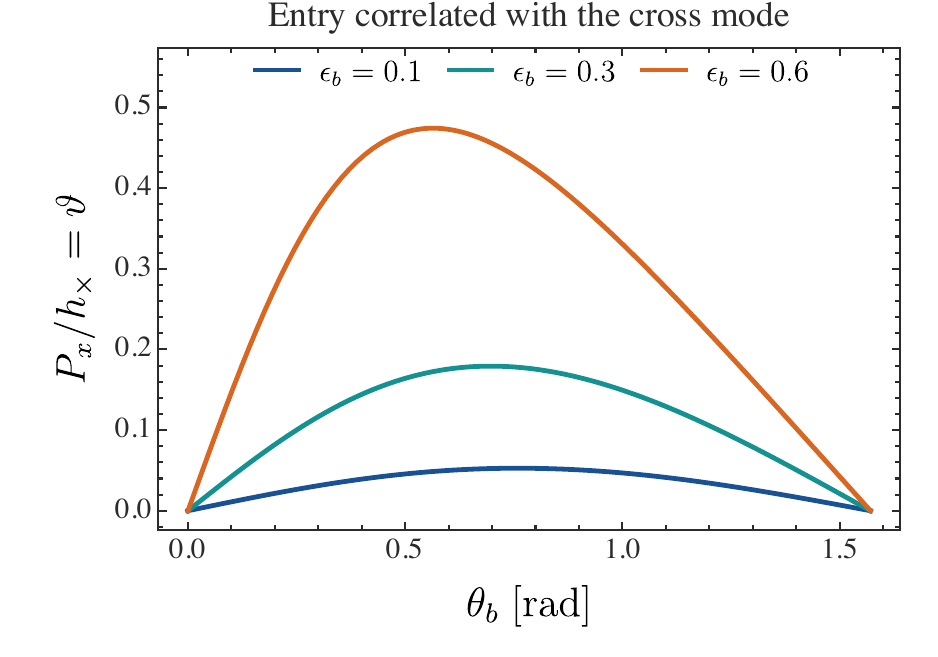}
\caption{Mixed $xz$ coefficient $P_x/h_\times=\vartheta$ of the spacelike cross tensor mode at the indicated couplings. The open circle marks the common limit at perpendicular incidence. The maximum occurs at $\tan\theta_b=\sqrt{1-\epsilon_b}$ for $0<\epsilon_b<1$.}
  \label{fig:c8}
\end{figure}

 Let $\theta_b$ denote the angle between the wave normal and $\boldsymbol b$. Figures~\ref{fig:c7} and \ref{fig:c8} illustrate the angular dependence of Eq.~\eqref{pol:correlations}. At small $|\epsilon_b|$, the transverse trace and mixed components are linear in $\epsilon_b$, while the longitudinal component first appears at order $\epsilon_b^2$. The trace approaches the finite value $P_b/h_+=-\epsilon_b/[2(1-\epsilon_b)]$ as $\theta_b\to\pi/2$. At exactly perpendicular propagation the field constraints change, as discussed below.

\subsection{Exactly perpendicular propagation}\label{pol:perpendicular}

 For $b^\mu=(0,0,B,0)$ and propagation along $z$, the generic vector representative~\eqref{pol:vector-representative} is singular. We use the regular variables $(\Psi,\Phi,U,V)$ of Sec.~\ref{pe:perpendicular}. The massless field $\Psi$ has $T=\Psi/\sqrt{\gamma_s}$, $A=-\beta_B\Psi/\sqrt{\gamma_s}$, and $r=0$. The two terms in Eq.~\eqref{pol:physical-metric} proportional to $H_{yy}$ and $a_y$ combine to give
\begin{equation}
\mathsf P^{\Psi}=\frac{\varkappa\Psi}{\sqrt{2\gamma_s}}
\begin{pmatrix}
1&0&0\\ 0&-1&0\\ 0&0&0
\end{pmatrix},
\qquad \omega^2=k^2.
\label{pol:perpendicular-plus}
\end{equation}
The massless fields $U$ and $V$ contribute to a single cross pattern,
\begin{equation}
\mathsf P^{U,V}=\left(\frac{\varkappa U}{\sqrt2 C}-\alpha B V\right)
\begin{pmatrix}
0&1&0\\ 1&0&0\\ 0&0&0
\end{pmatrix}.
\label{pol:perpendicular-cross}
\end{equation}
The massless map from fields to curvature thus has rank two. A wave with $\Psi=0$ and $\varkappa U/(\sqrt2 C)=\alpha B V$ can carry positive energy while producing zero linear tidal acceleration.

\begin{figure}[tbp]
  \centering
  \includegraphics[width=0.6\linewidth]{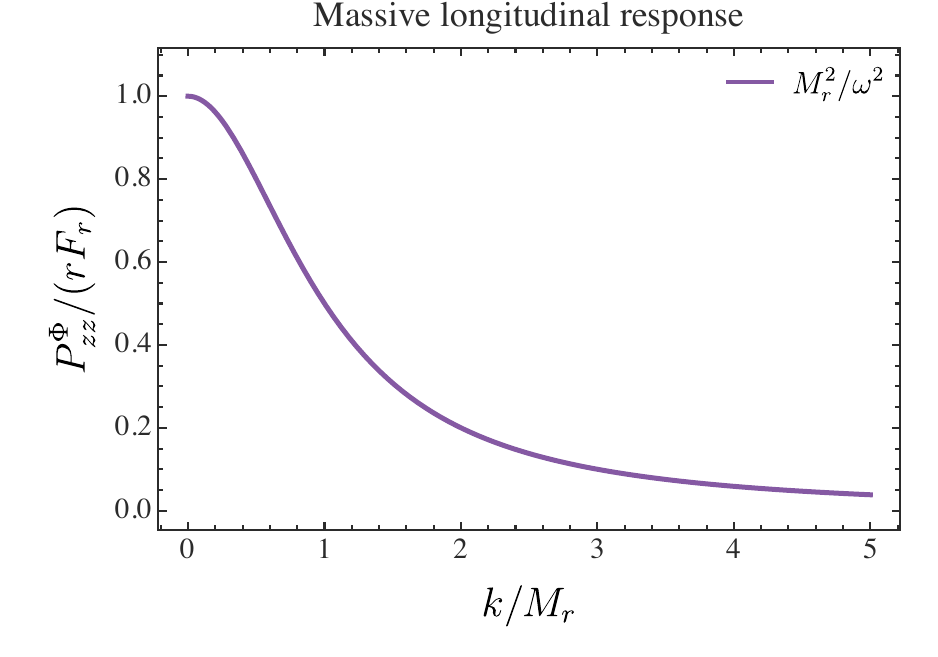}
\caption{Ratio of the longitudinal to $xx$ tidal coefficient for the massive spacelike norm mode, $\mathsf P_{zz}^{\Phi}/\mathsf P_{xx}^{\Phi}=[1+(k/M_r)^2]^{-1}$ for $rF_r\ne0$.}
  \label{fig:c6}
\end{figure}

 The massive field $\Phi$ has $T=\frac{\beta_B\Phi}{\sqrt{\gamma_s}}$, $A=\frac{\Phi}{\sqrt{\gamma_s}}$, $r=2B\sqrt{\gamma_s}\,\Phi$, and $\omega^2=k^2+M_r^2$. In the auxiliary harmonic representative of Eq.~\eqref{pe:radion-representative}, its physical metric is $\tilde h^{\Phi}_{\mu\nu}=r F_r\operatorname{diag}(-1,1,-1,1)$, with $F_r=\frac{\varkappa^2}{8\gamma_s}+\frac w2 =\frac{\varkappa^2 C^2+4\xi}{8\gamma_s d}$. The cancellation in the transverse trace follows from $w(1-\alpha B^2/2)=\alpha$ and $\gamma_s-1=\varkappa^2 B^2/8$. The time component of the metric contributes to the longitudinal curvature in Eq.~\eqref{pol:tidal-definition}. Using $1-k^2/\omega^2=M_r^2/\omega^2$, we find
\begin{equation}
\mathsf P^{\Phi}=rF_r\operatorname{diag}\!\left(1,-1,\frac{M_r^2}{\omega^2}\right).
\label{pol:massive-tidal}
\end{equation}
Equation~\eqref{pol:massive-tidal} ties the longitudinal displacement to the plus amplitude and gives zero transverse trace. The longitudinal and $xx$ responses are comparable at $k\ll M_r$ and their ratio falls as $M_r^2/k^2$ at $k\gg M_r$ when $F_r\ne0$ (Fig.~\ref{fig:c6}). At $\varkappa^2 C^2+4\xi=0$, the entire linear metric response vanishes even though $\Phi$ carries positive energy. This cancellation is possible within the regular domain for $\varkappa^2B^2<4$ and $\xi=-\varkappa^2/(4-\varkappa^2B^2)$. A nonzero $r$ is homogeneous along the vacuum direction. Imposing decay in that direction leaves only the massless patterns~\eqref{pol:perpendicular-plus} and~\eqref{pol:perpendicular-cross} in this sector.

\section{Gravitational radiation from localized sources} \label{rad:section}

A conserved matter source excites both radiative poles of the physical metric. We use the retarded multipole construction of Refs.~\cite{AraujoFilho2026GW,Amarilo2024GW} and evaluate the source projection with the residues of Eq.~\eqref{main}.

\subsection{Retarded response to a conserved source}\label{rad:source-response}

For a weak source minimally coupled to the physical metric, with no direct bumblebee current, the interaction is $S_{\mathrm{int}}^{(1)} =-\frac{\varkappa}{2}\int \mathrm{d}^4x\,h_{\mu\nu}T^{\mu\nu}$ and $\partial_\mu T^{\mu\nu}=0$. We impose retarded boundary conditions in the positive energy radiative sector and take the source to have no independently specified incoming norm excitation. The following radiation formulas apply to oscillatory modes with $s\ne0$. A source and data invariant along a spacelike vacuum require the restricted inverse of Sec.~\ref{exceptional}.

Varying the quadratic action gives
\begin{equation}
(K_{h,\mathrm{eff}}h)^{\mu\nu} =\frac{\varkappa}{2}T^{\mu\nu}, \qquad h_{\mu\nu}(p) =\frac{\varkappa}{2} \mathcal F_{\mu\nu,\alpha\beta}(p)T^{\alpha\beta}(p), \label{rad:response}
\end{equation}
with $\mathcal F$ carring the retarded prescription. Source conservation sets $\Sigma_{\alpha\beta}T^{\alpha\beta}=0$. Terms proportional to $\Sigma_{\mu\nu}$ on the free indices are pure gauge, so
\begin{equation*}
\begin{split}
(\mathcal F T)_{\mu\nu}\simeq{}& \frac{\mathcal N(E)_{\mu\nu,\alpha\beta}T^{\alpha\beta}} {\mathcal P} -\frac{2\alpha^2}{\varkappa^2u} (b_\mu j_\nu+b_\nu j_\mu) -\frac{W_{\mu\nu}}{\varkappa^2\mathfrak m} (w\tau+z\beta).
\end{split}
\end{equation*}

The tensor and vector kernels obey
\begin{equation*}
\begin{split}
\mathcal D_{\mathcal P}G_{\mathcal P}^{\mathrm{ret}}(x) &=\delta^{(4)}(x), \qquad \mathcal D_{\mathcal P} =\Box+\xi(b\!\cdot\!\partial)^2,\\ \Box G_0^{\mathrm{ret}}(x)&=\delta^{(4)}(x), \qquad G_{\mathcal P}^{\mathrm{ret}}(x)=G_0^{\mathrm{ret}}(x)=0 \quad (x^0<0).
\end{split}
\end{equation*}
Since the Fourier symbol of $\mathcal D_{\mathcal P}$ is $-\mathcal P$, Eq.~\eqref{rad:response} becomes
\begin{equation*}
\begin{split}
h_{\mu\nu}^{\mathrm{ret}}(x)\simeq{}& -\frac{\varkappa}{2}\mathcal N(E)_{\mu\nu,\alpha\beta} \int \mathrm{d}^4y\,G_{\mathcal P}^{\mathrm{ret}}(x-y)T^{\alpha\beta}(y)\\ &+\frac{\alpha^2}{\varkappa}\int \mathrm{d}^4y\,G_0^{\mathrm{ret}}(x-y) [b_\mu j_\nu(y)+b_\nu j_\mu(y)] -\frac{W_{\mu\nu}}{2\varkappa\mathfrak m} [w\tau(x)+z\beta(x)].
\end{split}
\end{equation*}
The last term vanishes outside the source. The first two terms have distinct support on the tensor and vector cones for generic directions. Anisotropic retarded kernels also enter the effective theory of radiation developed in Ref.~\cite{Bailey2024Radiation}. Indeed,  their weights follow from the coupled metric and vector equations.


\subsection{Tensor radiation in the timelike vacuum}\label{rad:timelike}

In the rest frame of a timelike vacuum, $\mathcal D_{\mathcal P}=C^2\partial_t^2-\nabla^2$. Its retarded inverse is
\begin{equation*}
G_{\mathrm t}^{\mathrm{ret}}(t,\mathbf X) =\int\frac{\mathrm{d}\omega\,\mathrm{d}^3k}{(2\pi)^4} \frac{e^{i\omega t-i\mathbf k\cdot\mathbf X}} {\mathbf k^2-C^2(\omega-i0)^2}.
\end{equation*}
For $t>0$, closing the contour in the upper half plane encloses both poles and yields
\begin{equation*}
\int\frac{\mathrm{d}\omega}{2\pi} \frac{e^{i\omega t}}{k^2-C^2(\omega-i0)^2} =\Theta(t)\frac{\sin(kt/C)}{Ck}.
\end{equation*}
With $R=|\mathbf X|$, the remaining integral is
\begin{equation*}
\begin{split}
G_{\mathrm t}^{\mathrm{ret}}(t,R) &=\frac{\Theta(t)}{2\pi^2CR} \int_0^\infty \mathrm{d}k\,\sin(kR)\sin(kt/C) =\frac{\delta(t-CR)}{4\pi R},\qquad R>0.
\end{split}
\end{equation*}
The temporal Fourier kernel satisfies $C^2\partial_tG_{\mathrm t}^{\mathrm{ret}}(0^+,\mathbf k)=1$. This jump fixes the normalization of the spherical pulse.

For an observer at $\mathbf x=R\mathbf n$ with $|\mathbf n|=1$,
\begin{equation*}
\begin{split}
\int \mathrm{d}^4y\,G_{\mathrm t}^{\mathrm{ret}}(x-y)T^{\mu\nu}(y) &=\frac1{4\pi}\int \mathrm{d}^3y\, \frac{T^{\mu\nu}(t-C|\mathbf x-\mathbf y|,\mathbf y)} {|\mathbf x-\mathbf y|}\\ &=\frac1{4\pi R}\int \mathrm{d}^3y\, T^{\mu\nu}(t-CR+C\mathbf n\cdot\mathbf y,\mathbf y) +O(R^{-2}).
\end{split}
\end{equation*}
For source size $L$ and characteristic angular frequency $\Omega$, the quadrupole approximation requires $\Omega CL\ll1$, $R\gg L$, and $\Omega CR\gg1$. We keep the propagation time $CR$ exact.

We will define the mass quadrupole by $I^{ij}(t)=\int \mathrm{d}^3y\,y^iy^jT^{00}(t,\mathbf y)$, as usual in the literatyre. Twice integrating $\partial_\mu T^{\mu\nu}=0$ by parts gives
\begin{equation}
\begin{split}
\dot I^{ij} &=\int \mathrm{d}^3y\,[y^iT^{0j}+y^jT^{0i}],\\ \ddot I^{ij} &=-\int \mathrm{d}^3y\,[y^i\partial_kT^{kj} +y^j\partial_kT^{ki}] =2\int \mathrm{d}^3y\,T^{ij}.
\end{split}
\label{rad:quadrupole-identity}
\end{equation}
The surface terms vanish for a localized source. For a bound system, $T^{\mu\nu}$ includes the stresses that sustain the motion at this order~\cite{PoissonWill2014}.

The tensor residue projects the source onto the plane perpendicular to $\mathbf n$. Write
\begin{equation*}
\begin{split}
\pi_{ij}&=\delta_{ij}-n_in_j,\\ \mathbb T^{(\mathrm t)}_{ij,kl} &=\frac12(\pi_{ik}\pi_{jl}+\pi_{il}\pi_{jk} -\pi_{ij}\pi_{kl}).
\end{split}
\end{equation*}
On the outgoing tensor cone, conservation gives $T^{0i}=Cn_jT^{ij}$ and $T^{00}=C^2n_in_jT^{ij}$. Inserting these identities into the tidal response of $\mathcal N(E)T$ gives $\mathbb T^{(\mathrm t)}_{ij,kl}T^{kl}$. In synchronous coordinates the leading quadrupole field is
\begin{equation}
h^{\mathrm T,t}_{ij}(t,R\mathbf n) =-\frac{2G}{\varkappa R}\, \mathbb T^{(\mathrm t)}_{ij,kl}(\mathbf n) \ddot I^{kl}(t-CR). \label{rad:time-wave}
\end{equation}
An arm along $\mathbf e$ measures $\delta L/L=-\varkappa h_{ij}e^ie^j/2$. At fixed action coupling $G$ and physical quadrupole, the timelike vacuum changes the travel time and leaves the tensor amplitude at its Einstein value. Ref.~\cite{AraujoFilho2026GW} obtained a factor $v_{\mathrm t}^{-2}$ for a tensor source assigned to a wave equation with unit coefficient of $\partial_t^2$. Dividing our sourced equation by $C^2$ also multiplies its right hand side by $C^{-2}$, which cancels the factor $v_{\mathrm t}^{-2}=C^2$ in that normalized Green function. This comparison accounts for the Green function normalization. Noticet that the two calculations also use different background metric conventions for the reported speeds.


\subsection{Tensor radiation in the spacelike vacuum}\label{rad:spacelike}

In a frame with $b^0=0$, the spacelike tensor operator is $\mathcal D_{\mathcal P} =\partial_t^2-\mathsf M^{ij}\partial_i\partial_j$, $\mathsf M^{ij}=\delta^{ij}-\xi b^ib^j$, and $\det\mathsf M=C^2$. For $C^2>0$ the spatial matrix is positive definite. Splitting the wave vector into components parallel and perpendicular to $\mathbf b$ gives
\begin{equation*}
\begin{split}
G_{\mathrm s}^{\mathrm{ret}}(t,\mathbf X) &=\int\frac{\mathrm{d}\omega\,\mathrm{d}^3k}{(2\pi)^4} \frac{e^{i\omega t-i\mathbf k\cdot\mathbf X}} {k_\perp^2+C^2k_\parallel^2-(\omega-i0)^2} =\Theta(t)\int\frac{\mathrm{d}^3k}{(2\pi)^3} e^{-i\mathbf k\cdot\mathbf X} \frac{\sin\!\left(t\sqrt{k_\perp^2+C^2k_\parallel^2}\right)} {\sqrt{k_\perp^2+C^2k_\parallel^2}}.
\end{split}
\end{equation*}
Set $q_\parallel=Ck_\parallel$ and $\mathbf q_\perp=\mathbf k_\perp$. The volume element becomes $\mathrm{d}^3k=\mathrm{d}^3q/C$, and the Fourier phase contains the distance
\begin{equation}
R_{\mathrm s}(\mathbf X) =\sqrt{X_i(\mathsf M^{-1})_{ij}X_j} =\sqrt{X_\perp^2+\frac{X_\parallel^2}{C^2}}. \label{rad:anisotropic-distance}
\end{equation}
The ordinary massless kernel in the new coordinates gives
\begin{equation}
G_{\mathrm s}^{\mathrm{ret}}(t,\mathbf X) =\frac{\delta\!\left(t-R_{\mathrm s}(\mathbf X)\right)} {4\pi C R_{\mathrm s}(\mathbf X)}. \label{rad:space-green}
\end{equation}
The surfaces $R_{\mathrm s}=t$ are ellipsoids. Their travel time and the amplitude factor $1/(CR_{\mathrm s})$ follow from the same matrix $\mathsf M$.

The spatial phase gradient is
\begin{equation}
\nu_i=\partial_{x^i}R_{\mathrm s} =\frac{(\mathsf M^{-1})_{ij}x^j}{R_{\mathrm s}}, \qquad \nu_i\mathsf M^{ij}\nu_j=1. \label{rad:slowness}
\end{equation}
Here spatial matrix products are Euclidean. For a bounded source, Eq.~\eqref{rad:space-green} gives
\begin{equation}
\begin{split}
R_{\mathrm s}(\mathbf x-\mathbf y) &=R_{\mathrm s}(\mathbf x)-\nu_i y^i+O(L^2/R),\\ \int \mathrm{d}^4y\,G_{\mathrm s}^{\mathrm{ret}}(x-y)T^{\mu\nu}(y) &=\frac1{4\pi C R_{\mathrm s}} \int \mathrm{d}^3y\,T^{\mu\nu}(t-R_{\mathrm s}+\nu_i y^i,\mathbf y) +O(R^{-2}).
\end{split}
\label{rad:space-far}
\end{equation}
We require $\Omega L|\boldsymbol\nu|\ll1$ and $\Omega R_{\mathrm s}\gg1$. The outgoing wave covector is $p_\mu=\omega(1,-\boldsymbol\nu)$, whereas the group velocity $\mathsf M\boldsymbol\nu=\mathbf x/R_{\mathrm s}$ points toward the observer. The angle, in the dispersion relation, refers to the wave normal, and the angle in the measured travel time refers to the ray.

The tensor residue on this ray defines the spatial screen
\begin{equation}
\begin{split}
\Upsilon_{ij}&=(\mathsf M^{-1})_{ij}-\nu_i\nu_j,\\ \mathbb T^{(\mathrm s)}_{ij,kl} &=\frac12(\Upsilon_{ik}\Upsilon_{jl} +\Upsilon_{il}\Upsilon_{jk} -\Upsilon_{ij}\Upsilon_{kl}),\\ (\mathsf M^{ia}\nu_a)\mathbb T^{(\mathrm s)}_{ij,kl}&=0, \qquad \mathsf M^{ij}\mathbb T^{(\mathrm s)}_{ij,kl}=0.
\end{split}
\label{rad:space-screen}
\end{equation}
Indeed, $E_{00}=1$, $E_{0i}=0$, and $E_{ij}=-(\mathsf M^{-1})_{ij}$. Let $\mathcal K_{\mu\nu}=\mathcal N(E)_{\mu\nu,\alpha\beta}T^{\alpha\beta}$. Using $T^{0i}=\nu_jT^{ij}$ and $T^{00}=\nu_i\nu_jT^{ij}$ gives $\mathcal K_{ij}+\nu_i\mathcal K_{0j} +\nu_j\mathcal K_{0i}+\nu_i\nu_j\mathcal K_{00} =\mathbb T^{(\mathrm s)}_{ij,kl}T^{kl}$. The left hand side is the tidal combination of the physical metric. In synchronous coordinates, Eqs.~\eqref{rad:quadrupole-identity} and~\eqref{rad:space-far} give
\begin{equation}
h^{\mathrm T,s}_{ij}(t,\mathbf x) =-\frac{2G}{\varkappa C R_{\mathrm s}}\, \mathbb T^{(\mathrm s)}_{ij,kl}(\mathbf x) \ddot I^{kl}(t-R_{\mathrm s}). \label{rad:space-wave}
\end{equation}
The field is transverse to the ray and traceless with respect to $\mathsf M^{ij}$. A detector uses the physical spatial metric $\delta^{ij}$, so it can measure a transverse trace even when only the two tensor amplitudes are excited.

\begin{figure}[tbp]
  \centering
  \includegraphics[width=0.6\linewidth]{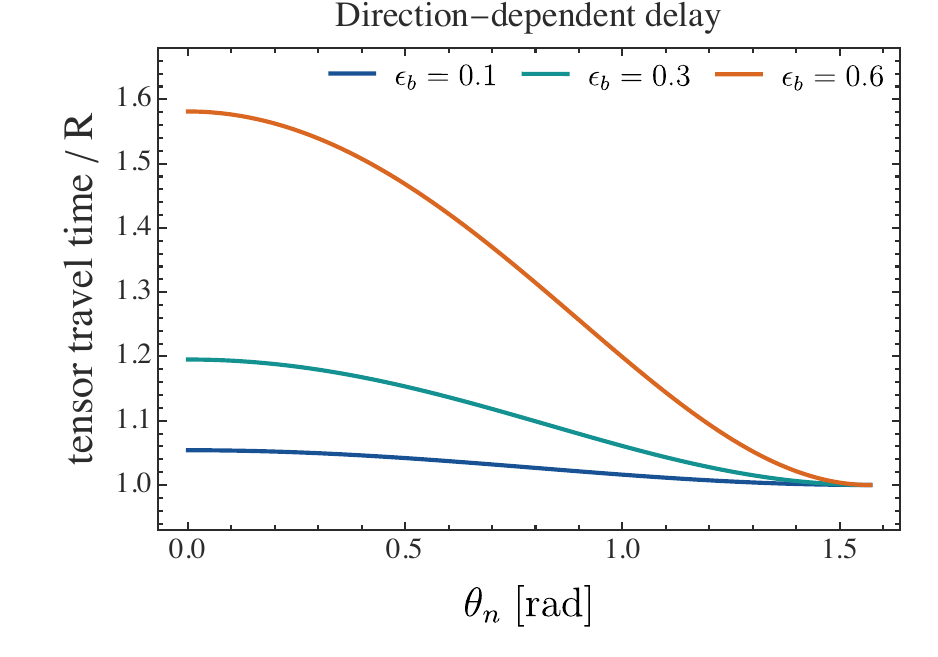}
\caption{Tensor travel time $R_{\mathrm s}/R=\sqrt{(1-\epsilon_b\sin^2\theta_n)/(1-\epsilon_b)}$ at fixed physical distance. The angle $\theta_n$ is measured from the spacelike vacuum to the ray. The illustrative values are $\epsilon_b=0.1,0.3,0.6$.}
  \label{fig:c9}
\end{figure}

\begin{figure}[tbp]
  \centering
  \includegraphics[width=0.6\linewidth]{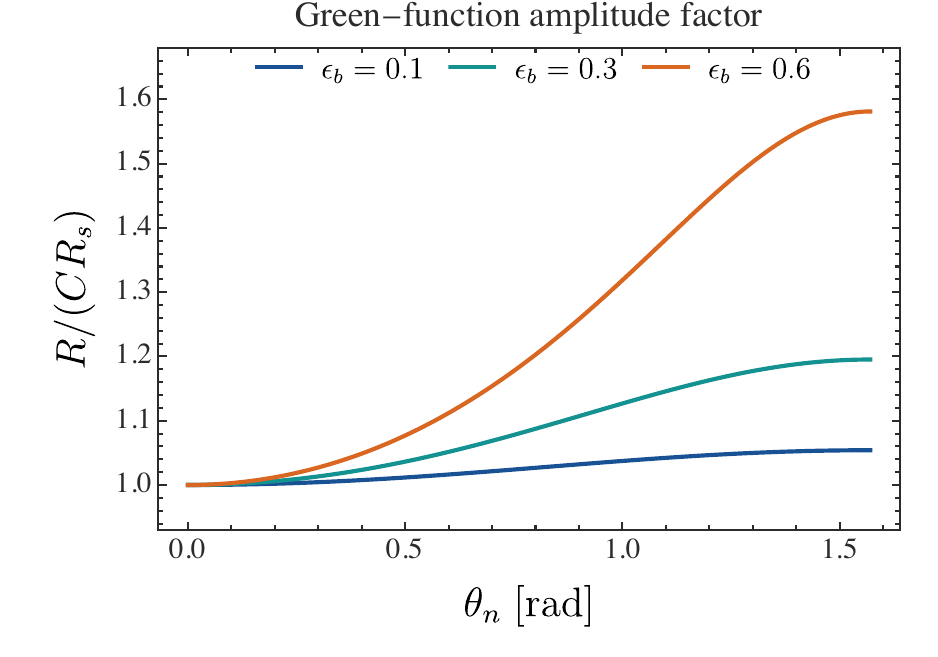}
\caption{Scalar factor $R/(C R_{\mathrm s})=(1-\epsilon_b\sin^2\theta_n)^{-1/2}$ in the tensor Green function for $\epsilon_b=0.1,0.3,0.6$. }
  \label{fig:c10}
\end{figure}

\begin{figure}[tbp]
  \centering
  \includegraphics[width=0.6\linewidth]{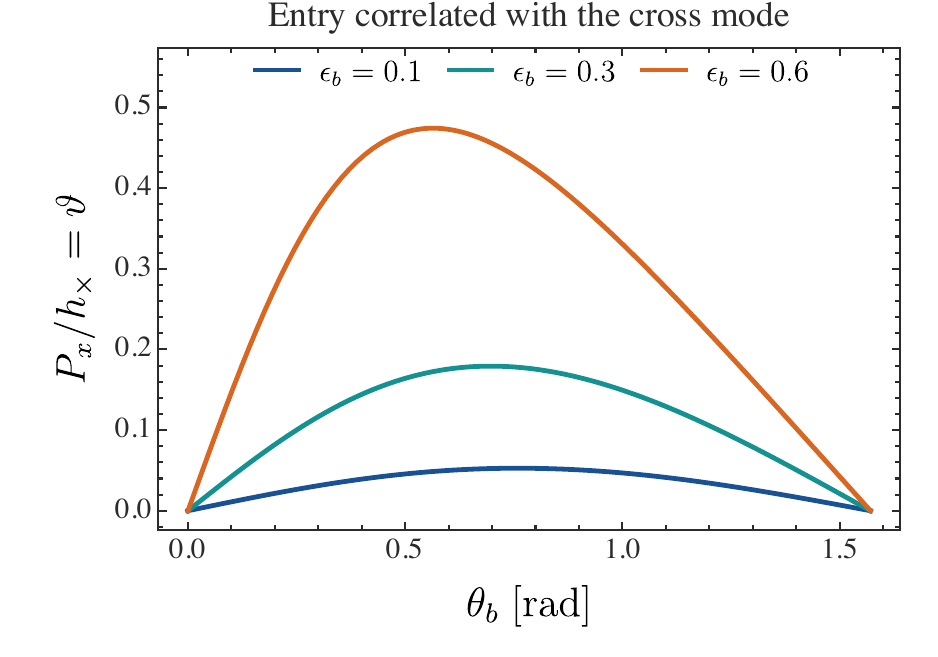}
\caption{Angle between the observer ray $\mathbf n$ and the wave normal $\boldsymbol\nu\propto\mathsf M^{-1}\mathbf n$, as a function of the angle $\theta_n$ between $\mathbf n$ and the vacuum, for $\epsilon_b=0.1,0.3,0.6$. Their maximum separations are $3.02^\circ$, $10.16^\circ$, and $25.38^\circ$, respectively.}
  \label{fig:c11}
\end{figure}

Figures~\ref{fig:c9}--\ref{fig:c11} illustrate the distinction for $\epsilon_b>0$. At fixed $R$, the delay is largest along the vacuum, whereas the scalar prefactor is largest near a transverse ray. The ray and wave normal coincide in both limits and separate at intermediate angles. For $0<\epsilon_b<1$ the separation reaches $\arcsin[\epsilon_b/(2-\epsilon_b)]$ at $\tan\theta_n=(1-\epsilon_b)^{-1/2}$. The full polarization also depends on $\mathbb T^{(\mathrm s)}$.

To compare with perturbative waveforms, let $\widehat{\mathbf b}=\mathbf b/|\mathbf b|$ and $c_b=\mathbf n\cdot\widehat{\mathbf b}$. At fixed $R$ and $|\epsilon_b|\ll1$,
\begin{equation*}
\begin{split}
R_{\mathrm s} &=R\left(1+\frac{\epsilon_b}{2}c_b^2\right) +O(\epsilon_b^2R),\\ \frac1{C R_{\mathrm s}} &=\frac1R\left[1+\frac{\epsilon_b}{2}(1-c_b^2)\right] +O(\epsilon_b^2/R),\\ G_{\mathrm s}^{\mathrm{ret}}(t,\mathbf x) &=\frac1{4\pi R}\left\{ \left[1+\frac{\epsilon_b}{2}(1-c_b^2)\right]\delta(t-R) -\frac{\epsilon_b R}{2}c_b^2\delta'(t-R)\right\} +O(\epsilon_b^2).
\end{split}
\end{equation*}
The remainder in the last line is understood in the distributional sense. The first correction to the screen is $U_{ij}^{(1)} =(\widehat b_i-c_bn_i)(\widehat b_j-c_bn_j)$, which gives $\Upsilon_{ij}=\pi_{ij}+\epsilon_b U_{ij}^{(1)}+O(\epsilon_b^2)$ and $\mathbb T^{(\mathrm s)}=\mathbb T^{(\mathrm t)}+\epsilon_b\mathbb T^{(1)}+O(\epsilon_b^2)$, with
\begin{equation*}
\begin{split}
\mathbb T^{(1)}_{ij,kl}=\frac12\big(& U^{(1)}_{ik}\pi_{jl}+\pi_{ik}U^{(1)}_{jl} +U^{(1)}_{il}\pi_{jk}+\pi_{il}U^{(1)}_{jk} -U^{(1)}_{ij}\pi_{kl}-\pi_{ij}U^{(1)}_{kl}\big).
\end{split}
\end{equation*}
The tensor field to this order is
\begin{equation*}
\begin{split}
h^{\mathrm T,s}_{ij} = -\frac{2G}{\varkappa R}\Bigg\{& \left[\mathbb T^{(\mathrm t)}_{ij,kl} +\epsilon_b\left(\mathbb T^{(1)}_{ij,kl} +\frac{1-c_b^2}{2}\mathbb T^{(\mathrm t)}_{ij,kl}\right)\right] \ddot I^{kl}(t-R) -\frac{\epsilon_bR}{2}c_b^2 \mathbb T^{(\mathrm t)}_{ij,kl}\dddot I^{kl}(t-R) \Bigg\}+O(\epsilon_b^2).
\end{split}
\end{equation*}
The term proportional to $\dddot I^{kl}$ is the first Taylor coefficient of the delayed quadrupole. Third derivatives also appear in Refs.~\cite{AraujoFilho2026GW,Amarilo2024GW}. Its coefficient and sign follow from the physical travel time $R_{\mathrm s}$. This distinction matters when comparing the two metric conventions discussed in the Introduction. Expanding the phase additionally needs $|\epsilon_b|\Omega R c_b^2\ll1$ for fixed geometry. Equation~\eqref{rad:space-wave} applies to large accumulated phases at the same quadrupole order.

\begin{figure}[tbp]
  \centering
  \includegraphics[width=0.48\linewidth]{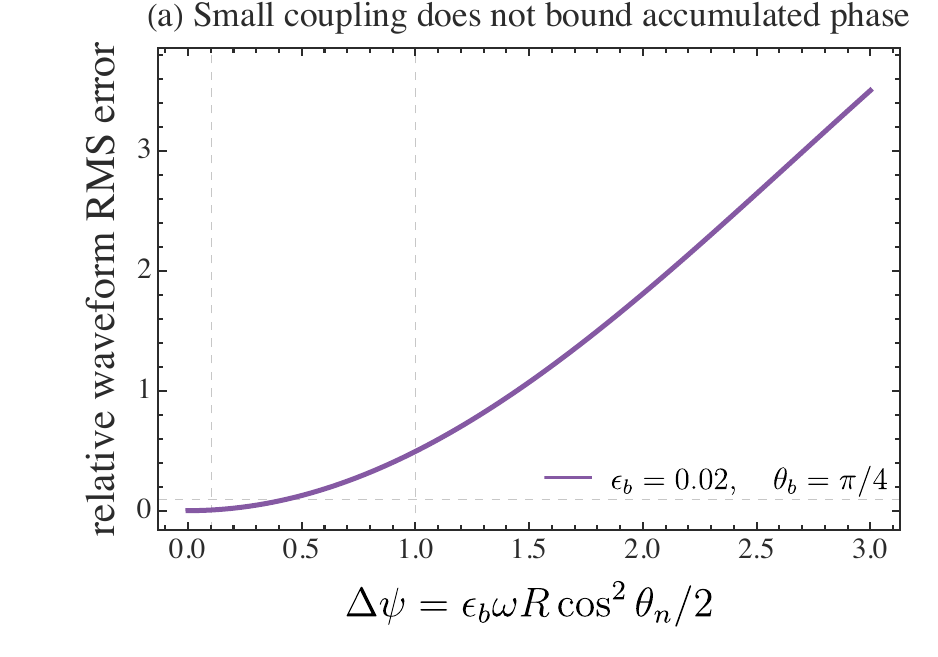}\hfill
  \includegraphics[width=0.48\linewidth]{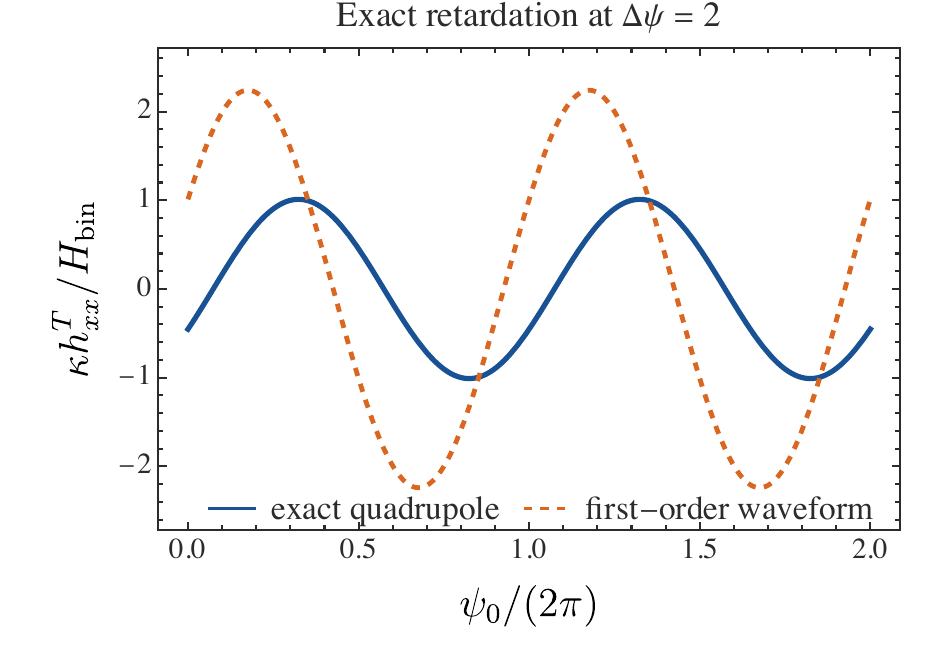}
\caption{Accuracy of the first order tensor waveform for a face-on circular source, $\epsilon_b=0.02$ and $\theta_n=\pi/4$. (i) Relative root mean square error of the $xx$ component over one cycle, as a function of $\Delta\psi=\epsilon_b\omega R\cos^2\theta_n/2$, with $\omega=2\Omega_{\rm orb}$. (ii) Exact and expanded waveforms at $\Delta\psi=2$. In units of $\mathcal H_{\rm bin}$ from Eq.~\eqref{bin:amplitude-phase}, the expanded signal is $(1+\epsilon_b\sin^2\theta_n)\cos\psi_0+\Delta\psi\sin\psi_0$.}
  \label{fig:phase-expansion}
\end{figure}

Figure~\ref{fig:phase-expansion} quantifies this restriction. For $\epsilon_b=0.02$, $\theta_n=\pi/4$, and $\omega R=400$, the first order phase delay is $2$ radians and the exact delay is $2.036$ radians. Despite their close values, Taylor expanding the sinusoid about zero delay gives a relative root mean square waveform error of $1.81$.

\subsection{Vector contribution to the radiative metric}\label{rad:vector}

The same source excites the vector pole. On the physical Minkowski cone, its leading field is
\begin{equation*}
\begin{split}
h^{\mathrm V}_{\mu\nu}(t,R\mathbf n) &\simeq\frac{\alpha^2}{4\pi\varkappa R} [b_\mu\mathcal J_\nu(t-R,\mathbf n) +b_\nu\mathcal J_\mu(t-R,\mathbf n)],\\ \mathcal J_\mu(t-R,\mathbf n) &=\int \mathrm{d}^3y\,j_\mu(t-R+\mathbf n\cdot\mathbf y,\mathbf y).
\end{split}
\end{equation*}
The total momentum is constant. The first time dependent contribution from the momentum density follows from $\frac{\mathrm{d}}{\mathrm{d}t}\int \mathrm{d}^3y\,y^lT^{0i} =\int \mathrm{d}^3y\,T^{li} =\frac12\ddot I^{li}$, and Eq.~\eqref{rad:quadrupole-identity}. Define $\mathfrak b_i=\delta_{ij}b^j-b^0n_i$. The radiative part of the current is $\mathcal J_i^{\mathrm{rad}} =\frac12\mathfrak b_l\ddot I^{il}(t-R)$ and $\mathcal J_0^{\mathrm{rad}} =-n_i\mathcal J_i^{\mathrm{rad}}$. The term proportional to $b^0$ comes from the first retardation correction to $T^{0i}$. Conservation of $j^\mu$ on the null cone fixes $\mathcal J_0^{\mathrm{rad}}$ without a further multipole integral.

Projection onto the plane perpendicular to $\mathbf n$ gives $A_i^{\mathrm{out}}(t,R\mathbf n) =\frac{\alpha}{8\pi R}\, \pi_i{}^k\mathfrak b_l\ddot I^{kl}(t-R)$. The corresponding tidal signal is
\begin{equation}
\mathsf P^{\mathrm V}_{ij}(t,R\mathbf n) =-\frac{\alpha^2}{8\pi R} (\mathfrak b_i\pi_j{}^k+\mathfrak b_j\pi_i{}^k) \mathfrak b_l\ddot I^{kl}(t-R). \label{rad:vector-tidal}
\end{equation}
At fixed vacuum and prescribed source, production of the vector field brings one power of $\alpha$, and its contribution to the physical metric brings a second. The vector tidal signal starts at order $\xi^2$, even though the vector field has an ordinary Maxwell kinetic term.

The total quadrupole signal adds this term, evaluated at $t-R$, to the tensor field evaluated at $t-CR$ or $t-R_{\mathrm s}$. In the limit $\xi\to0$, Eq.~\eqref{rad:time-wave} gives the usual tensor quadrupole and Eq.~\eqref{rad:vector-tidal} vanishes.


\section{Radiation from a prescribed circular binary}\label{bin:section}

To compare the two vacua for the same source, we use a circular orbit of two nonspinning point masses, as in Ref.~\cite{AraujoFilho2026GW}.

\subsection{Circular motion and the radiative quadrupole}\label{bin:source}

A black hole interpretation requires an assumption about the effective coupling of each body to the bumblebee field. We set these couplings to zero and prescribe the orbital separation and frequency independently. Matching a compact object solution to a point particle action would be needed to determine its couplings. Foster~\cite{Foster2007StrongField} describes the corresponding role of compact body sensitivities in Einstein--aether theory.

Let $M=m_1+m_2$ and $\mu=m_1m_2/M$. Place the observer on the positive $z$ axis. The orbital angular momentum makes an angle $\iota$ with the line of sight and has azimuth $\gamma_{\mathrm{orb}}$ in the $xy$ plane. An orthonormal basis in the orbital plane is
\begin{equation*}
\begin{aligned}
\mathbf e_1&=(\cos\iota\cos\gamma_{\mathrm{orb}},\cos\iota\sin\gamma_{\mathrm{orb}},-\sin\iota),\\ \mathbf e_2&=(-\sin\gamma_{\mathrm{orb}},\cos\gamma_{\mathrm{orb}},0).
\end{aligned}
\end{equation*}
For constant separation $a_{\mathrm{orb}}$ and angular frequency $\Omega_{\mathrm{orb}}$, the relative and barycentric positions are
\begin{equation*}
\begin{aligned}
\mathbf a(t)&=a_{\mathrm{orb}}[\mathbf e_1\cos\varphi(t)+\mathbf e_2\sin\varphi(t)],\qquad \varphi(t)=\Omega_{\mathrm{orb}}t+\varphi_0,\\ \mathbf x_1(t)&=\frac{m_2}{M}\mathbf a(t),\qquad \mathbf x_2(t)=-\frac{m_1}{M}\mathbf a(t).
\end{aligned}
\end{equation*}
At leading order in $a_{\mathrm{orb}}\Omega_{\mathrm{orb}}\ll1$, the mass density and quadrupole are $T^{00}(t,\mathbf y)\simeq\sum_{A=1}^{2}m_A\delta^{(3)}[\mathbf y-\mathbf x_A(t)]$ and $I^{ij}(t)=\mu a^i(t)a^j(t)$. Equation~\eqref{rad:quadrupole-identity} uses the full conserved effective stress tensor, including the binding stresses~\cite{Blanchet2024PostNewtonian}.

\begin{figure}[tbp]
  \centering
  \includegraphics[width=0.46\linewidth]{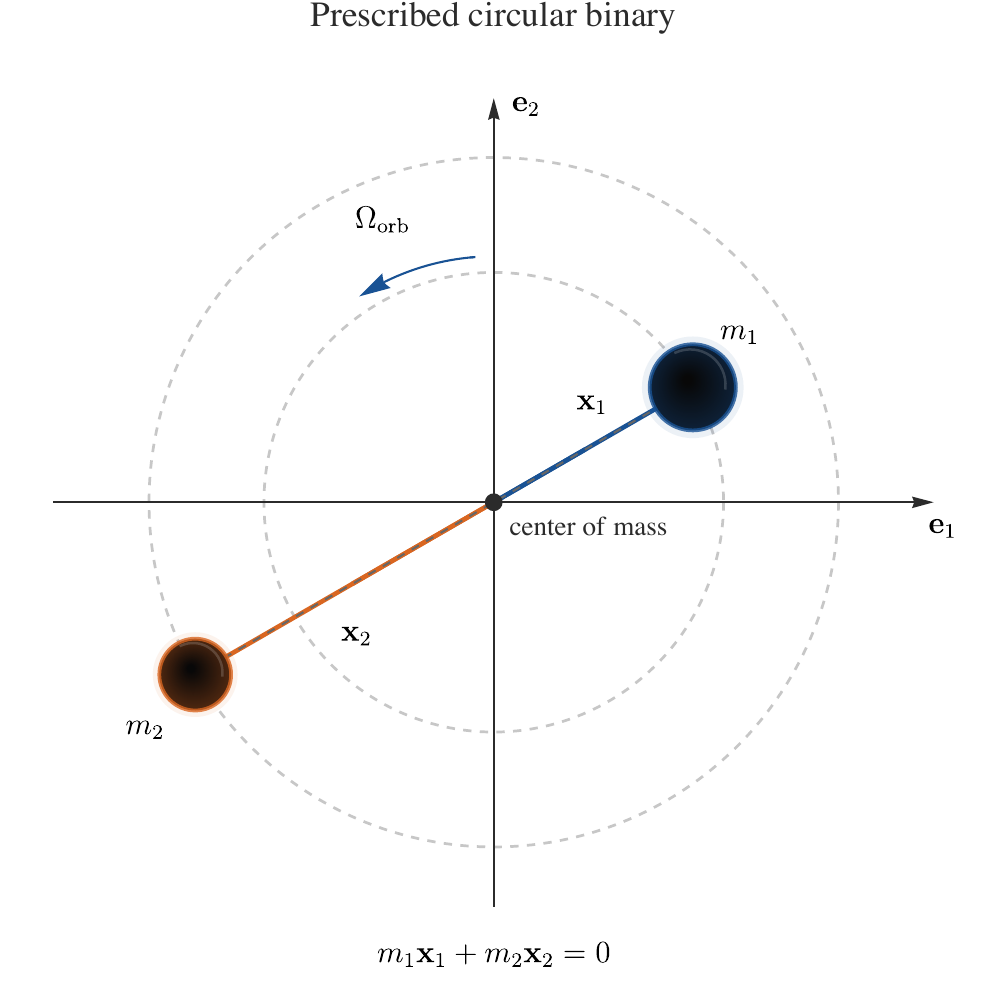}
  \hfill
  \includegraphics[width=0.53\linewidth]{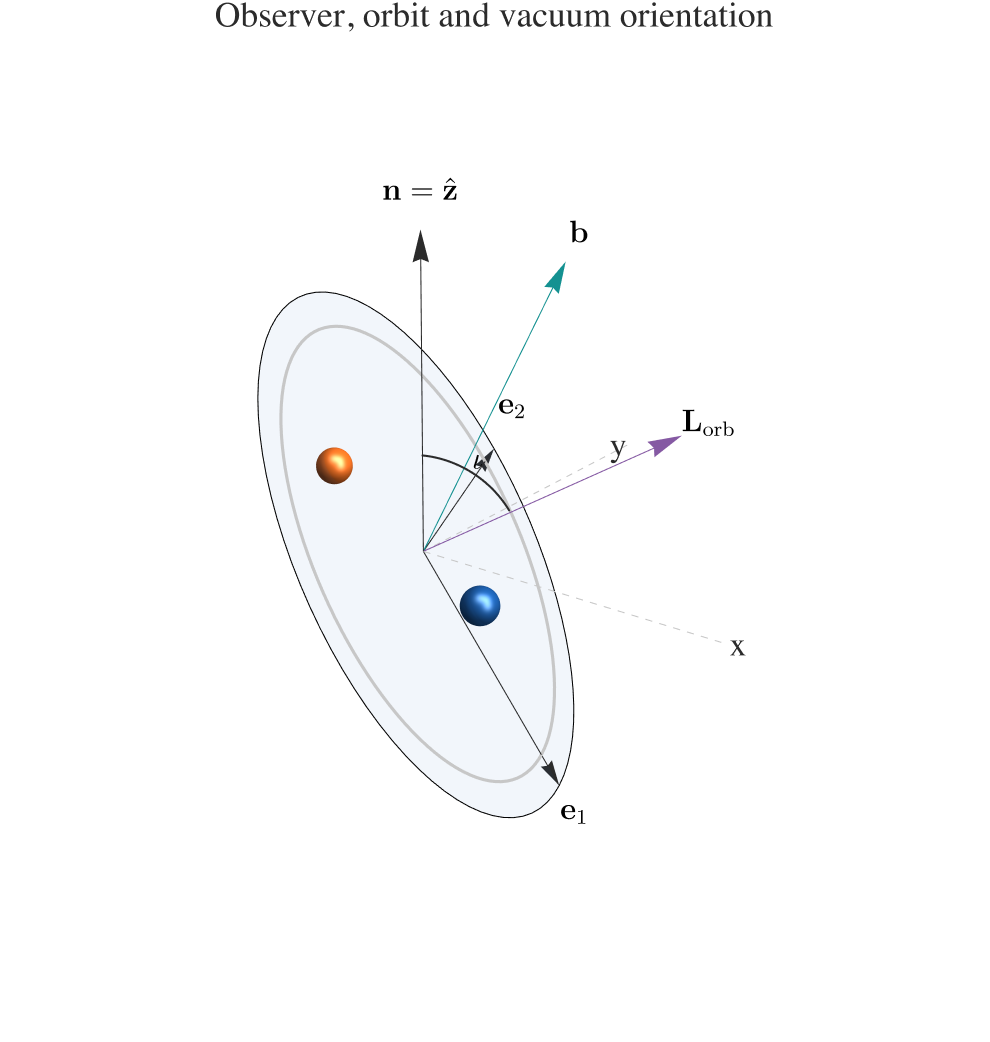}
\caption{Circular binary in the barycentric frame. (i) Orbital plane for $m_1/m_2=3/2$. (ii) Observer on the $z$ axis and orbital orientation $\iota=\pi/3$, $\gamma_{\rm orb}=\pi/8$. The spacelike vacuum lies in the $yz$ plane at $\pi/4$ to the ray.}
  \label{fig:binary-geometry}
\end{figure}

Introduce the dimensionless quadrupole tensor $\mathcal Q_{ij}(\psi)=(e_{1i}e_{1j}-e_{2i}e_{2j})\cos\psi+(e_{1i}e_{2j}+e_{2i}e_{1j})\sin\psi$. The time derivatives take the form
\begin{equation}
\begin{aligned}
I^{ij}(t)&=\frac{\mu a_{\mathrm{orb}}^2}{2}\left[e_1^ie_1^j+e_2^ie_2^j+\mathcal Q^{ij}(2\varphi(t))\right],\\ \frac{\mathrm{d}^2 I^{ij}}{\mathrm{d}t^2}&=-2\mu a_{\mathrm{orb}}^2\Omega_{\mathrm{orb}}^2\mathcal Q^{ij}(2\varphi(t)).
\end{aligned}
\label{bin:quadrupole-derivative}
\end{equation}
The radiation has angular frequency $\omega=2\Omega_{\mathrm{orb}}$. With $c_\iota=\cos\iota$, $s_\iota=\sin\iota$, $c_\gamma=\cos\gamma_{\mathrm{orb}}$, and $s_\gamma=\sin\gamma_{\mathrm{orb}}$, its six spatial entries are
\begin{equation*}
\begin{aligned}
\mathcal Q_{xx}&=(c_\iota^2c_\gamma^2-s_\gamma^2)\cos\psi-2c_\iota c_\gamma s_\gamma\sin\psi,\\ \mathcal Q_{yy}&=(c_\iota^2s_\gamma^2-c_\gamma^2)\cos\psi+2c_\iota c_\gamma s_\gamma\sin\psi,\\ \mathcal Q_{xy}&=(1+c_\iota^2)c_\gamma s_\gamma\cos\psi+c_\iota(c_\gamma^2-s_\gamma^2)\sin\psi,\\ \mathcal Q_{xz}&=-s_\iota c_\iota c_\gamma\cos\psi+s_\iota s_\gamma\sin\psi,\\ \mathcal Q_{yz}&=-s_\iota c_\iota s_\gamma\cos\psi-s_\iota c_\gamma\sin\psi,\\ \mathcal Q_{zz}&=s_\iota^2\cos\psi.
\end{aligned}
\end{equation*}
We measure the strain in units of $\mathcal H_{\mathrm{bin}}$ and define the phase at the ordinary retarded time by
\begin{equation}
\mathcal H_{\mathrm{bin}}=\frac{4G\mu a_{\mathrm{orb}}^2\Omega_{\mathrm{orb}}^2}{R},\qquad \psi_0=2\Omega_{\mathrm{orb}}(t-R)+2\varphi_0. \label{bin:amplitude-phase}
\end{equation}
Figure~\ref{fig:binary-geometry} fixes the orientations used below.

\subsection{Radiation in the timelike vacuum}\label{bin:timelike}

For $b^\mu=(B,0,0,0)$, Eqs.~\eqref{rad:time-wave} and~\eqref{bin:quadrupole-derivative} give $\varkappa h^{\mathrm T,t}_{ij}=\mathcal H_{\mathrm{bin}}\mathbb T^{(\mathrm t)}_{ij,kl}\mathcal Q^{kl}(\psi_{\mathrm t})$ and $\psi_{\mathrm t}=2\Omega_{\mathrm{orb}}(t-CR)+2\varphi_0$. With the observer on the $z$ axis,
\begin{equation*}
\begin{aligned}
\varkappa h^{\mathrm T,t}_{xx}=-\varkappa h^{\mathrm T,t}_{yy}&=\mathcal H_{\mathrm{bin}}\left[\frac{1+c_\iota^2}{2}\cos(2\gamma_{\mathrm{orb}})\cos\psi_{\mathrm t}-c_\iota\sin(2\gamma_{\mathrm{orb}})\sin\psi_{\mathrm t}\right],\\ \varkappa h^{\mathrm T,t}_{xy}&=\mathcal H_{\mathrm{bin}}\left[\frac{1+c_\iota^2}{2}\sin(2\gamma_{\mathrm{orb}})\cos\psi_{\mathrm t}+c_\iota\cos(2\gamma_{\mathrm{orb}})\sin\psi_{\mathrm t}\right],\\ h^{\mathrm T,t}_{iz}&=0.
\end{aligned}
\end{equation*}
The usual inclination factors survive because the timelike vacuum preserves spatial rotations. At fixed masses, separation, and frequency, $C$ enters only through $\psi_{\mathrm t}$.

\begin{figure}[tbp]
  \centering
  \includegraphics[width=0.48\linewidth]{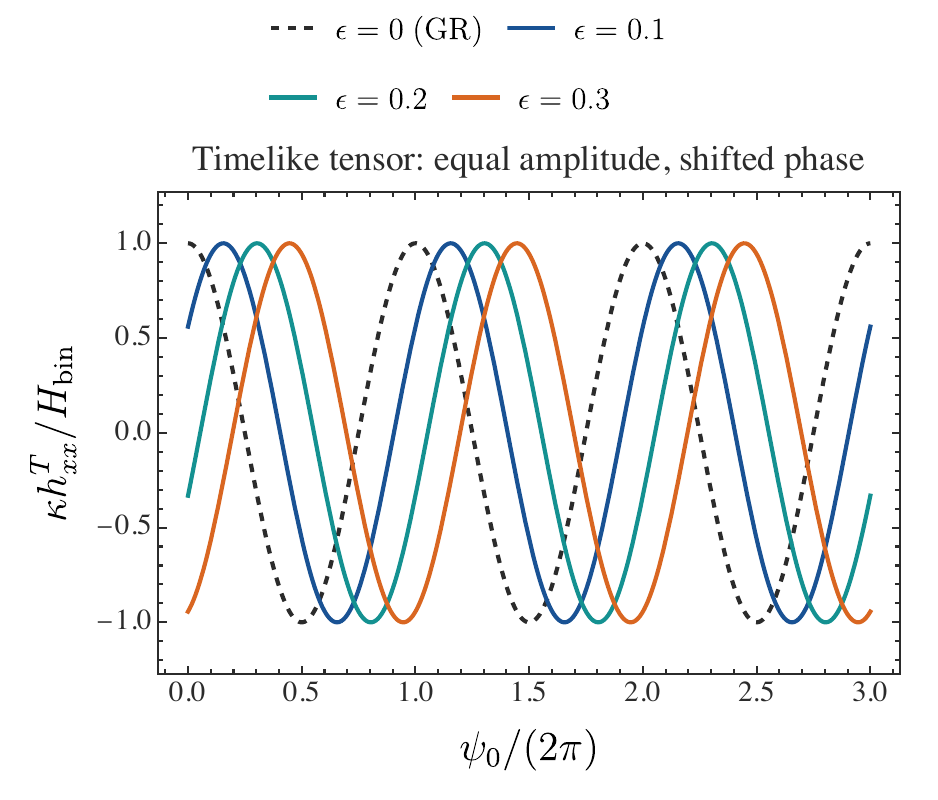}\hfill
  \includegraphics[width=0.48\linewidth]{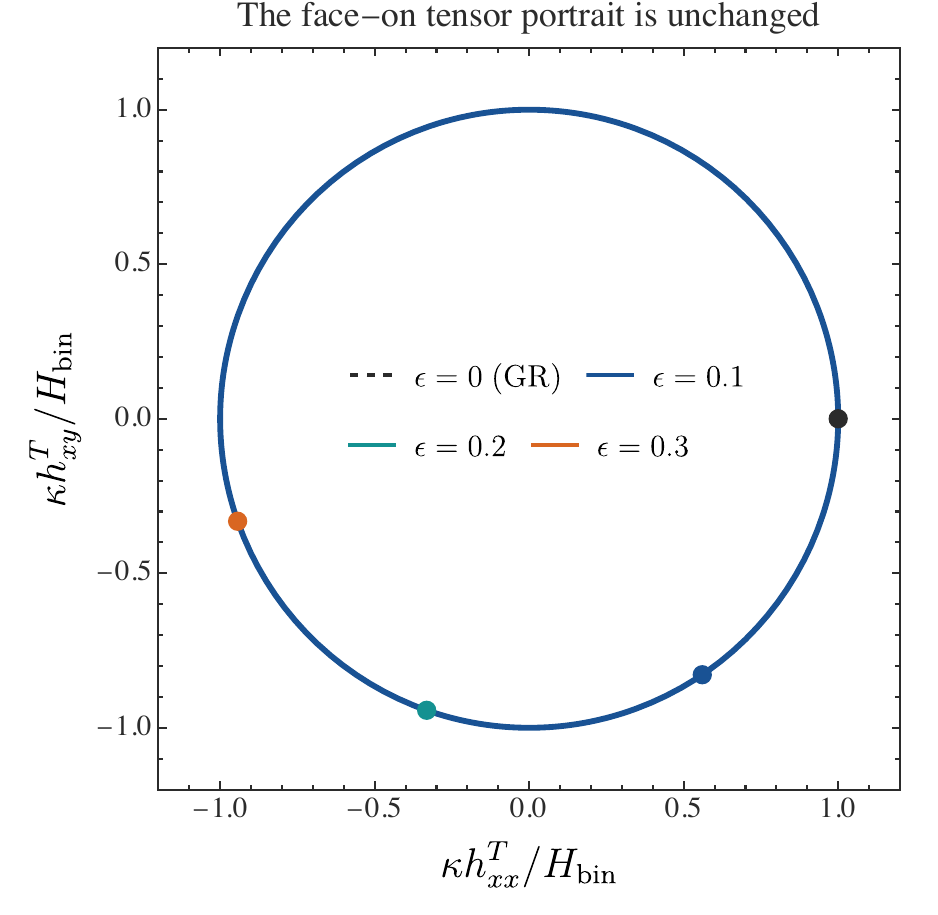}
\caption{Face-on timelike tensor signal for $\epsilon_t=0,0.1,0.2,0.3$, $\omega R=20$, and $\iota=\gamma_{\rm orb}=0$. (i) $\varkappa h_{xx}^{\mathrm T,t}/\mathcal H_{\rm bin}$ against the ordinary retarded phase. (ii) The $xx$ and $xy$ components trace a common unit circle. The points mark $\psi_0=0$.}
  \label{fig:timelike-waveform}
\end{figure}

For a face-on orbit the two tensor components trace a circle. Figure~\ref{fig:timelike-waveform} shows how the delay moves the signal around this circle at a fixed observation time. A fit with a free arrival time absorbs the common shift.

For the vector signal, $\mathfrak b_i=-B\delta_{iz}$. Equation~\eqref{rad:vector-tidal} gives
\begin{equation}
\mathsf P^{\mathrm V,t}=\mathcal H_{\mathrm{bin}}\frac{2\alpha^2B^2}{\varkappa^2}
\begin{pmatrix}
0&0&\mathcal Q_{xz}(\psi_0)\\0&0&\mathcal Q_{yz}(\psi_0)\\\mathcal Q_{xz}(\psi_0)&\mathcal Q_{yz}(\psi_0)&0
\end{pmatrix}
. \label{bin:time-vector}
\end{equation}
Only the mixed quadrupole moments excite this signal. They are evaluated at the ordinary retarded phase $\psi_0$.

For a face-on orbit, the azimuth can be absorbed into the initial phase. Setting $\iota=\gamma_{\mathrm{orb}}=0$ gives
\begin{equation}
\varkappa h^{\mathrm T,t}=\mathcal H_{\mathrm{bin}}
\begin{pmatrix}
\cos\psi_{\mathrm t}&\sin\psi_{\mathrm t}&0\\\sin\psi_{\mathrm t}&-\cos\psi_{\mathrm t}&0\\0&0&0
\end{pmatrix}
,\qquad \mathsf P^{\mathrm V,t}=0. \label{bin:time-axial}
\end{equation}
Both mixed moments vanish on the orbital axis. This is a selection rule for emission by this source.

\begin{figure}[tbp]
  \centering
  \includegraphics[width=0.6\linewidth]{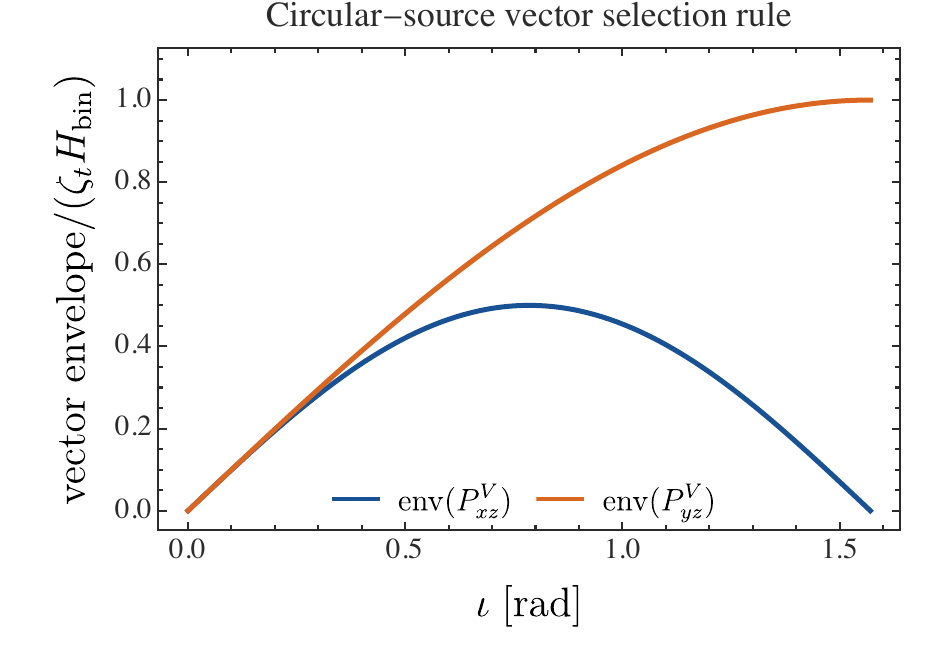}
\caption{Timelike vector envelopes for $\gamma_{\rm orb}=0$. In units of $\zeta_t\mathcal H_{\rm bin}$, with $\zeta_t=2\alpha^2 B^2/\varkappa^2$, the $xz$ and $yz$ envelopes are $|\sin\iota\cos\iota|$ and $|\sin\iota|$, respectively.}
  \label{fig:cc3}
\end{figure}

Figure~\ref{fig:cc3} shows how the two vector envelopes grow with inclination near the orbital axis. For $\gamma_{\rm orb}=0$, the $xz$ component also vanishes at $\iota=\pi/2$, while the $yz$ envelope reaches its maximum there.

\subsection{Radiation in the spacelike vacuum}\label{bin:spacelike}

Choose the transverse axes so that $b^\mu=(0,0,B_y,B_z)$ and measure $\gamma_{\mathrm{orb}}$ in these axes. For $B_z\ne0$, set $\Delta_b=1-\xi B_y^2>0$. Equations~\eqref{rad:anisotropic-distance} and~\eqref{rad:slowness} give $R_{\mathrm s}=\frac{R\sqrt{\Delta_b}}{C}$, $\boldsymbol\nu=\left(0,\frac{\xi B_yB_z}{C\sqrt{\Delta_b}},\frac{\sqrt{\Delta_b}}{C}\right)$, and $s=-\frac{\omega B_z}{C\sqrt{\Delta_b}}$. In these observer coordinates, the screen is diagonal,
\begin{equation*}
\Upsilon=
\begin{pmatrix}
1&0&0\\0&\Delta_b^{-1}&0\\0&0&0
\end{pmatrix}
,\qquad C R_{\mathrm s}=R\sqrt{\Delta_b}.
\end{equation*}
At fixed $B_y$, varying $B_z$ changes the delay while leaving the screen fixed.

Equation~\eqref{rad:space-wave} becomes
\begin{equation*}
\varkappa h^{\mathrm T,s}_{ij}=\frac{\mathcal H_{\mathrm{bin}}}{\sqrt{\Delta_b}}\mathbb T^{(\mathrm s)}_{ij,kl}\mathcal Q^{kl}(\psi_{\mathrm s}),\qquad \psi_{\mathrm s}=2\Omega_{\mathrm{orb}}(t-R_{\mathrm s})+2\varphi_0.
\end{equation*}
Its spatial components are
\begin{equation*}
\begin{aligned}
\varkappa h^{\mathrm T,s}_{xx}&=\frac{\mathcal H_{\mathrm{bin}}}{2\sqrt{\Delta_b}}\left[\mathcal Q_{xx}(\psi_{\mathrm s})-\frac{\mathcal Q_{yy}(\psi_{\mathrm s})}{\Delta_b}\right],\\ \varkappa h^{\mathrm T,s}_{yy}&=-\frac{\varkappa h^{\mathrm T,s}_{xx}}{\Delta_b},\qquad \varkappa h^{\mathrm T,s}_{xy}=\frac{\mathcal H_{\mathrm{bin}}}{\Delta_b^{3/2}}\mathcal Q_{xy}(\psi_{\mathrm s}),\qquad h^{\mathrm T,s}_{iz}=0.
\end{aligned}
\end{equation*}
The auxiliary trace condition reads $h^{\mathrm T,s}_{xx}+\Delta_b h^{\mathrm T,s}_{yy}=0$ at every inclination and azimuth.

For the vector field, write $\mathcal V_x(\psi)=B_y\mathcal Q_{xy}(\psi)+B_z\mathcal Q_{xz}(\psi)$ and $\mathcal V_y(\psi)=B_y\mathcal Q_{yy}(\psi)+B_z\mathcal Q_{yz}(\psi)$. Substituting $\mathfrak b_i=(0,B_y,B_z)$ into Eq.~\eqref{rad:vector-tidal} gives
\begin{equation*}
\mathsf P^{\mathrm V,s}=\mathcal H_{\mathrm{bin}}\frac{2\alpha^2}{\varkappa^2}
\begin{pmatrix}
0&B_y\mathcal V_x&B_z\mathcal V_x\\B_y\mathcal V_x&2B_y\mathcal V_y&B_z\mathcal V_y\\B_z\mathcal V_x&B_z\mathcal V_y&0
\end{pmatrix}
_{\!\psi=\psi_0}.
\end{equation*}
The same two source combinations determine the entries within the $xy$ plane and the mixed $xz,yz$ entries.

For the face-on geometry used in Ref.~\cite{AraujoFilho2026GW}, choose $\iota=\gamma_{\mathrm{orb}}=0$. The tensor field becomes
\begin{equation}
\varkappa h^{\mathrm T,s}=\mathcal H_{\mathrm{bin}}
\begin{pmatrix}
\dfrac{\Delta_b+1}{2\Delta_b^{3/2}}\cos\psi_{\mathrm s}&\dfrac{\sin\psi_{\mathrm s}}{\Delta_b^{3/2}}&0\\[4pt]\dfrac{\sin\psi_{\mathrm s}}{\Delta_b^{3/2}}&-\dfrac{\Delta_b+1}{2\Delta_b^{5/2}}\cos\psi_{\mathrm s}&0\\[4pt]0&0&0
\end{pmatrix}
, \label{bin:space-axial-tensor}
\end{equation}
and its vector counterpart is
\begin{equation}
\mathsf P^{\mathrm V,s}=\mathcal H_{\mathrm{bin}}\frac{2\alpha^2}{\varkappa^2}
\begin{pmatrix}
0&B_y^2\sin\psi_0&B_yB_z\sin\psi_0\\B_y^2\sin\psi_0&-2B_y^2\cos\psi_0&-B_yB_z\cos\psi_0\\B_yB_z\sin\psi_0&-B_yB_z\cos\psi_0&0
\end{pmatrix}
. \label{bin:space-axial-vector}
\end{equation}
A transverse vacuum component therefore excites a vector signal even for a face-on orbit. For $B_y=0$, the vector signal vanishes and the tensor field reduces to Eq.~\eqref{bin:time-axial} with retarded time $t-R/C$.

\begin{figure}[tbp]
  \centering
  \includegraphics[width=0.48\linewidth]{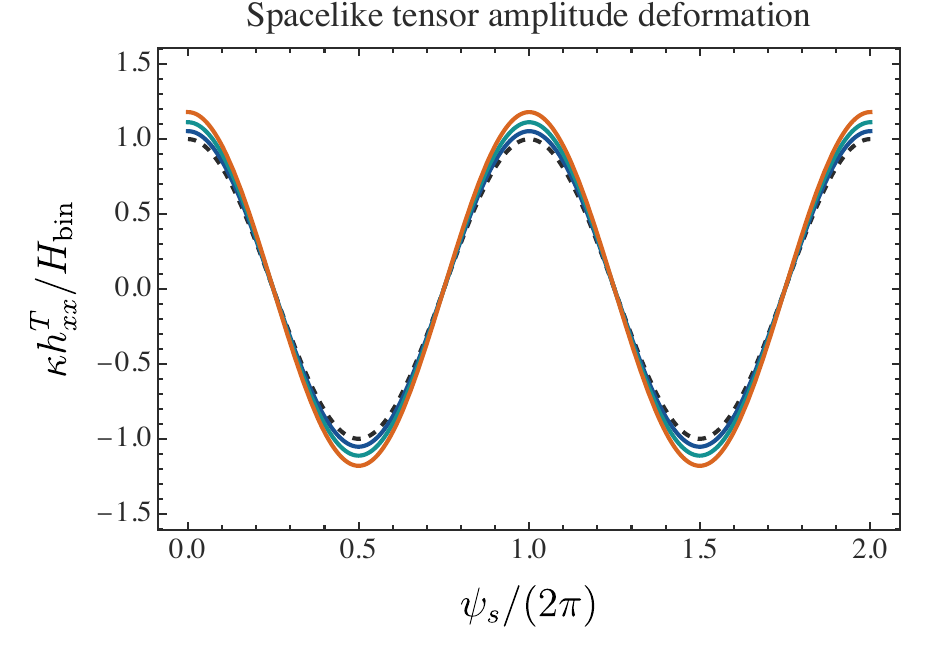}\hfill
  \includegraphics[width=0.48\linewidth]{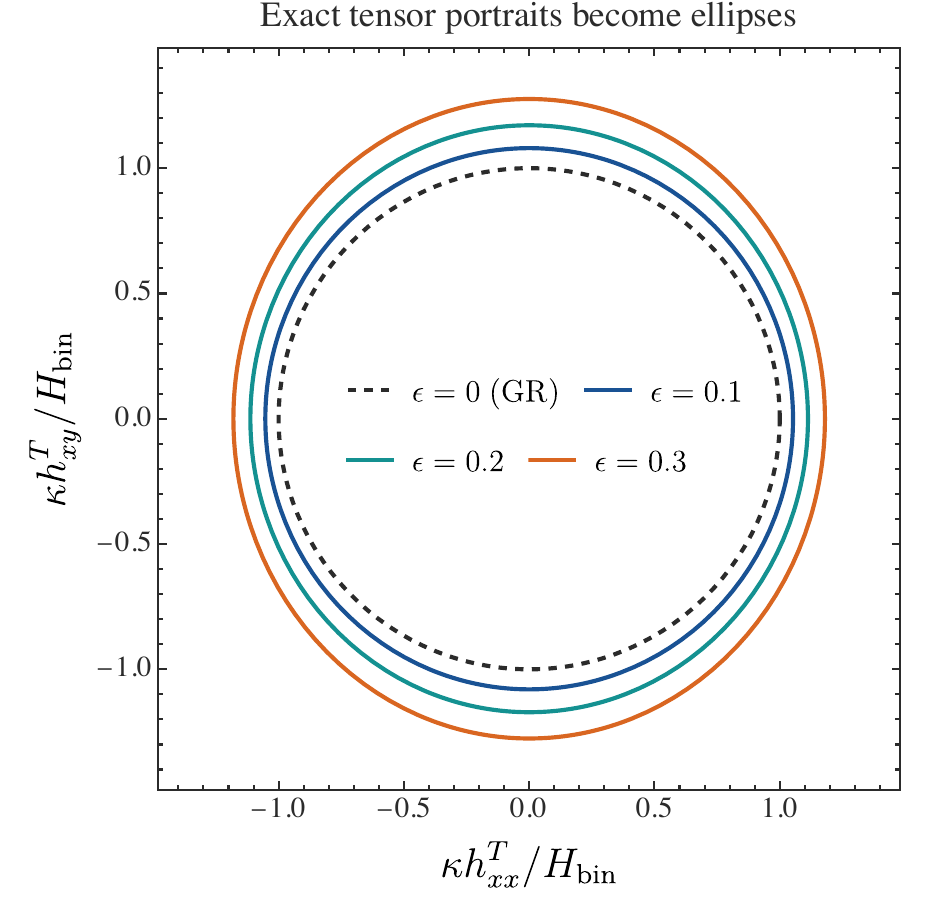}
\caption{Face-on spacelike tensor signal for $\epsilon_b=0,0.1,0.2,0.3$, $\theta_n=\pi/4$, and $\iota=\gamma_{\rm orb}=0$. (i) The $xx$ component at common tensor phase $\psi_{\mathrm s}$. (ii) The $xx$ and $xy$ components, in units of $\mathcal H_{\rm bin}$, trace an ellipse for $\epsilon_b\ne0$.}
  \label{fig:spacelike-waveform}
\end{figure}

After aligning the tensor phases, Fig.~\ref{fig:spacelike-waveform} isolates the amplitude change. For a face-on source the ratio of the $xx$ and $xy$ semi axes is $(1+\Delta_b)/2$, independent of the overall amplitude.

The preceding matrices use axes adapted to the ray. To express the tensor signal in the wave normal basis of Sec.~\ref{pol:section}, rotate the spatial axes by
\begin{equation*}
\mathsf P^{\mathrm T}_{\mathrm{wave}}=\mathsf R_\nu(\varkappa h^{\mathrm T,s})\mathsf R_\nu^{\mathsf T},\qquad \mathsf R_\nu=
\begin{pmatrix}
1&0&0\\0&\nu_z/|\boldsymbol\nu|&-\nu_y/|\boldsymbol\nu|\\0&\nu_y/|\boldsymbol\nu|&\nu_z/|\boldsymbol\nu|
\end{pmatrix}
.
\end{equation*}
For $\nu_y\ne0$, this rotation generates the correlated mixed and longitudinal entries of Sec.~\ref{pol:oblique}. In the original ray basis,
\begin{equation}
(\Delta_b+1)(\mathsf P^{\mathrm T}_{xx}+\mathsf P^{\mathrm T}_{yy})=(\Delta_b-1)(\mathsf P^{\mathrm T}_{xx}-\mathsf P^{\mathrm T}_{yy}). \label{bin:trace-relation}
\end{equation}
In this manner, $P_b^{\mathrm T}=[(\Delta_b-1)/(\Delta_b+1)]P_+^{\mathrm T}$ in the transverse axes aligned with the vacuum projection, for any orbital inclination. A transverse trace at the tensor arrival time is fixed in phase and amplitude relative to plus.

For $|\xi|(B_y^2+B_z^2)\ll1$ and fixed orbital parameters, the delay and phase are $R_{\mathrm s}=R\left(1+\frac{\xi B_z^2}{2}\right)+O(\xi^2)$ and $\psi_{\mathrm s}=\psi_0-\xi\Omega_{\mathrm{orb}}R B_z^2+O(\xi^2)$. To the same order the face-on components read
\begin{equation}
\begin{aligned}
\varkappa h^{\mathrm T,s}_{xx}&=\mathcal H_{\mathrm{bin}}\left[(1+\xi B_y^2)\cos\psi_0+\xi\Omega_{\mathrm{orb}}R B_z^2\sin\psi_0\right]+O(\xi^2),\\ \varkappa h^{\mathrm T,s}_{yy}&=-\mathcal H_{\mathrm{bin}}\left[(1+2\xi B_y^2)\cos\psi_0+\xi\Omega_{\mathrm{orb}}R B_z^2\sin\psi_0\right]+O(\xi^2),\\ \varkappa h^{\mathrm T,s}_{xy}&=\mathcal H_{\mathrm{bin}}\left[\left(1+\frac32\xi B_y^2\right)\sin\psi_0-\xi\Omega_{\mathrm{orb}}R B_z^2\cos\psi_0\right]+O(\xi^2).
\end{aligned}
\label{bin:space-expanded-components}
\end{equation}
Expanding the phase in Eq.~\eqref{bin:space-expanded-components} also requires $|\xi|\Omega_{\mathrm{orb}}R B_z^2\ll1$. Beyond this range the exact matrices \eqref{bin:space-axial-tensor} and~\eqref{bin:space-axial-vector} remain applicable at quadrupole order.

\subsection{Physical tidal signal}\label{bin:observable}

In the common observer coordinates the physical tidal amplitude is the sum $\mathsf P^{\mathrm{rad}}_{ij}=\varkappa h^{\mathrm T}_{ij}+\mathsf P^{\mathrm V}_{ij}$. Take detector arms along unit vectors $\mathbf u_{\mathrm D}$ and $\mathbf v_{\mathrm D}$, with lengths short compared with both local wavelengths. Their differential fractional displacement is
\begin{equation*}
\mathfrak h_{\mathrm D}\equiv\frac{\delta L_u}{L_u}-\frac{\delta L_v}{L_v}=-\frac12\left(u_{\mathrm D}^iu_{\mathrm D}^j-v_{\mathrm D}^iv_{\mathrm D}^j\right)\mathsf P^{\mathrm{rad}}_{ij}.
\end{equation*}
The sign follows from $\delta L/L=-\delta g_{ij}e^ie^j/2$ in synchronous coordinates. The relative tensor and vector phases are
\begin{equation}
\psi_{\mathrm t}-\psi_0=-2\Omega_{\mathrm{orb}}R(C-1),\qquad \psi_{\mathrm s}-\psi_0=-2\Omega_{\mathrm{orb}}R\left(\frac{\sqrt{\Delta_b}}{C}-1\right). \label{bin:relative-phases}
\end{equation}
For a monochromatic orbit and fixed detector arms, the delays are constant. Both contributions have frequency $2\Omega_{\mathrm{orb}}$, so their sum is a single sinusoid with a different amplitude and phase. For a chirping source, the two arrival times sample different stages of the orbit.

\begin{figure}[tbp]
  \centering
  \includegraphics[width=0.48\linewidth]{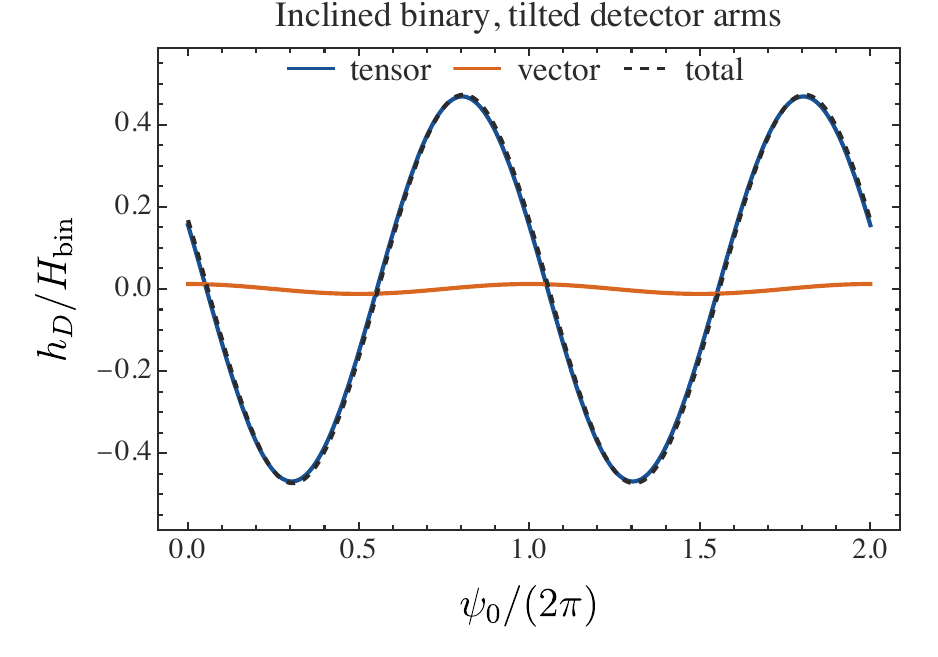}\hfill
  \includegraphics[width=0.48\linewidth]{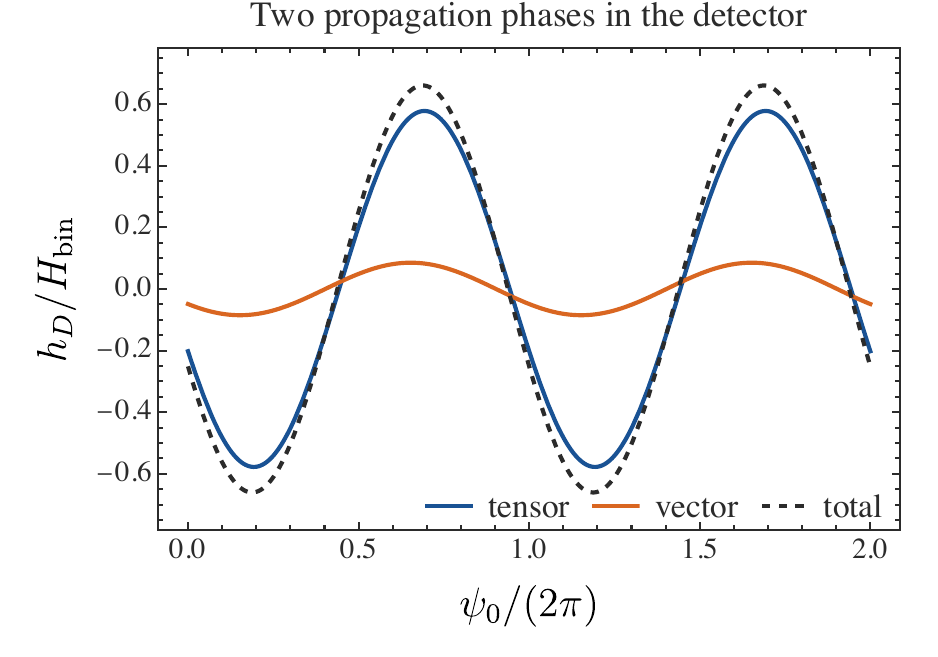}
\caption{Tensor, vector, and total differential strains in units of $\mathcal H_{\rm bin}$, for $\iota=\pi/3$, $\gamma_{\rm orb}=0$, $\omega R=20$, and arms $\mathbf u_{\rm D}=(1,0,1)/\sqrt2$, $\mathbf v_{\rm D}=(0,1,0)$. (i) Timelike vacuum with $\epsilon_t=0.2$, $\varkappa B=1$ and $\zeta_t=2\epsilon_t^2/(1+\epsilon_t)^2$. (ii) Spacelike vacuum with $\epsilon_b=0.2$, $\theta_n=\pi/4$, $\varkappa|\mathbf b|=1$ and $\zeta_s=2\epsilon_b^2/(1-\epsilon_b)^2$. }
  \label{fig:detector-signals}
\end{figure}

Figure~\ref{fig:detector-signals} shows the projection for an inclined orbit and tilted arms. A vector contribution can change a single detector's waveform even when that detector alone cannot distinguish its polarization. As $\xi\to0$, both tensor delays approach $R$ and the vector metric amplitude vanishes.

\section{Constraints from gravitational wave observations}\label{obs:section}

Multimessenger timing and waveform measurements probe different properties of the propagator. The former measures the tensor travel time relative to light. The latter can resolve a change in tidal pattern or a second arrival when the detector network distinguishes it from a change in the binary parameters. We assume that photons follow the null cone of the physical metric and that the vacuum is approximately constant along the path. Distances and travel times below give to the flat background. A cosmological application would require the corresponding background solution.


\subsection{Timing measurements}\label{obs:measurements}

At fixed sky direction the tensor speed is independent of frequency. In the Fourier convention used here, a common extra travel time $\Delta T_{\rm T}=T_{\rm T}-T_0$ acts on the detector strain as
\begin{equation}
 \widehat{\mathfrak h}^{\rm T}_I(f)=
 e^{-2\pi i f\Delta T_{\rm T}}\widehat{\mathfrak h}^{\rm T,0}_I(f),
 \qquad
 \partial_{\Delta T_{\rm T}}\widehat{\mathfrak h}^{\rm T}_I
 =\partial_{t_c}\widehat{\mathfrak h}^{\rm T}_I ,
 \label{obs:time-degeneracy}
\end{equation}
where $I$ labels the detector, $t_c$ is the fitted arrival time, and the superscript $0$ denotes the signal before the shift. A fit to the tensor waveform absorbs this phase exactly. Independent timing information comes from an electromagnetic counterpart or from the propagation time between observatories~\cite{Mirshekari2012Dispersion,Liu2020Speed,Ray2024Speed}.

GRB~170817A arrived $(1.74\pm0.05)\,\mathrm{s}$ after GW170817. If the gamma rays left the source a proper time $\tau_{\rm em}$ after the merger, the observed lag is $(1+z)\tau_{\rm em}-\Delta T_{\rm T}$. Using $26\,\mathrm{Mpc}$ as a conservative distance and emission lags from zero to $10\,\mathrm{s}$, Ref.~\cite{Abbott2017GWGRB} obtained
\begin{equation}
 \delta_-=-3\times10^{-15}\ \lesssim\
 \delta_v\equiv v_{\rm T}/c-1\ \lesssim\ \delta_+=7\times10^{-16}.
 \label{obs:multimessenger-speed}
\end{equation}
We identify the observed gravitational arrival with the tensor signal. The following limits inherit this identification and the assumed range of emission lags.

\subsection{Timelike and spacelike vacuum projections}\label{obs:timelike}\label{obs:spacelike}

\begin{figure}[tbp]
  \centering
  \includegraphics[width=0.6\linewidth]{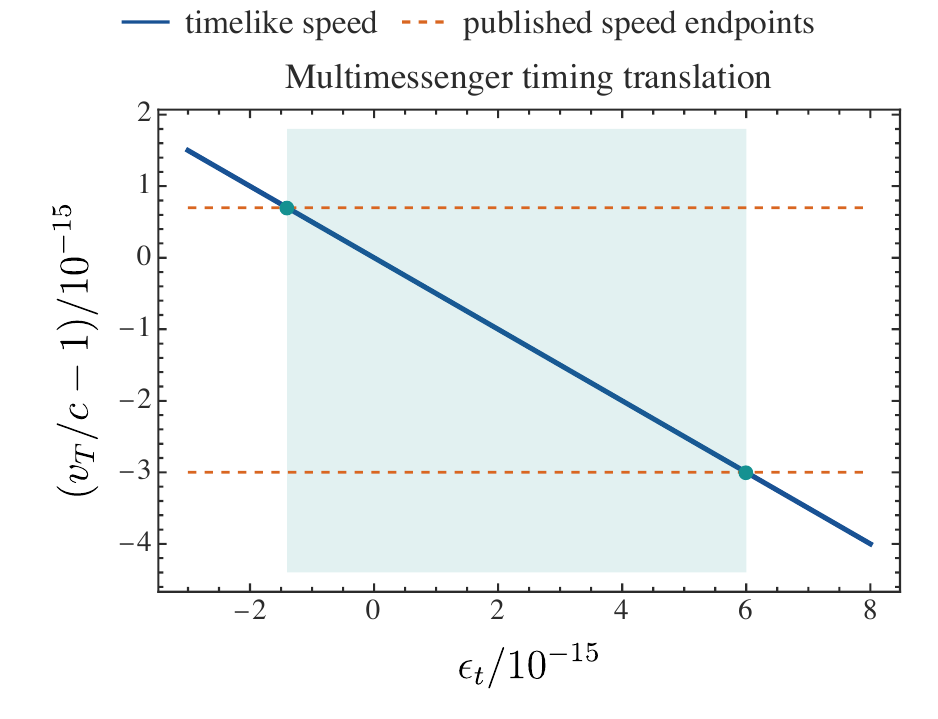}
\caption{Tensor speed in the timelike vacuum near the GW170817 interval. }
  \label{fig:cc9}
\end{figure}

In the timelike vacuum rest frame, $v_{\rm t}/c=(1+\epsilon_{\rm t})^{-1/2}$ with $\epsilon_{\rm t}=\xi B^2$. Define $L=(1+\delta_+)^{-2}-1$ and $U=(1+\delta_-)^{-2}-1$. The exact conversion gives
\begin{equation}
 L\ \lesssim\ \xi B^2\ \lesssim\ U,
 \qquad L\simeq-1.4\times10^{-15},\quad U\simeq6.0\times10^{-15}.
 \label{obs:time-bound}
\end{equation}
Positive $\xi$ gives the slower tensor signal, as shown in Fig.~\ref{fig:cc9}. As an independent comparison, interdetector timing for the first three observing runs gave $v_{\rm GW}/c=0.99^{+0.02}_{-0.02}$ at $90\%$ credibility under an isotropic speed hypothesis~\cite{Ray2024Speed}, in agreement with the earlier two-run result~\cite{Liu2020Speed}. The rounded endpoints correspond to $-0.020\lesssim\epsilon_{\rm t}\lesssim0.063$.

\begin{figure}[tbp]
  \centering
  \includegraphics[width=0.6\linewidth]{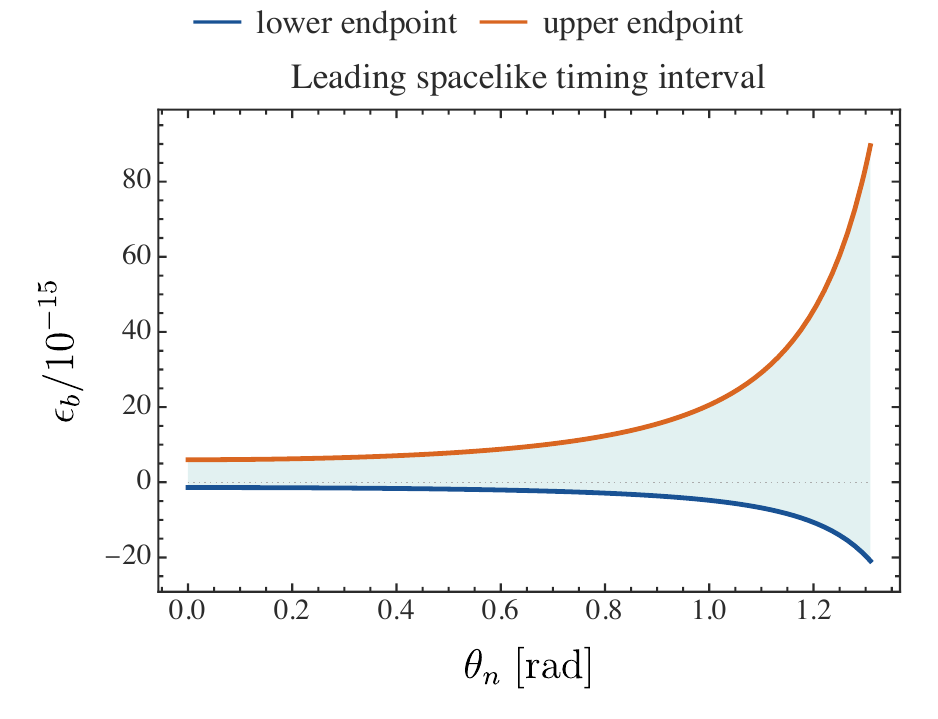}
\caption{Weak coupling interval for $\epsilon_b$ from GW170817 as a function of the angle $\theta_n$ to the observer ray. Its endpoints are $L/\cos^2\theta_n$ and $U/\cos^2\theta_n$.}
  \label{fig:cc10}
\end{figure}

For a purely spacelike vacuum, let $c_b=\widehat{\mathbf b}\cdot\mathbf n$ be the cosine of the angle to the observer ray and $\epsilon_b=\xi|\mathbf b|^2$. Equation~\eqref{rad:anisotropic-distance} gives $\frac{v_{\rm s}(\mathbf n)}{c}=\frac{R}{R_{\rm s}} =\left(1+\frac{\epsilon_b c_b^2}{1-\epsilon_b}\right)^{-1/2}$. The timing observation along $\mathbf n_*$ thus measures the combination
\begin{equation}
 L\ \lesssim\ \frac{\xi(\mathbf b\cdot\mathbf n_*)^2}{1-\xi|\mathbf b|^2}
 \ \lesssim\ U .
 \label{obs:space-bound}
\end{equation}
This expression holds throughout the regular domain of the tensor cone. For $|\epsilon_b|\ll1$ it reduces to the bound on $\xi(\mathbf b\cdot\mathbf n_*)^2$ shown in Fig.~\ref{fig:cc10}. Exactly perpendicular to the vacuum, $R_{\rm s}=R$ for every allowed $\epsilon_b$ and the timing observation supplies no limit on its magnitude. The metric response in this direction follows from the coincident characteristics discussed in Sec.~\ref{pol:perpendicular}.

Interdetector timing samples the spatial gradient of the propagation time. With $c=1$ and detector separation $\Delta\mathbf x_{IJ}=\mathbf x_I-\mathbf x_J$, the change relative to luminal propagation is $\delta t_{IJ}=(\boldsymbol\nu-\mathbf n)\cdot\Delta\mathbf x_{IJ}$ and $\boldsymbol\nu-\mathbf n =\epsilon_b\left(c_b\widehat{\mathbf b}-\tfrac12 c_b^2\mathbf n\right) +O(\epsilon_b^2)$. The transverse term reflects the angle between the wave normal and the ray. Such a timing fit must also infer the sky position or use an external localization. In the timelike rest frame $\boldsymbol\nu=C\mathbf n$.

\subsection{A transverse observable}\label{obs:trace}

\begin{figure}[tbp]
  \centering
  \includegraphics[width=0.6\linewidth]{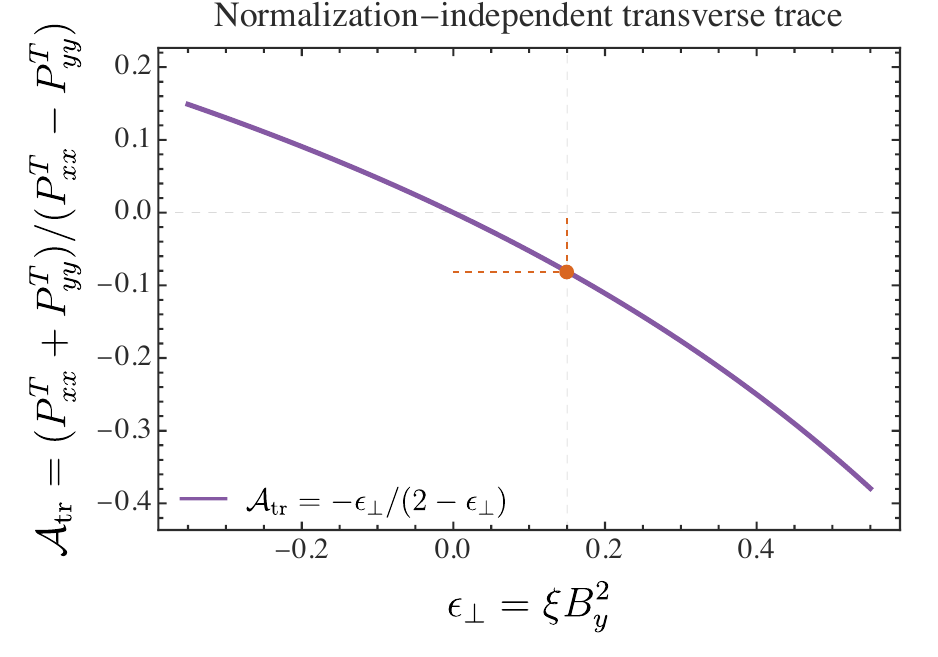}
\caption{Ratio of the transverse trace to the tensor difference for a generic spacelike ray. }
  \label{fig:cc7}
\end{figure}

For a generic spacelike ray, choose the $y$ axis along the transverse vacuum projection. If the difference of the two diagonal tensor amplitudes is nonzero, Eq.~\eqref{bin:trace-relation} gives
\begin{equation}
 \mathcal A_{\rm tr}\equiv
 \frac{\mathsf P^{\rm T}_{xx}+\mathsf P^{\rm T}_{yy}}
      {\mathsf P^{\rm T}_{xx}-\mathsf P^{\rm T}_{yy}}
 =-\frac{\epsilon_\perp}{2-\epsilon_\perp},
 \qquad \epsilon_\perp=\xi B_y^2=-\frac{2\mathcal A_{\rm tr}}{1-\mathcal A_{\rm tr}} .
 \label{obs:trace-observable}
\end{equation}
Notice that the entries denote harmonic coefficients of the isolated tensor signal in the observer frame. Their common quadrupole normalization cancels, and the trace shares the tensor phase. A network measurement that separates the vector contribution and yields $|\mathcal A_{\rm tr}|\le a<1$ would imply $-\frac{2a}{1-a}\le\xi B_y^2\le\frac{2a}{1+a}$. Figure~\ref{fig:cc7} shows the finite relation. For a common vacuum, $\mathsf S_{ij}=\xi b_i b_j$ in Euclidean spatial components. Each event measures the projections $\epsilon_{\parallel,e}=n_e^i\mathsf S_{ij}n_e^j$ and $\epsilon_{\perp,e}=\operatorname{tr}\mathsf S-\epsilon_{\parallel,e}$. If timing and the isolated tensor harmonic are measured along the same generic ray, $v_{\rm s}^2/c^2=(1-\epsilon_b)/(1-\epsilon_\perp)$ gives an exact inverse,
\begin{equation}
 \epsilon_b=1-\frac{v_{\rm s}^2}{c^2}
 \frac{1+\mathcal A_{\rm tr}}{1-\mathcal A_{\rm tr}},\qquad
 \epsilon_\parallel=
 \left(1-\frac{v_{\rm s}^2}{c^2}\right)
 \frac{1+\mathcal A_{\rm tr}}{1-\mathcal A_{\rm tr}}.
 \label{obs:joint-inversion}
\end{equation}
Equation~\eqref{obs:joint-inversion} determines the coupling times the squared vacuum magnitude from these two measurements without an external estimate of the polar angle. The trace must be reconstructed in the transverse axes defined by the projected vacuum. Opposite choices of the vacuum axis give identical observables.

\subsection{Projected waveform differences}\label{obs:combined}

For network strains, define the noise weighted inner product and the general relativistic signal to noise ratio by
\begin{equation*}
 (\mathbf g|\mathbf h)=4\operatorname{Re}\sum_I
 \int_{f_{\min}}^{f_{\max}}
 \frac{\widehat g_I^*(f)\widehat h_I(f)}{S_I(f)}\,\mathrm{d}f,
 \qquad \varrho_{\rm GR}^2=(\boldsymbol{\mathfrak h}_{\rm GR}|\boldsymbol{\mathfrak h}_{\rm GR}),
\end{equation*}
where $S_I$ is the one sided noise power spectral density. Let $g_a=\partial\boldsymbol{\mathfrak h}_{\rm GR}/\partial\theta^a$ for the fitted source and detector parameters, and $\mathscr I_{ab}=(g_a|g_b)$. At a regular point in parameter space the fit leaves the projected difference $\delta\boldsymbol{\mathfrak h}_\perp =\delta\boldsymbol{\mathfrak h}-g_a(\mathscr I^+)^{ab}(g_b|\delta\boldsymbol{\mathfrak h})$~\cite{CutlerVallisneri2007}. The superscript $+$ denotes a Moore--Penrose inverse and $\|\mathbf g\|^2=(\mathbf g|\mathbf g)$. The projection removes a common amplitude shift and the common time shift in Eq.~\eqref{obs:time-degeneracy}. At a symmetry of the binary, such as an exactly face-on orbit, nuisance parameters can first enter beyond linear order. A finite waveform fit is required there to establish the achievable precision.

For either vacuum define $\zeta=2\alpha^2B_{\rm vac}^2/\varkappa^2$ with $B_{\rm vac}=B$ or $|\mathbf b|$, and write $\boldsymbol{\mathfrak h}^{\rm V}=\zeta\boldsymbol{\mathfrak h}^{(1)}_{\rm V}$. In the timelike rest frame the remaining change for the prescribed source is the vector response of Eq.~\eqref{bin:time-vector}. Its quadrupole vanishes for a face-on orbit. In the spacelike example of Eq.~\eqref{bin:space-axial-tensor}, set the tensor arrival phase to its fitted value. Expansion of the exact matrix gives
\begin{equation*}
 \mathsf P^{\rm T}=\left(1+\tfrac32\epsilon_\perp\right)\mathsf P_0
 -\tfrac12\epsilon_\perp\mathcal H_{\rm bin}\cos\psi_{\rm s}\,
 \operatorname{diag}(1,1,0)+O(\epsilon_\perp^2),
\end{equation*}
with $\mathsf P_0$ being the general relativistic circular polarization matrix at the same phase. The first correction rescales the distance amplitude. The second has a transverse breathing pattern whose phase and amplitude are fixed by the tensor signal. For example, with known sky position, three suitably oriented detectors can form a linear combination that cancels both general relativistic patterns. The transverse trace contributes to that combination whenever its antenna response is linearly independent of the two tensor responses.

Let $\boldsymbol{\mathfrak h}_{\rm b}$ be the response to $\mathcal H_{\rm bin}\cos\psi_{\rm s}\operatorname{diag}(1,1,0)$. In the linearized fit the spacelike difference is $-\epsilon_\perp\boldsymbol{\mathfrak h}_{\rm b,\perp}/2+\zeta_{\rm s}\boldsymbol{\mathfrak h}^{(1)}_{\rm V,s,\perp}$. Denote the norms of these two unit amplitude responses, divided by $\varrho_{\rm GR}$, by $W_{\rm b}$ and $W_{\rm V}$. Let $\mathcal C$ be their normalized inner product when both norms are nonzero. For specified source parameters, response geometry and relative arrival time, the leading squared difference is
\begin{equation}
 \frac{\|\delta\boldsymbol{\mathfrak h}_\perp\|^2}{\varrho_{\rm GR}^2}
 \simeq \frac{\epsilon_\perp^2}{4}W_{\rm b}^2+
 \zeta_{\rm s}^2 W_{\rm V}^2-\epsilon_\perp\zeta_{\rm s}W_{\rm b}W_{\rm V}\mathcal C .
 \label{obs:joint-shape-bound}
\end{equation}
The timelike case has only $\zeta_{\rm t}^2W_{\rm V,t}^2$. The cross term in Eq.~\eqref{obs:joint-shape-bound} quantifies the cancellation possible between the tensor trace and vector response. At fixed $\xi$ and vacuum these amplitudes are related by their definitions.

\begin{figure}[tbp]
  \centering
  \includegraphics[width=0.6\linewidth]{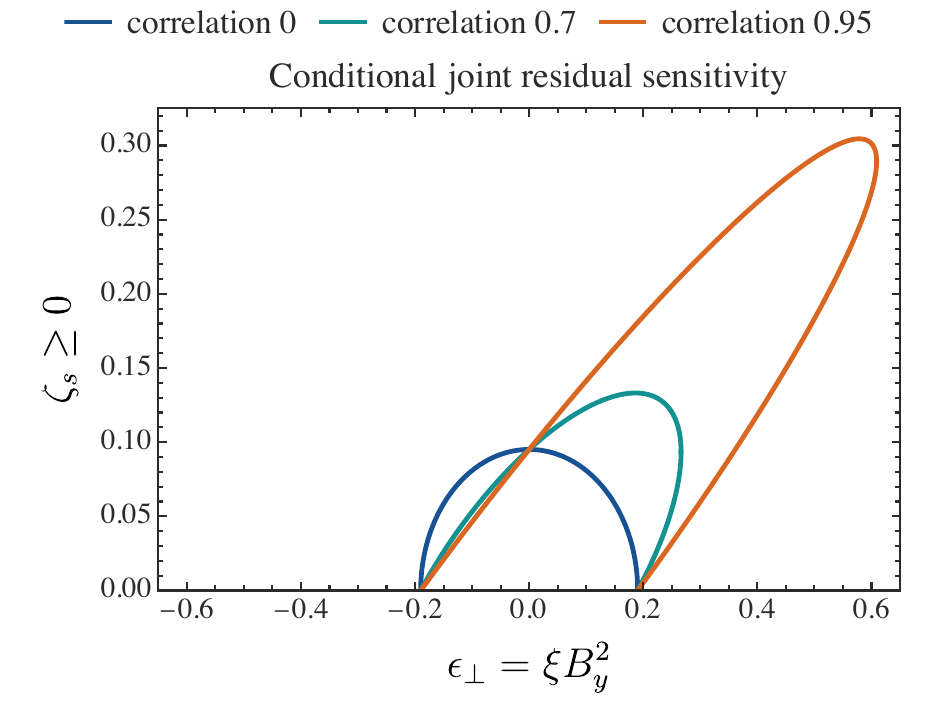}
\caption{Pairs $(\epsilon_\perp,\zeta_{\rm s})$ with the same projected waveform difference in the linear model of Eq.~\eqref{obs:joint-shape-bound}. The curves use $W_{\rm b}=W_{\rm V}=1$, the illustrative scale $\varepsilon_{\rm res}=0.0951$, and three correlations $\mathcal C$ (only $\zeta_{\rm s}\ge0$ has physical meaning). }
  \label{fig:cc11}
\end{figure}

GWTC-5.0 covers observations through O4b~\cite{GWOSC2026GWTC5}. The catalog tests of general relativity included 168 events in the cumulative sample, with selections specific to each test~\cite{LVK2026GWTC5Tests}. For GW250114, the residual analysis after subtracting the best fitting binary waveform gave $\varrho_{\rm GR}=77.85$, a $90\%$ upper limit $\varrho_{90}=7.40$ on the coherent residual signal to noise ratio, and a noise background $p$ value of $0.22$~\cite{CornishLittenberg2015,LVK2026GWTC5Tests,LVK2026GWTC5Data}. These values give $\varepsilon_{\rm res}=\varrho_{90}/\varrho_{\rm GR}\simeq0.0951$ and $\mathrm{FF}_{90}=(1+\varepsilon_{\rm res}^2)^{-1/2}\simeq0.9955$. This residual measures coherent power recoverable by the catalog analysis over its chosen time and frequency interval. Figure~\ref{fig:cc11} uses its scale to illustrate Eq.~\eqref{obs:joint-shape-bound}. With one unit response at a time, a relative difference of $0.0951$ corresponds to $|\epsilon_\perp|\simeq0.190$ or $|\alpha|B_{\rm vac}/\varkappa\simeq0.218$. 

The GWTC-5.0 polarization analysis found combined $\log_{10}$ Bayes factors of $0.01\pm0.71$, $0.91\pm0.71$, and $0.35\pm0.71$ for tensor plus scalar, tensor plus vector, and tensor plus vector and scalar hypotheses, each relative to the tensor hypothesis~\cite{LVK2026GWTC5Tests}. The quoted $90\%$ uncertainties describe numerical evidence estimation. The collaboration regarded the modest positive values as inconclusive. Its polarization test adopted constant complex amplitude ratios relative to a common basis mode~\cite{Wong2021Polarizations,LVK2026GWTC5Tests}. Also, the two propagation times enter the network strain as
\begin{equation*}
 \widehat{\mathfrak h}_I(f)=e^{-2\pi i fT_{\rm T}}
 \left[\widehat{\mathfrak h}^{\rm T,src}_I(f)+e^{2\pi i f(T_{\rm T}-T_0)}
 \widehat{\mathfrak h}^{\rm V,src}_I(f)\right],\qquad T_0=R .
\end{equation*}
The superscript $\rm src$ denotes the response before propagation. The relative propagation phase varies little over bandwidth $\Delta f$ only if $2\pi\Delta f|T_{\rm T}-T_0|\ll1$.


\section{Conclusion}

We derived the physical metric propagator of Palatini bumblebee gravity at quadratic order about a constant vector vacuum. The inverse auxiliary metric fixed the tensor cone to $p^2+\xi(b\cdot p)^2=0$. In the rest frame of a timelike vacuum, this gave $v_{\rm T}/c=(1+\xi B^2)^{-1/2}$ and reversed the leading speed shift obtained in the earlier Palatini calculation~\cite{AraujoFilho2026GW}. The tensor cone and its conserved source residue agreed with the metric result of \cite{Maluf2014Propagator}. The distinction appeared in the rest of the exchange amplitude. The Palatini inverse had a luminal vector pole for generic nonzero mixing and remained finite at generic points of the Gram surface.

The norm constraint determined which energy and polarization statements applied to each vacuum. In the timelike rest frame, zero initial norm perturbation selected a sector with positive radiative energy. For a spacelike vacuum, data homogeneous along the preferred direction admitted three massless modes and one massive norm mode. Only two independent massless patterns entered the metric tide. The massive mode produced a transverse plus pattern and a longitudinal displacement whose relative amplitude was $M_r^2/\omega^2$. Its transverse trace vanished identically. When $\varkappa^2 C^2+4\xi=0$ in the regular domain, even its linear metric response vanished, although the reduced Hamiltonian still assigned it positive energy.

For localized sources, the exact retarded solution identified the third derivative of the quadrupole in the perturbative waveform as the first correction to its travel time. In the timelike vacuum, the leading tensor amplitude at fixed source parameters had the usual normalization. In the spacelike vacuum, the observation direction determined both the delay and the deformation of the transverse amplitudes. A circular orbit could also excite the two luminal vector modes. These results applied to a prescribed conserved quadrupole with vanishing direct vector current.

With the emission lag adopted for GW170817, the arrival times of the gravitational and electromagnetic signals gave $-1.4\times10^{-15}\lesssim\xi B^2\lesssim6.0\times10^{-15}$ in the timelike vacuum rest frame. For a spacelike vacuum, the same timing data constrained $\epsilon_b\cos^2\theta_n/(1-\epsilon_b)$, where $\theta_n$ is the angle between the vacuum direction and the line of sight. The ratio of the transverse tensor trace to the difference of the two diagonal strains isolated the complementary projection $\epsilon_b\sin^2\theta_n$. The source amplitude cancels from this ratio, so measuring it together with the tensor speed along a single line of sight would determine both the sign and magnitude of $\epsilon_b$. For GW250114, the GWTC-5.0 upper limit on the coherent residual signal to noise ratio was $9.5\%$ of that of the fitted signal at $90\%$ credibility.

\appendix
\section{Projection of the vector block}
\label{schurappendix}
To invert $\mathcal A^{\mu\nu}=K_{aa}^{\mu\nu}$, decompose the vector space into $\operatorname{span}\{p,b\}$ and its orthogonal complement. The Gram determinant must satisfy $\Delta_G=ux-s^2\ne0$. The transverse projector and contractions of $\mathcal A$ are
\begin{align*}
t_{\mu\nu}&=\eta_{\mu\nu} -\frac{x p_\mu p_\nu-s\Sig_{\mu\nu}+u b_\mu b_\nu}{\Delta_G},\\ H_{11}&=p_\mu\mathcal A^{\mu\nu}p_\nu, \quad H_{12}=p_\mu\mathcal A^{\mu\nu}b_\nu, \quad H_{22}=b_\mu\mathcal A^{\mu\nu}b_\nu,\\ a_\perp&=\frac12t_{\mu\nu}\mathcal A^{\mu\nu}.
\end{align*}
Then $a_\perp=\mathfrak a$ and $H_{11}H_{22}-H_{12}^2=\Delta_G\mathfrak D$. For $\mathfrak a\mathfrak D\ne0$ the inverse is
\begin{equation*}
(K_{aa}^{-1})_{\mu\nu}= \frac{t_{\mu\nu}}{a_\perp} +\frac{H_{22}p_\mu p_\nu-H_{12}\Sig_{\mu\nu}+H_{11}b_\mu b_\nu} {H_{11}H_{22}-H_{12}^2}.
\end{equation*}
The two terms invert the restrictions of $\mathcal A$ to the complementary planes. Equation~\eqref{indexedvectorblockinverse} also applies at $\Delta_G=0$ when $\mathfrak a\mathfrak D\ne0$.

\section{Closed projector algebra}
\label{closedalgebra}
The products of pair symmetric structures need not be pair symmetric. We give a basis closed under multiplication at generic momentum.

At $u\ne0$ and $r\ne0$, introduce $\bar b_\mu=b_\mu-\frac su p_\mu$, $r=\bar b^2=x-\frac{s^2}u$, $e_\mu=\frac{p_\mu}{\sqrt u}$, $f_\mu=\frac{\bar b_\mu}{\sqrt r}$, and $t_{\mu\nu}=\eta_{\mu\nu}-e_\mu e_\nu-f_\mu f_\nu$. The roots define an algebraic basis with $e^2=f^2=1$, $e\cdot f=0$, $t^2=t$, and $\tr t=2$. For negative norm a basis vector can be complex. The operators reconstructed from $\eta,p,b$ are real for real parameters and momentum.

The four scalar tensor states are $E_1=\frac t{\sqrt2}$, $E_2=e e$, $E_3=f f$, and $E_4=\frac{e f+f e}{\sqrt2}$, with $E_a:E_b=\delta_{ab}$. For $e_1=e$ and $e_2=f$, the two vector embeddings are $U^A_{\mu\nu,\rho}=\frac1{\sqrt2} (e_{A\mu}t_{\nu\rho}+e_{A\nu}t_{\mu\rho})$ for $A=1,2$. The tensor projector and matrix units are
\begin{align*}
\mathbb P_T{}_{\mu\nu,\alpha\beta} &=\frac12(t_{\mu\alpha}t_{\nu\beta}+t_{\mu\beta}t_{\nu\alpha}) -\frac12t_{\mu\nu}t_{\alpha\beta},\\ \mathbb V_{AB}&=U^A(U^B)^{\mathsf T},\qquad \mathbb S_{ab}=E_a\otimes E_b.
\end{align*}
They satisfy $\mathbb P_T^2=\mathbb P_T$, $\mathbb V_{AB}\mathbb V_{CD}=\delta_{BC}\mathbb V_{AD}$, and $\mathbb S_{ab}\mathbb S_{cd}=\delta_{bc}\mathbb S_{ad}$, with all products between distinct tensor, vector, and scalar sectors equal to zero, and $\mathbb P_T+\mathbb V_{11}+\mathbb V_{22} +\sum_{a=1}^4\mathbb S_{aa}=\Id$. The tensor, two vector, and scalar sectors have respective ranks $2,2,2,4$. The algebra contains $1+4+16=21$ oriented operators, of which $1+3+10=14$ independent symmetric combinations span the space used in Sec.~\ref{malufbasis}. A parity even operator built from $\eta,p,b$ has the form $\mathcal O=a_T\mathbb P_T+\sum_{A,B=1}^2 V_{AB}\mathbb V_{AB} +\sum_{a,b=1}^4 S_{ab}\mathbb S_{ab}$, and multiplication reduces to its $1\times1$, $2\times2$, and $4\times4$ blocks. Equating $\mathcal O\mathcal O^{-1}=\Id$ gives
\begin{equation*}
\mathcal O^{-1}=\frac{\mathbb P_T}{a_T} +\sum_{A,B=1}^2\frac{(\operatorname{adj}V)_{AB}}{\det V}\mathbb V_{AB} +\sum_{a,b=1}^4\frac{(\operatorname{adj}S)_{ab}}{\det S}\mathbb S_{ab}.
\end{equation*}
Equation~\eqref{fullinverseproof} performs the inversion in the auxiliary fields. The transformed metric block satisfies this same algebraic inverse relation.

\section{Einstein sign conventions}
\label{signappendix}
To track the relative gravitational sign, let $\sigma=\pm1$ and replace the Einstein block and its inverse by $K_H^{(\sigma)}=\sigma\PP\NN(Q^{-1})$ and $(K_H^{(\sigma)})^{-1}=\frac\sigma\PP\NN(Q)$. With the Maxwell and potential signs in Eq.~\eqref{action}, the resulting metric propagator and coefficients are $D^{hh}_{(\sigma)}=\ii\left[ \frac{\sigma\GG}{\PP}-\frac{\VV}{\kap^2u}\right]$ and $c_A^{(\sigma)}=\frac{\sigma g_A}{\PP}-\frac{v_A}{\kap^2u}$. We adopt $\sigma=+1$. Reversing the Ricci sign alone, while keeping the positive Einstein coefficient in the action, reverses the tensor residue relative to the Maxwell residue. On $s=0$, $\gamma$ becomes $\gamma_\sigma=1-\sigma\kap^2x/8$. The first term of Eq.~\eqref{exceptionalmetric} acquires a factor $\sigma$, and $\mathcal B_r$ becomes $-\sigma\kap^2C^2R^b-4\alpha\Lam+2x\gamma_\sigma W$.

\section{Projector coefficients}

\begingroup
\small\renewcommand{\arraystretch}{1.28}
\setlength{\tabcolsep}{7pt}
\begin{longtable}{@{}clcc@{}}
\caption{Tensor and vector coefficients in Eq.~\eqref{projectoranswer}.}\label{coefficients}\\
\toprule
$A$ & $\mathcal B_A$ & $g_A$ & $v_A$\\\midrule\endfirsthead
\toprule $A$ & $\mathcal B_A$ & $g_A$ & $v_A$\\\midrule\endhead
1&$P^{(1)}$&$1$&$0$\\
2&$P^{(2)}$&$1$&$0$\\
3&$P^s$&$-\tfrac12$&$\frac{3uw^2}{\stiff}$\\
4&$P^w$&$\tfrac12$&$\frac{uw^2}{\stiff}$\\
5&$P^{sw}_{+}$&$-\tfrac{\sqrt3}{2}$&$\frac{\sqrt3uw^2}{\stiff}$\\
6&$\op{1}$&$0$&$0$\\
7&$\op{2}$&$-\alpha$&$2\alpha^2$\\
8&$\op{\theta\Sigma}$&$-\frac{\sqrt3\xi x}{4C^2s}$&$-\frac{\sqrt3\alpha uw}{\stiff s}$\\
9&$\op{\theta\Lambda}$&$\frac{\sqrt3\alpha}{2}$&$\frac{\sqrt3uwz}{\stiff}$\\
10&$\op{\Lambda\Lambda}$&$\frac{\alpha^2}{2}$&$\frac{uz^2}{\stiff}$\\
11&$\op{\omega\Lambda-a}$&$-\frac\alpha2+\frac{\xi^2x^2u}{8C^4s^2}$&$\alpha^2\!\left[1+\frac{u(x+u/\stiff)}{s^2}\right]$\\
12&$\op{\omega\Lambda-b}$&$\frac\alpha2$&$\frac{uwz}{\stiff}$\\
13&$\op{\omega\Sigma}$&$-\frac{\xi x}{4C^2s}$&$-\frac{\alpha uw}{\stiff s}$\\
14&$\op{\Lambda\Sigma}$&$\frac{\xi(1+\xi x/2)}{2C^4s}$&$-\frac{2\alpha^2}{s}-\frac{\alpha uz}{\stiff s}$\\
\bottomrule
\end{longtable}
\endgroup

\section{Component verification}
We constructed the Hessian in the independent components $(h_{00},h_{01},\ldots,h_{33},a_0,\ldots,a_3)$ directly from the quadratic Einstein, Maxwell, gauge, and potential terms. An off-diagonal symmetric component has multiplicity two in each contracted index pair. For reproducibility, the following inputs use covariant components, $\kap=4/5$, and $\lambda=7/6$.
\begin{equation*}
\begin{array}{c|c|c}
b_\mu & p_\mu & \xi \\\hline
(2,1,0,0)&(3,2,3,1)&3/16\\
(1,2,1,0)&(2,1,-1,1)&7/64\\
(1,0,1,0)&(4,-1,2,2)&-1/5\\
(2,1,0,0)&(3,2,3,1)&0
\end{array}
\end{equation*}
At each input, exact rational elimination gave the metric block in Eq.~\eqref{main}, the three indexed blocks in Eqs.~\eqref{Khh}, \eqref{Kha}, and~\eqref{Kaa}, the inverse in Eq.~\eqref{indexedvectorblockinverse}, and the determinant in Eq.~\eqref{detfull}. Multiplication verified Eq.~\eqref{inverseidentity} and the separate tensor and vector columns in Table~\ref{coefficients}. After removing the harmonic gauge term, the Hessian annihilated all four variations in Eq.~\eqref{gaugedirections}. The accompanying script also checks the finite metric inverse at $d=0$ and the zero metric residue of the tuned norm mode.

\section*{Acknowledgments}
A. A. Araújo Filho and N. Heidari acknowledge support from the Conselho Nacional de Desenvolvimento Científico e Tecnológico (CNPq), grants 150223/2025-0 and 152891/2025-0, respectively.

\section*{Data availability}
The analytic expressions, scripts for the figures, and component checks are included in the source package. The observational values used in this work are published in the GW170817 multimessenger study and the GWTC-5.0 tests of general relativity~\cite{Abbott2017GWGRB,LVK2026GWTC5Tests,LVK2026GWTC5Data}.
\bibliography{main}
\end{document}